\ifdefined\pdfminorversion
\fi
\documentclass[11pt,a4paper]{article}
\usepackage[T1]{fontenc}
\usepackage[utf8]{inputenc}
\usepackage{lmodern}
\usepackage[ttscaled=0.85]{libertine}
\usepackage{microtype}
\usepackage[a4paper,margin=1in]{geometry}
\usepackage{amsmath,amssymb,amsthm,mathtools}
\usepackage{thm-restate}
\usepackage{booktabs,array,enumitem,needspace,float}
\usepackage[section]{placeins}

\makeatletter
\@ifpackagelater{needspace}{2025/01/01}{}{%
  \let\originalNeedspace\Needspace
  \renewcommand{\Needspace}[1]{%
    \par\begingroup
    \skip@=\lastskip
    \vskip-\skip@
    \originalNeedspace{\dimexpr#1+\skip@\relax}%
    \vskip\skip@
    \endgroup
  }%
}
\makeatother
\usepackage{etoolbox}
\usepackage{xcolor}
\usepackage{tcolorbox}
\tcbuselibrary{skins}
\newtcolorbox{problemstatement}[1]{%
 enhanced,blanker,title={#1},coltitle=black,fonttitle=\scshape,
 attach title to upper={\par\nobreak\vspace{3pt}},
 borderline west={2.5pt}{0pt}{black!45},
 left=11.35pt,right=11.35pt,top=0pt,bottom=0pt,
 before skip=8pt,after skip=8pt
}
\usepackage{graphicx}
\usepackage[normalem]{ulem}
\definecolor{steinerred}{HTML}{9B1C31}
\DeclareMathOperator{\cc}{cc}
\usepackage{tikz}
\usetikzlibrary{arrows.meta,calc,positioning,fit,backgrounds}
\usepackage[font=small,labelfont=bf]{caption}
\usepackage[numbers,sort&compress]{natbib}
\usepackage{hyperref}
\newcommand{\doi}[1]{doi:\allowbreak\href{https://doi.org/#1}{\nolinkurl{#1}}}
\usepackage[nameinlink,noabbrev]{cleveref}

\hypersetup{colorlinks=true,linkcolor=blue!45!black,citecolor=blue!45!black,urlcolor=blue!45!black,
pdftitle={Parameterized Tractability of Euclidean k-Steiner Tree},
pdfauthor={Sujoy Bhore, S\'andor Kisfaludi-Bak, D\'aniel Marx, Saeed Odak},
pdfsubject={Parameterized algorithms and lower bounds for total-length network design}}
\setlist{topsep=5pt,itemsep=3pt}
\allowdisplaybreaks[1]
\numberwithin{equation}{section}
\newtheorem{theorem}{Theorem}[section]
\newtheorem{lemma}[theorem]{Lemma}
\newtheorem*{informallemma}{Lemma}
\newtheorem{corollary}[theorem]{Corollary}

\newtheorem{claim}[theorem]{Claim}
\newtheorem{observation}[theorem]{Observation}
\theoremstyle{definition}
\newtheorem{definition}[theorem]{Definition}
\newtheorem{example}[theorem]{Example}
\theoremstyle{remark}
\newtheorem{remark}[theorem]{Remark}

\DeclareMathOperator{\child}{child}
\DeclareMathOperator{\MST}{MST}
\DeclareMathOperator{\opt}{opt}

\newcommand{\merge}{\mathsf{Merge}}
\newcommand{\R}{\mathbb R}
\newcommand{\Q}{\mathbb Q}
\newcommand{\F}{\mathbb F}
\newcommand{\cA}{\mathcal A}
\newcommand{\cB}{\mathcal B}

\newcommand{\cD}{\mathcal D}

\newcommand{\abs}[1]{\lvert#1\rvert}
\newcommand{\norm}[1]{\lVert#1\rVert}
\newcommand{\angles}[2]{\langle#1,#2\rangle}

\tikzset{
 terminal/.style={circle,draw=black,fill=white,inner sep=2.4pt,line width=0.72pt},
 candidate/.style={rectangle,draw=steinerred,fill=steinerred,inner sep=2.7pt},
 realedge/.style={draw=steinerred,line width=1.5pt},
 virtualedge/.style={draw=orange!80!black,line width=1.2pt,dashed},
 treeedge/.style={draw=black,line width=1.2pt},
 smalllabel/.style={font=\small},
 }

\newcommand{\Z}{\mathbb Z}
\colorlet{treeblue}{steinerred}
\colorlet{chainorange}{black}
\definecolor{choicegreen}{HTML}{009E73}
\definecolor{shiftpurple}{HTML}{AA4499}
\definecolor{badred}{HTML}{CC3311}
\tikzset{
 continuous-terminal/.style={circle,draw=black,fill=white,inner sep=2pt,line width=0.78pt},
 selected/.style={circle,draw=choicegreen!70!black,fill=choicegreen,inner sep=2.2pt,line width=0.84pt},
 steiner/.style={circle,draw=treeblue,fill=treeblue,inner sep=2.2pt},
 anchorpoint/.style={rectangle,draw=black!50,fill=white,inner sep=2.7pt,line width=0.84pt},
 core/.style={draw=steinerred,line width=1.5pt},
 chain/.style={draw=black,line width=1.8pt},
 guide/.style={draw=black!45,dashed,line width=0.78pt},
 displacement/.style={draw=shiftpurple,-{Stealth[length=1.8mm]},line width=0.96pt},
 dir/.style={draw=treeblue,-{Stealth[length=1.8mm]},line width=0.96pt},
 leader/.style={draw=black!55,line width=0.6pt},
 note/.style={align=left,font=\small},
 bad/.style={draw=badred,densely dashed,line width=1.2pt}
}
\title{Parameterized Tractability of Euclidean $k$-Steiner Tree}
\author{%
Sujoy Bhore\thanks{Department of Computer Science \& Engineering,
Indian Institute of Technology Bombay, Mumbai, India.
Email: \href{mailto:sujoy@cse.iitb.ac.in}{\nolinkurl{sujoy@cse.iitb.ac.in}}.
Supported in part by ANRF ARG-MATRICS, Grant 002465.}
\and
S\'andor Kisfaludi-Bak\thanks{Department of Computer Science,
Aalto University, Espoo, Finland.
Emails: \href{mailto:sandor.kisfaludi-bak@aalto.fi}{\nolinkurl{sandor.kisfaludi-bak@aalto.fi}}
and \href{mailto:Saeed.Odak@aalto.fi}{\nolinkurl{Saeed.Odak@aalto.fi}}.
Supported by the Research Council of Finland, Grant 363444.}
\and
D\'aniel Marx\thanks{CISPA Helmholtz Center for Information Security, Germany.
Email: \href{mailto:marx@cispa.de}{\nolinkurl{marx@cispa.de}}.}
\and
Saeed Odak\footnotemark[2]}
\date{}

\makeatletter
\IfFormatAtLeastTF{2026-06-01}{}{%
  \ifdefined\pdfglyphtounicode
    \InputIfFileExists{glyphtounicode-cmex.tex}{}{}%
  \fi
  \let\savedTextSuperscript\@textsuperscript
  \protected\def\@textsuperscript#1{\savedTextSuperscript{\textcolor{.}{#1}}}%
}
\@ifpackagelater{hyperref}{2026/02/01}{}{%
  \AddToHook{env/align/begin}{}%
}
\makeatother

\begin{document}
\hypersetup{pageanchor=false}
\pagenumbering{gobble}
\pagestyle{empty}
\maketitle
\thispagestyle{empty}
\begin{abstract}

Given a set of points (called terminals) in $\mathbb{R}^d$ and a positive
integer~$k$, the Euclidean $k$-Steiner tree problem asks for a geometric
graph of minimum total length
connecting all terminals, using at most~$k$ auxiliary points called
\emph{Steiner points}. Understanding its exact complexity remains a central
challenge in computational geometry and parameterized complexity.

We prove that the \emph{Discrete Euclidean $k$-Steiner Tree} problem, where Steiner
points must come from a candidate set of points given with the input, is
fixed-parameter tractable in every fixed dimension $d$: we give a deterministic
$2^{O_d(k\log k)}n^{O(1)}$-time exact algorithm, where~$n$ is the total number
of terminals and candidates. Restricting the dimension is essential, as we show that the problem is W[1]-hard in dimension $O(\log n)$. The main conceptual idea of the algorithm is that there is a valuated matroid structure behind the partial solutions, which allows us to restrict the considered partial solutions to a small representative family.  We develop representative families for objectives that depend jointly on a partial solution and its
extension. More generally, we give an algebraic framework for constructing
such families in valuated matroids represented by polynomial matrices.

For \emph{Continuous Euclidean $k$-Steiner Tree}, where Steiner points may
be placed anywhere in the ambient space, the coordinate range plays an
essential role. For~$n$ planar terminals on an $L\times L$ integer grid, we
construct an exact finite discretization and obtain a
$2^{O(k\log k)}(n+L)^{O(1)}$-time algorithm. Thus the planar problem is
fixed-parameter tractable on polynomially bounded grids, whereas it turns
out to be W[1]-hard for unrestricted rational coordinates, already in the
plane.

\end{abstract}

\clearpage
\tableofcontents
\clearpage
\pagenumbering{arabic}
\pagestyle{plain}
\hypersetup{pageanchor=true}
\section{Introduction}
\label{sec:introduction}
\label{sec:intro}

The geometric Steiner tree problem is a fundamental problem in geometric
optimization and theoretical computer science~\cite{HwangRichardsWinter1992}.
Given a set of terminals in Euclidean space, the goal is to
connect them by a network of minimum total length, possibly introducing
auxiliary points, called \emph{Steiner points}. These additional points
can make a network substantially shorter than a minimum spanning tree,
but they also change the nature of the optimization. An algorithm must
decide both how the network is connected and where the Steiner points
should be placed. The interaction between these combinatorial and
geometric choices has been central to the study of Steiner trees since
the classical work of Melzak~\cite{Melzak1961} and Gilbert and
Pollak~\cite{Gilbert1968}.

There are two basic variants of the geometric Steiner tree problem.
In the \emph{continuous} variant, Steiner points may be placed anywhere
in the ambient space, including at locations not specified in the input.
This freedom is inherent in the geometric setting and has no counterpart
in an explicitly given graph. In the \emph{discrete} variant, however, the Steiner
points must be selected from a finite candidate set specified in the
input. This formulation applies both to geometric problems and to
Steiner Tree in graphs, where nonterminal vertices are available
for selection as Steiner vertices. Discrete Euclidean Steiner Tree is the geometric special
case in which terminals and candidates are points in Euclidean space,
and every pair can be joined by an edge of its Euclidean length.

For approximation algorithms, the continuous choice of Steiner points
can be handled through discretization. Given a terminal set and an
accuracy parameter $\varepsilon>0$, one can construct a finite set of
candidate locations such that restricting Steiner points to this set
increases the optimum by at most a factor of $1+\varepsilon$.
The freedom to perturb and discretize geometric solutions underlies
the tremendous success of geometric approximation algorithms. In particular,
the seminal work of Arora~\cite{Arora1998} and
Mitchell~\cite{Mitchell1999} established polynomial-time approximation
schemes for Euclidean Steiner Tree and other geometric network-design
problems. The discrete variant has also been studied in this setting.
Czumaj, Lingas, and Zhao~\cite{CzumajLingasZhao2002} gave a PTAS for
discrete Euclidean Steiner Tree in fixed dimension, where Steiner points
must be selected from a prescribed input set. As with the classical
continuous problem, this formulation imposes no bound on the number
of Steiner points.

Exact optimization, however, permits no loss in the objective.
Even a small displacement of an optimal Steiner point can increase
the network's length, and a candidate set that preserves a near-optimal
solution need not preserve an exact optimum. Thus, the discretizations
used for approximation do not automatically yield an exact reduction
from the continuous problem to the discrete problem. The classical
NP-hardness result of Garey, Graham, and Johnson already establishes
the difficulty of exact optimization for the unrestricted planar
Euclidean problem~\cite{GareyGrahamJohnson1977}. Understanding its
precise complexity remains a central challenge in computational geometry
and algorithm design. Comparing the continuous and discrete variants
isolates the role of Steiner-point placement in exact optimization.
Does allowing arbitrary locations change the computational complexity
of the problem?

\paragraph{Parameterized algorithms.}
The classical algorithm of Dreyfus and Wagner establishes
fixed-parameter tractability for graph Steiner Tree parameterized
by the number of terminals~\cite{Dreyfus1971}. We instead compare
the continuous and discrete Euclidean variants by parameterizing
the number of Steiner points. Let~$k$ be the maximum number of
Steiner points allowed, while the number of terminals remains unrestricted.
Formally, we define the discrete and continuous problems as follows.
For a geometric graph~$G$ with straight-line edges, let
\(w(G)=\sum_{uv\in E(G)}\norm{u-v}_2\)
denote its total edge length, and let $\MST(X)$ denote a Euclidean
minimum spanning tree of a point set~$X$.

\begin{figure}[t]
\centering
\resizebox{\linewidth}{!}{%
\begin{tikzpicture}[x=.56cm,y=.56cm,font=\small,
 pv terminal/.style={circle,draw=black,fill=white,inner sep=1.65pt,line width=.65pt},
 pv candidate/.style={rectangle,draw=steinerred,fill=white,inner sep=1.65pt,line width=.95pt},
 pv unused/.style={pv candidate},
 pv chosen/.style={rectangle,draw=steinerred,fill=steinerred,inner sep=1.65pt,line width=.95pt},
 pv free/.style={circle,draw=steinerred,fill=steinerred,inner sep=1.35pt,line width=.65pt},
 pv backbone/.style={draw=black!85,line width=.85pt},
 pv edge/.style={draw=steinerred!70!white,line width=1.05pt},
 pv title/.style={font=\small\bfseries},
 pv subtitle/.style={font=\footnotesize,text=black!70}]
\path[use as bounding box] (-.45,-2.35) rectangle (26.55,6.05);
\draw[black!12,line width=.5pt] (8.4,-.95)--(8.4,5.85) (17.7,-.95)--(17.7,5.85);

\begin{scope}[xshift=0.00000cm]
\coordinate (p0) at (0.00000000,2.50000000);
\coordinate (p1) at (1.50000000,3.60000000);
\coordinate (p2) at (2.80000000,2.80000000);
\coordinate (p3) at (1.80000000,1.60000000);
\coordinate (p4) at (5.00000000,0.20000000);
\coordinate (p5) at (6.90000000,1.00000000);
\coordinate (p6) at (6.30000000,2.80000000);
\coordinate (p7) at (3.80000000,3.70000000);
\coordinate (p8) at (7.50000000,4.20000000);
\coordinate (p9) at (3.50000000,-0.70000000);
\coordinate (q0) at (1.90000000,3.06000000);
\coordinate (q1) at (1.37000000,2.28000000);
\coordinate (q2) at (6.08000000,1.42000000);
\coordinate (q3) at (0.50000000,3.80000000);
\coordinate (q4) at (3.00000000,4.50000000);
\coordinate (q5) at (5.10000000,2.50000000);
\coordinate (q6) at (4.50000000,-0.60000000);
\node[pv title] at (3.75,5.65) {(a) Input};
\node[pv subtitle] at (3.75,5.05) {$10$ terminals, $7$ candidates};
\node[pv candidate] at (q0) {};
\node[pv candidate] at (q1) {};
\node[pv candidate] at (q2) {};
\node[pv candidate] at (q3) {};
\node[pv candidate] at (q4) {};
\node[pv candidate] at (q5) {};
\node[pv candidate] at (q6) {};
\node[pv terminal] at (p0) {};
\node[pv terminal] at (p1) {};
\node[pv terminal] at (p2) {};
\node[pv terminal] at (p3) {};
\node[pv terminal] at (p4) {};
\node[pv terminal] at (p5) {};
\node[pv terminal] at (p6) {};
\node[pv terminal] at (p7) {};
\node[pv terminal] at (p8) {};
\node[pv terminal] at (p9) {};
\end{scope}
\begin{scope}[xshift=5.20800cm]
\coordinate (p0) at (0.00000000,2.50000000);
\coordinate (p1) at (1.50000000,3.60000000);
\coordinate (p2) at (2.80000000,2.80000000);
\coordinate (p3) at (1.80000000,1.60000000);
\coordinate (p4) at (5.00000000,0.20000000);
\coordinate (p5) at (6.90000000,1.00000000);
\coordinate (p6) at (6.30000000,2.80000000);
\coordinate (p7) at (3.80000000,3.70000000);
\coordinate (p8) at (7.50000000,4.20000000);
\coordinate (p9) at (3.50000000,-0.70000000);
\coordinate (q0) at (1.90000000,3.06000000);
\coordinate (q1) at (1.37000000,2.28000000);
\coordinate (q2) at (6.08000000,1.42000000);
\coordinate (q3) at (0.50000000,3.80000000);
\coordinate (q4) at (3.00000000,4.50000000);
\coordinate (q5) at (5.10000000,2.50000000);
\coordinate (q6) at (4.50000000,-0.60000000);
\node[pv title] at (3.75,5.65) {(b) Discrete, $k=3$};
\node[pv subtitle] at (3.75,5.05) {Choose $S\subseteq Q$, $|S|=3$};
\node[pv unused] at (q0) {};
\node[pv unused] at (q1) {};
\node[pv unused] at (q2) {};
\node[pv unused] at (q3) {};
\node[pv unused] at (q4) {};
\node[pv unused] at (q5) {};
\node[pv unused] at (q6) {};
\draw[pv edge] (q0)--(p1);
\draw[pv edge] (q1)--(p3);
\draw[pv edge] (q2)--(p5);
\draw[pv edge] (q0)--(p2);
\draw[pv edge] (q1)--(q0);
\draw[pv backbone] (p7)--(p2);
\draw[pv edge] (q1)--(p0);
\draw[pv edge] (q2)--(p6);
\draw[pv edge] (q2)--(p4);
\draw[pv backbone] (p9)--(p4);
\draw[pv backbone] (p8)--(p6);
\draw[pv backbone] (p7)--(p6);
\node[pv chosen] at (q0) {};
\node[pv chosen] at (q1) {};
\node[pv chosen] at (q2) {};
\node[pv terminal] at (p0) {};
\node[pv terminal] at (p1) {};
\node[pv terminal] at (p2) {};
\node[pv terminal] at (p3) {};
\node[pv terminal] at (p4) {};
\node[pv terminal] at (p5) {};
\node[pv terminal] at (p6) {};
\node[pv terminal] at (p7) {};
\node[pv terminal] at (p8) {};
\node[pv terminal] at (p9) {};
\end{scope}
\begin{scope}[xshift=10.41600cm]
\coordinate (p0) at (0.00000000,2.50000000);
\coordinate (p1) at (1.50000000,3.60000000);
\coordinate (p2) at (2.80000000,2.80000000);
\coordinate (p3) at (1.80000000,1.60000000);
\coordinate (p4) at (5.00000000,0.20000000);
\coordinate (p5) at (6.90000000,1.00000000);
\coordinate (p6) at (6.30000000,2.80000000);
\coordinate (p7) at (3.80000000,3.70000000);
\coordinate (p8) at (7.50000000,4.20000000);
\coordinate (p9) at (3.50000000,-0.70000000);
\node[pv title] at (3.75,5.65) {(c) Continuous, $k=3$};
\node[pv subtitle] at (3.75,5.05) {Place $S\subseteq\mathbb R^2$, $|S|=3$};
\draw[pv backbone] (p7)--(p2);
\draw[pv backbone] (p9)--(p4);
\draw[pv backbone] (p8)--(p6);
\draw[pv backbone] (p7)--(p6);
\coordinate (s0-0) at (6.44149053,1.21288719);
\draw[pv edge] (s0-0)--(p4);
\draw[pv edge] (s0-0)--(p5);
\draw[pv edge] (s0-0)--(p6);
\node[pv free] at (s0-0) {};
\coordinate (s1-0) at (1.38876773,2.99433714);
\coordinate (s1-1) at (1.96585456,2.50308277);
\draw[pv edge] (s1-0)--(p0);
\draw[pv edge] (s1-0)--(p1);
\draw[pv edge] (s1-0)--(s1-1);
\draw[pv edge] (s1-1)--(p2);
\draw[pv edge] (s1-1)--(p3);
\node[pv free] at (s1-0) {};
\node[pv free] at (s1-1) {};
\draw[steinerred!75,line width=.45pt] (6.44149053,1.21288719) ++(-144.905570:.29) arc[start angle=-144.905570,end angle=-24.905570,radius=.29];
\node[font=\scriptsize,text=steinerred,fill=white,inner sep=.6pt] at (6.502761,0.525613) {$2\pi/3$};
\node[pv terminal] at (p0) {};
\node[pv terminal] at (p1) {};
\node[pv terminal] at (p2) {};
\node[pv terminal] at (p3) {};
\node[pv terminal] at (p4) {};
\node[pv terminal] at (p5) {};
\node[pv terminal] at (p6) {};
\node[pv terminal] at (p7) {};
\node[pv terminal] at (p8) {};
\node[pv terminal] at (p9) {};
\end{scope}
\node[pv terminal] at (0.05,-1.85) {};
\node[anchor=west,font=\footnotesize,inner sep=0pt] at (0.29,-1.85) {terminal set~$P$};
\node[pv candidate] at (4.25,-1.85) {};
\node[anchor=west,font=\footnotesize,inner sep=0pt] at (4.49,-1.85) {candidate set~$Q$};
\node[pv chosen] at (10.35,-1.85) {};
\node[anchor=west,font=\footnotesize,inner sep=0pt] at (10.59,-1.85) {selected candidates~$S$};
\node[pv free] at (18.85,-1.85) {};
\node[anchor=west,font=\footnotesize,inner sep=0pt] at (19.09,-1.85) {freely placed Steiner points~$S$};
\end{tikzpicture}%
}

\caption{Discrete and continuous Euclidean $k$-Steiner Tree, illustrated
for $k=3$ on the same terminal set.}
\label{fig:problem-variants}
\end{figure}
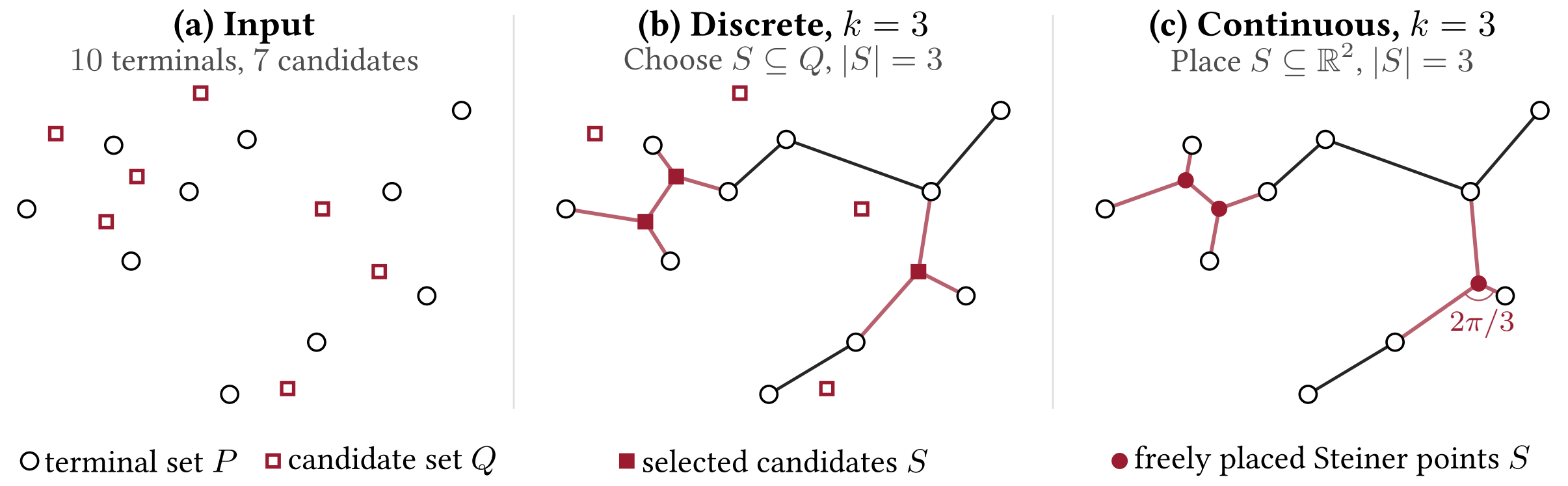

Figure~\ref{fig:problem-variants} illustrates the two variants on the
same terminal set with a budget of three Steiner points.

\begin{problemstatement}{Discrete Euclidean $k$-Steiner Tree}
\begin{description}[leftmargin=5.5em,labelwidth=5em,labelsep=0.5em,nosep]
\item[Input:] A terminal set $P\subseteq\R^d$, a
candidate set $Q\subseteq\R^d$, and an integer $k\geq0$; $n=|P|+|Q|$.
\item[Parameter:] The Steiner-point budget~$k$.
\item[Task:] Find a set $S\subseteq Q$ with $|S|\leq k$ minimizing
$w(\MST(P\cup S))$.
\end{description}
\end{problemstatement}

\begin{problemstatement}{Continuous Euclidean $k$-Steiner Tree}
\begin{description}[leftmargin=5.5em,labelwidth=5em,labelsep=0.5em,nosep]
\item[Input:] A terminal set $P\subseteq\R^d$ and an
integer $k\geq0$; $n=|P|$.
\item[Parameter:] The Steiner-point budget~$k$.
\item[Task:] Find a set $S\subseteq\R^d$ with $|S|\leq k$ minimizing
$w(\MST(P\cup S))$.
\end{description}
\end{problemstatement}

For $k=0$, both variants reduce to minimum spanning tree, whereas even a small
positive budget allows new network topologies. In the discrete
variant, enumerating all candidate sets gives an $n^{O(k)}$-time
algorithm. For the continuous planar variant, Georgakopoulos and
Papadimitriou~\cite{Georgakopoulos1987} gave an $O(n^2)$-time
algorithm for $k=1$. For larger fixed budgets, Brazil, Ras,
Swanepoel, and Thomas~\cite{Brazil2015} developed an
$O(n^{2k})$-time algorithm. More recent
work has developed further exact algorithms~\cite{Brazil2024,Lee2026}.
These results leave open whether the dependence on~$k$
can be removed from the exponent of~$n$, which leads to the following
fundamental question in parameterized algorithms.

\begin{quote}
       \centering
  \emph{For each fixed dimension~$d$, does each of the continuous and
  discrete variants of Euclidean Steiner Tree admit an exact
  $f(k)n^{O(1)}$-time algorithm, where~$k$ is the Steiner-point budget
  and~$f$ is a computable function?}
\end{quote}

For the same parameter, a positive answer is known for the
bottleneck objective. Bandyapadhyay et al.~\cite{Bandyapadhyay2024}
gave a $k^{O(k)}n^{O(1)}$-time
algorithm for continuous Euclidean \emph{bottleneck} Steiner Tree
in the plane, which minimizes the maximum edge length. Their algorithm
exploits a common length threshold for all edges, propagating
fixed-topology feasibility through geometric regions using intersections
and Minkowski sums with disks. This approach, however, does not work
for the total-length objective.

\subsection{Our results}
\label{sec:intro-results}

We give three algorithms, covering discrete Euclidean instances,
integer edge weights, and continuous planar instances on polynomial grids.
Two hardness results show the limits of these positive results.

\paragraph{Algorithms.}
The discrete problem is fixed-parameter tractable in every fixed dimension.
\begin{restatable}[Main result]{theorem}{discreteeuclideantheorem}
\label{thm:euclidean}
For every fixed dimension, Discrete Euclidean \(k\)-Steiner Tree can be solved
deterministically in \(2^{O(k\log k)}n^{O(1)}\) time.\ifnum\value{section}=1\relax
\footnote{All logarithms in this paper have base 2.}\fi
\end{restatable}

The only property of Euclidean space used in Theorem~\ref{thm:euclidean}
is that a Euclidean minimum spanning tree in~\(\R^d\) has maximum
degree at most \(3^d\), a constant for fixed~\(d\). Thus an optimum
solution has at most \(b=O(k)\) edges incident to the selected candidates (called \emph{Steiner edges}). We can therefore reformulate the problem: given a minimum spanning tree on the terminals, our task is to turn it into a Steiner tree by replacing \(b=O(k)\) edges with new Steiner edges. Our main algorithmic insight is that the contribution of these new edges can be described by a \emph{valuated matroid} and the best such replacement can be found using bounded-size \emph{representative sets} of partial solutions. Representative sets of matroids have been used extensively in parameterized algorithms, but the use of the more general notion of valuated matroids has not yet been explored.

Valuated matroids are not just a straightforward generalization of matroids where costs are assigned to elements: the value of matroid bases are given by an arbitrary M-convex function. Linear matroids (that is, matroids representable by matrices over a field) have their counterparts in valued matroids, represented by matrices over polynomials. We develop the algebraic techniques necessary for bounding and generating representatives for valuated matroids, which can be of independent interest.

Our algebraic techniques give a solution for the discrete Steiner tree problem in an abstract graph when the edge weights are integers.
The running time is polynomial in
the maximum weight, so it is fixed-parameter tractable for polynomially
bounded weights.
\Needspace{7\baselineskip}
\begin{restatable}[Integer edge weights]{theorem}{integerweightedsteinertheorem}
\label{thm:graph-integer}
Let~\(G\) be a graph with integer edge weights in \([0,W]\), a terminal
set~\(P\), and a candidate set \(Q=V(G)\setminus P\), with \(G[P]\)
connected. Given a nonnegative integer~\(b\), a minimum-weight tree
spanning~\(P\), with at most~\(b\) edges in total incident to the
selected candidates, can be found deterministically in
\(2^{O(b)}(\abs G+W)^{O(1)}\) time.
\end{restatable}

Unfortunately, Theorem~\ref{thm:graph-integer} is not sufficient to prove Theorem~\ref{thm:euclidean}: due to the geometric nature of the problem, exact distances can matter and we cannot argue that distances can be represented by polynomially bounded integers. The proof of Theorem~\ref{thm:euclidean} exploits the connection to valued matroids via a problem-specific and self-contained combinatorial algorithm generating representative sets. Note that this technique results in the slightly worse dependence $2^{O(k\log k)}$ compared to $2^{O(b)}$ in Theorem~\ref{thm:graph-integer}.

In general, the continuous problem cannot be solved simply
by discretizing, for example, by introducing candidate points on a sufficiently fine grid: the exact solution would require introducing too many discrete candidate points. However, in the special case when the terminals are on a two dimensional integer grid of polynomial side length, then we can construct (nontrivially) a polynomially bounded set of candidate points that is sufficient for an exact optimum solution. In particular,
this gives fixed-parameter tractability on polynomially bounded grids.
\begin{restatable}{theorem}{continuousgridtheorem}
\label{cont:thm:integer-grid}
Given~\(n\) terminals on an \(L\times L\) integer grid in the plane and an integer
\(k\ge1\), a minimum-length continuous Euclidean \(k\)-Steiner tree can
be found deterministically in \mbox{\(2^{O(k\log k)}(n+L)^{O(1)}\)} time.
\end{restatable}

\paragraph{Computational models.}
We state our algorithmic running times in the real-RAM model,
with unit-time arithmetic, comparisons, and square roots.
It is possible to run these algorithms on a Turing machine, but this
requires care: even
for integer input coordinates, Euclidean distances are square roots of
integers, so comparing total lengths leads to the sum-of-square-roots
problem. This problem asks for the sign of a signed sum of square roots
of nonnegative integers; whether it admits a polynomial-time algorithm
in general remains open; see Eisenbrand, Haeberle, and
Singer~\cite{EisenbrandHaeberleSinger2024}.
However, sums with~\(t\) terms can be compared exactly in
\(2^{O(t)}N^{O(1)}\) bit operations, where~\(N\) is the total input
encoding length; see Burnikel, Fleischer, Mehlhorn, and
Schirra~\cite{BurnikelFleischerMehlhornSchirra2000} and
Subsection~\ref{sec:length-comparisons}.
The Turing-machine implementations
for the algorithms of Theorems~\ref{thm:euclidean} and
\ref{cont:thm:integer-grid} can be found in
Corollaries~\ref{cor:euclidean-bit-complexity} and
\ref{cont:cor:integer-grid-bits}, respectively.
In the running-time bounds, one simply replaces~\(n\), the number of
input points, by~\(N\), the total number of input bits.

\paragraph{Hardness.}
For general rational coordinates, the continuous problem is hard already
in the plane.
\begin{restatable}{theorem}{continuoushardnesstheorem}
\label{lowerI:thm:main}
The continuous planar Euclidean $k$-Steiner tree problem with
terminal set $P\subseteq\Q^2$ and rational length bound
$L\in\Q_{\ge0}$ is W[1]-hard parameterized by~$k$.
\end{restatable}

Following the construction and uniformly rescaling the coordinates,
one can ensure that~\(P\) lies on an integer grid of side length at most
\(f(k)n^{O(k)}\), for a computable function~\(f\). Thus, unless
\(\mathrm{FPT}=\mathrm{W}[1]\), the dependence on~\(L\) in
Theorem~\ref{cont:thm:integer-grid} cannot be eliminated.

For the discrete problem, hardness appears when the dimension grows,
as this allows vertices of Euclidean minimum spanning trees to have
high degree. In particular, already in dimension \(O(\log n)\),
the degree can grow polynomially with~\(n\).
\begin{restatable}{theorem}{discretehardnesstheorem}
\label{thm:hardness}
Discrete Euclidean \(k\)-Steiner Tree is W[1]-hard parameterized by~\(k\) in
dimension \(O(\log n)\).
\end{restatable}

\begin{remark}[Running-time lower bounds]
\label{rem:running-time-lower-bounds}
Under the Exponential Time Hypothesis (ETH), the reduction proving
Theorem~\ref{lowerI:thm:main} would exclude
\(f(k)n^{o(k)}\)-time algorithms for the continuous planar problem,
for every computable function~\(f\). In light of the recently reported
independent refutations of ETH~\cite{OpenAI2026ETH,Anthropic2026ETH}, we do not speculate about
revised running-time lower bounds in this paper.
\end{remark}

\section{Overview of the techniques}
\label{sec:algorithm-overview}
\label{sec:discrete-results}

\subsection{Overview of our algorithms}
We outline the main ideas behind the algorithms of Theorems~\ref{thm:euclidean} and~\ref{thm:graph-integer} and explain their connection to valuated matroids.

\begin{figure}[!b]
\centering
\begin{tikzpicture}[x=.92cm,y=.92cm,font=\small,
  omitted/.style={draw=black,line width=.45pt},
  retained/.style={draw=black,line width=1.7pt},
  forest/.style={draw=steinerred!70!white,line width=1.9pt}]
\coordinate (a) at (0,3.2);
\coordinate (b) at (0,2);
\coordinate (c) at (0,0);
\coordinate (d) at (2,2);
\coordinate (e) at (2,0);
\coordinate (f) at (5,0);
\coordinate (g) at (7,0);
\coordinate (h) at (10,0);
\coordinate (i) at (10,2);
\coordinate (j) at (12,0);
\coordinate (k) at (12,2);
\coordinate (l) at (12,3.2);
\coordinate (m) at (6,{sqrt(3)});
\coordinate (s1) at ({1/sqrt(3)},1);
\coordinate (s2) at ({2-1/sqrt(3)},1);
\coordinate (s3) at (6,{sqrt(3)/3});
\coordinate (s4) at ({10+1/sqrt(3)},1);
\coordinate (s5) at ({12-1/sqrt(3)},1);

\draw[omitted] (b)--(c)--(e)--(d)
               (f)--(m)--(g)
               (i)--(h)--(j)--(k);
\draw[retained] (a)--(b) (e)--(f) (g)--(h) (k)--(l);
\draw[forest] (b)--(s1)--(c) (s1)--(s2)
              (d)--(s2)--(e)
              (f)--(s3)--(g) (s3)--(m)
              (i)--(s4)--(h) (s4)--(s5)
              (k)--(s5)--(j);

\foreach \v/\pos in {a/above,b/left,c/below,d/above,e/below,
  f/below,g/below,h/below,i/above,j/below,k/right,l/above,m/above}
  \node[terminal,label=\pos:\(\v\)] at (\v) {};
\foreach \n/\labelshift in {1/3pt,2/-3pt,3/0pt,4/3pt,5/-3pt}
  \node[candidate,label={[xshift=\labelshift]below:\(s_\n\)}] at (s\n) {};
\node[text=steinerred] at (1,2.75) {\(F_1\)};
\node[text=steinerred] at (6,2.75) {\(F_2\)};
\node[text=steinerred] at (11,2.75) {\(F_3\)};
\node at (6,3.65) {\(T^*=F\cup\{ab,ef,gh,kl\}\)};

\begin{scope}[yshift=-1.0cm]
  \draw[omitted] (1,0)--(1.7,0);
  \node[anchor=west] at (1.85,0) {\(M\setminus T^*\)};
  \draw[retained] (4.7,0)--(5.4,0);
  \node[anchor=west] at (5.55,0) {\(M\cap T^*\)};
  \draw[forest] (8.4,0)--(9.1,0);
  \node[anchor=west] at (9.25,0) {forest~\(F\)};
\end{scope}
\end{tikzpicture}
\caption{A terminal minimum spanning tree~\(M\) with an attachment forest
\(F=F_1\cup F_2\cup F_3\), on thirteen terminals (circles) and five
candidates (red squares). Thin and thick black edges together form~\(M\).
The optimum solution~\(T^*\) uses every thick red edge of~\(F\) and the
thick black edges of~\(M\), omitting the thin black edges.}
\label{fig:mst-attached-forest}
\end{figure}
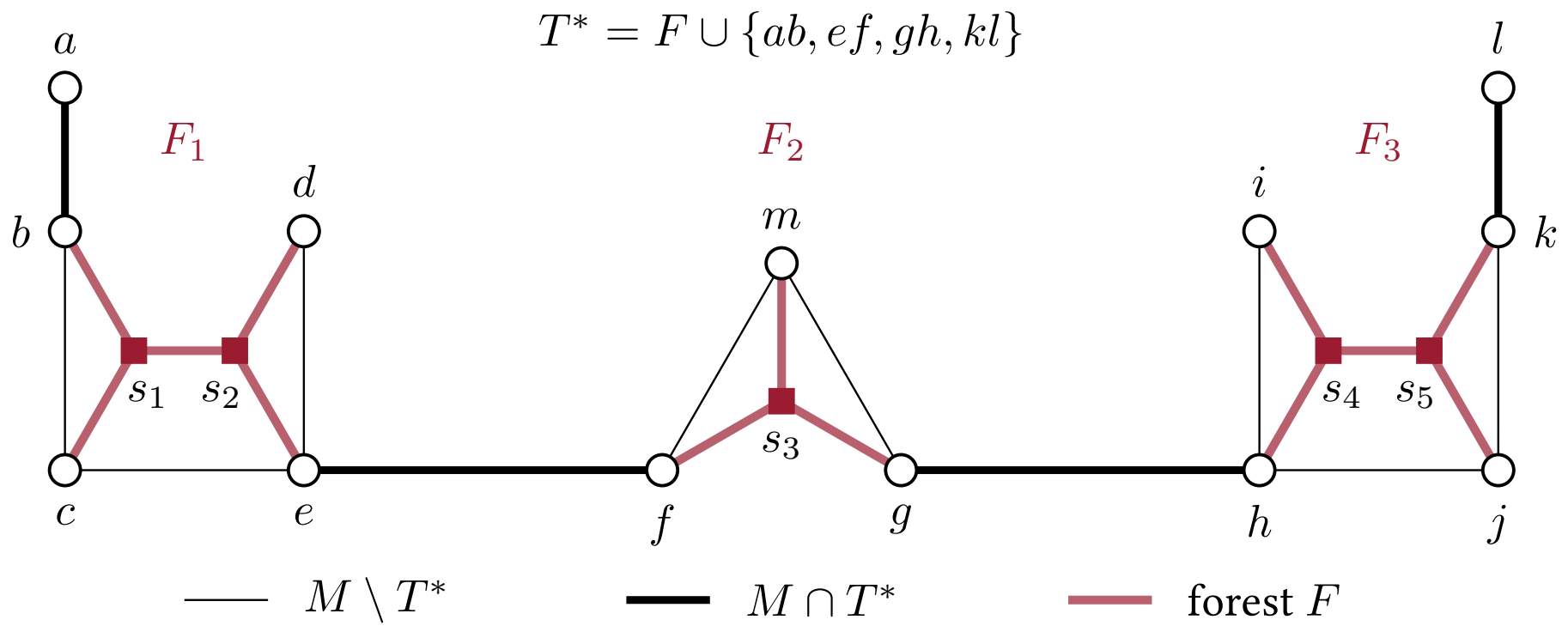

\paragraph{Minimum spanning tree with an attachment forest}
First, we reformulate the problem: instead of finding a large tree reaching all terminals, we modify a known large tree by attaching a small forest. Let us compute a minimum spanning tree~$M$ of the
terminals. An exchange argument shows that there is an optimum solution that consists of a subgraph of~$M$ and a forest~$F$ of Steiner edges, which we call the \emph{attachment forest}.
A standard geometric argument shows that, in a fixed dimension~$d$, the attachment forest~$F$ has at most $b=O(k)$ edges.
Figure~\ref{fig:mst-attached-forest} illustrates this decomposition.

Each component of~$F$ creates connections between some set~$A$ of vertices of~$M$, allowing us to remove some edges of~$M$ that create now-superfluous connections. We would like to understand how much we can decrease the total cost of~$M$ by such exchanges. If~$F$ is connected, then this decrease can be expressed in a particularly simple way.  Let~$\ell(u,v)$ be the largest edge weight on the unique~$u$--$v$ path
in~$M$ (also called the \emph{bottleneck} weight),  and let~$\Phi(A)$ be the minimum spanning tree weight on the attachment vertices~$A$ of~$F$ under this length measure. It can be shown that if~$F$ is connected, then the best completion of~$F$ has weight
exactly \begin{equation}w(M)+w(F)-\Phi(A).\label{eq:overviewphi}\end{equation} If~$F$ has multiple components, then the formula has to be extended by a further term handling the interaction between
the components, which we ignore in this overview. The main conceptual realization is that~$\Phi$ describes a valuated matroid, which allows us to bound the size of representative sets of~$\Phi$.

Let~$F$ be the attachment forest formed by the Steiner edges. For simplicity, let us assume that~$F$ is a tree and only the leaves of~$F$ are terminals; let~$A^*$ be this set of terminals and let $r=|A^*|$.
Consider a subtree~$T$ of~$F$ rooted at some vertex~$v$, with leaves in a set $A\subseteq A^*$ of~$p$ terminals, and having total weight~$w$. For a given~$v$ and~$A$, we can compute the minimum weight of such a tree~$T$ using the algorithm of Dreyfus and Wagner \cite{Dreyfus1971} in time $2^{O(p)}n^{O(1)}$. We can enumerate over all~$v$ and $p \le b$, but enumerating over all $n^{O(p)}$ sets~$A$ is not feasible.

However, we argue that it is not necessary to consider every such~$A$. Suppose that there is a tree~$T'$, also rooted at~$v$, having total weight~$w'$, and attached to a set~$A'$ of~$p$ terminals. How does the solution change if we modify~$F$ by replacing~$T$ at~$v$ by~$T'$, and then find the best completion of the resulting~$F'$? By \eqref{eq:overviewphi}, the change in the completion cost is exactly $w(F')-w(F)-(\Phi((A^*\setminus A)\cup A')-\Phi(A^*))$. By letting $B=A^*\setminus A$, this is positive only if $\Phi(A\cup B)-w>\Phi(A'\cup B)-w'$. In other words, the tree~$T'$ is needed only if there is some potential set~$B$ for which the score $\Phi(A'\cup B)-w'$ for~$T'$ is strictly less than the score $\Phi(A\cup B)-w$ of~$T$. Therefore, instead of considering the best~$T$ for every possible set~$A$, it is sufficient to consider a representative set of trees that, for every possible set~$B$ of size $q=r-p$, preserves the best tree~$T$ and set~$A$ under this score. The construction of such a representative set requires new ideas, as obviously we cannot consider each of the $n^{O(q)}$ possible sets~$B$.

\paragraph{Representative families}
In the classical disjointness setting, a representative subfamily of
\(p\)-element sets preserves the existence of a set disjoint from each
outside set of at most~\(q\) elements. Monien~\cite{Monien1985} used
this idea to find paths of prescribed length. In the setting of represented linear matroids,
the union with the outside set must also be independent; representative
families yield fixed-parameter algorithms in this setting as well
\cite{Marx2009,Fomin2016}. Weighted variants preserve the best weight
of a compatible input set, and already allow weights assigned to entire
sets rather than sums of element weights~\cite{Fomin2016}.
Our additional requirement is to preserve the score
\(\Phi(A\cup B)-w\): the term \(\Phi(A\cup B)\) depends jointly
on the partial choice and its extension, so it cannot in general be
absorbed into a fixed weight assigned to~\(A\).

Representative families in our setting are formally defined as follows.
We formulate the definition for any function~\(\Psi\) on completed
\(r\)-element sets over a ground set~\(U\). Our application is
\(\Psi=\Phi\) and \(U=P\); \(r\) is the number of terminal roles
in the auxiliary-tree structure considered by the algorithm.

A \emph{weighted family of \(p\)-element sets} is a finite family of pairs
\((A,w)\), where \(A\subseteq U\), \(\abs A=p\), and \(w\in\R\).
Different costs for the same set are allowed. Here \(0\le p\le r\),
and~\(r\) is the size of a completed set. The weight~\(w\) is arbitrary
and need not be additive over the elements of~\(A\).

\begin{definition}\label{def:representative}
A subfamily \(\widehat{\cA}\subseteq\cA\) is \emph{representative
for~\(\Psi\)} if, for every \(B\subseteq U\) with \(\abs B=r-p\),
\begin{equation}\label{eq:representative}
\max_{\substack{(A,w)\in\widehat{\cA}\\A\cap B=\varnothing}}
       \bigl(\Psi(A\cup B)-w\bigr)
=
\max_{\substack{(A,w)\in\cA\\A\cap B=\varnothing}}
       \bigl(\Psi(A\cup B)-w\bigr).
\end{equation}
An empty maximum is \(-\infty\), and \(-\infty-w=-\infty\).
\end{definition}

\paragraph{Dynamic programming and representative family bounds}
Our algorithm first guesses an abstract pattern representing the structure of the forest~$F$ and then follows the standard approach of bottom-up dynamic programming on a tree structure. For each subtree of the abstract pattern rooted at some branch vertex~$v$, we list a number of partial solutions: for each potential image~$v'$ of the branch vertex~$v$, we store a family of pairs $(A,w)$, where~$A$ is a subset of terminals and~$w$ is the minimum cost of a tree connecting the terminals in~$A$ and the vertex~$v'$.  In order to avoid storing too many such pairs, we keep only a representative family, in the sense discussed above.  This ensures that when we are combining the partial solutions for two subtrees meeting at the same branch vertex, the resulting solutions are also representative. There is an additional layer of complications arising from the fact that~$F$ may have multiple components.

 \paragraph{}
 The details of the dynamic programming algorithm are fairly standard, but we crucially rely on the fact that any family of terminal subsets of size~$p$ can be reduced to a bounded-size representative family with respect to compatibility to unknown subsets~$B$ of size $q=r-p$. We can prove this via two different routes.

\begin{itemize}
\item \textbf{Algebraic representation.} We show that~$\Phi$ can be represented by an $r\times n$ matrix where the columns correspond to the terminals and every entry is a univariate polynomial. The representation is in the sense of \emph{valued matroids} introduced by Dress and Wenzel~\cite{DressWenzel1990}: for any set~$A$ of~$r$ terminals, if we consider the $r\times r$ submatrix with columns corresponding to~$A$, the degree of its determinant is exactly~$\Phi(A)$. We prove general results that show, for any valuated matroid represented this way, any collection of $p$-element sets has a representative subfamily of size $\binom{r}{p}$ and this subfamily can be computed in time $2^{O(r)}n^{O(1)}$. Unfortunately, achieving this running time with the algorithmic framework is possible only if the values of~$\Phi(A)$ are polynomially bounded integers. The main obstacle is that we are using interpolation techniques on polynomials of degree~$\Phi(A)$, and the running time depends on the degree of the polynomial.

\item \textbf{Combinatorial proof.} We also present a self-contained combinatorial algorithm that computes a representative subfamily of size $2^{O(r\log r)}n^{O(1)}$. This larger dependence on~$r$ is the cause of the $2^{O(k\log k)}$ dependence in Theorem~\ref{thm:euclidean}. Additionally, the size bound has an extra $n^{O(1)}$ factor, which gives a much weaker combinatorial upper bound compared to $\binom{r}{p}$ in the previous paragraph. However, this is not a significant concern in our case, as the extra $n^{O(1)}$ can be absorbed into the running time and influences the final running time only polynomially.

\end{itemize}

Both approaches rely heavily on the definition of $\Phi$ as a minimum spanning tree under the bottleneck length function $\ell$. Specfically, our arguments follow how such a minimum spanning tree is obtained during Kruskal's algorithm. A merge tree compactly encodes the way the minimum spanning tree was found by respresenting all the clusters arising during the algorithm.  In the algebraic approach, the merge tree is used to construct the matrix representation of $\Phi$. In the combinatorial proof, the filtering algorithm that identifies a representative family operates on this merge tree.

While only the second approach is needed in the proof of Theorem~\ref{thm:euclidean}, the connection to valuated matroids and general results on representative families explain the ``real'' reason why this approach works.
Furthermore, the results developed in Section~\ref{sec:valuated-algorithm} work for any valuated matroid represented as a matrix of univariate polynomials, hence may find future use for other problems.

\paragraph{Discretizing the continuous planar problem}
The algorithm of Theorem~\ref{cont:thm:integer-grid} exploits the geometric
rigidity of an optimum attachment forest in the plane. In this continuous
setting, we can reduce the problem to considering trees whose internal
vertices have degree three and whose incident edges meet at angles of
\(2\pi/3\). Melzak's construction~\cite{Melzak1961} uses these angles
to successively replace pairs of leaves by auxiliary points using
rotations through multiples of \(\pi/3\). For any edge of such a tree,
this produces a straight segment on its supporting line, with endpoints
that are sums of rotated input terminals. Each such tree has at most \(k+2\)
terminal leaves, so, for input terminals on an \(L\times L\) integer grid,
both auxiliary endpoints belong to the set below, with the plane
identified with~\(\mathbb C\):
\[
 U_{k,L}=\left\{
 \frac{a+b\sqrt3}{2}+i\frac{c+d\sqrt3}{2}:
 a,b,c,d\in\Z,\quad
 \max\{\abs a,\abs b,\abs c,\abs d\}\le 2(k+2)L
 \right\}.
\]

The key observation is that the four integer coefficients are bounded
by \(O(kL)\), and hence \(\abs{U_{k,L}}=O((kL)^4)\). Consequently,
the collection~\(\mathcal L_{k,L}\) of lines through distinct pairs of
points of~\(U_{k,L}\) has polynomial size and contains the supporting
lines of all edges of an optimum attachment forest. Its Steiner points
can therefore be recovered as intersections of lines in
\(\mathcal L_{k,L}\). Taking all such intersections gives a candidate
set~\(\mathcal Q_{k,L}\) of size \(O((kL)^{16})\) containing all Steiner
points of an optimum solution. Applying our discrete algorithm
(Theorem~\ref{thm:euclidean}) to this candidate set yields the running
time \(2^{O(k\log k)}(n+L)^{O(1)}\), and thus an FPT algorithm when
\(L\) is polynomially bounded in~\(n\).

\subsection{Overview of our lower bounds}

\begin{figure}[tbp]
\centering
\begin{minipage}[c]{0.72\textwidth}
\centering
\scalebox{0.80}{%
\begin{tikzpicture}[x=1.20cm,y=1.20cm,font=\small]
\path[use as bounding box] (-4.8,-5.2) rectangle (5.05,5.2);
\coordinate (s0) at (-1.200888560,-0.520000000);
\coordinate (s1) at (1.699555720,-0.520000000);
\coordinate (s2) at (-2.200777490,1.211858429);
\coordinate (s3) at (-1.900555350,-1.731858429);
\coordinate (b1) at (3.450000000,1.991858429);
\coordinate (p1v0) at (4.350666420,1.471858429);
\coordinate (p1v1) at (3.675166605,1.861858429);
\coordinate (p1v2) at (3.224833395,2.121858429);
\coordinate (p1v3) at (2.774500185,2.381858429);
\coordinate (p1) at (p1v2);
\coordinate (b2) at (3.450000000,-1.991858429);
\coordinate (p2v0) at (2.774500185,-2.381858429);
\coordinate (p2v1) at (2.999666790,-2.251858429);
\coordinate (p2v2) at (3.675166605,-1.861858429);
\coordinate (p2v3) at (4.350666420,-1.471858429);
\coordinate (p2) at (p2v0);
\coordinate (b3) at (-3.450000000,1.991858429);
\coordinate (p3v0) at (-3.450000000,2.511858429);
\coordinate (p3v1) at (-3.450000000,1.731858429);
\coordinate (p3v2) at (-3.450000000,1.211858429);
\coordinate (p3v3) at (-3.450000000,0.951858429);
\coordinate (p3) at (p3v2);
\coordinate (b4) at (0.000000000,3.983716857);
\coordinate (p4v0) at (0.675499815,3.593716857);
\coordinate (p4v1) at (0.225166605,3.853716857);
\coordinate (p4v2) at (-0.450333210,4.243716857);
\coordinate (p4v3) at (-0.900666420,4.503716857);
\coordinate (p4) at (p4v2);
\coordinate (b5) at (0.000000000,-3.983716857);
\coordinate (p5v0) at (-0.675499815,-4.373716857);
\coordinate (p5v1) at (-0.450333210,-4.243716857);
\coordinate (p5v2) at (0.225166605,-3.853716857);
\coordinate (p5v3) at (0.900666420,-3.463716857);
\coordinate (p5) at (p5v1);
\coordinate (b6) at (-3.450000000,-1.991858429);
\coordinate (p6v0) at (-3.450000000,-0.951858429);
\coordinate (p6v1) at (-3.450000000,-1.731858429);
\coordinate (p6v2) at (-3.450000000,-2.511858429);
\coordinate (p6v3) at (-3.450000000,-2.771858429);
\coordinate (p6) at (p6v1);
\draw[core,line width=1.35pt] (s0)--(s1);
\draw[core,line width=1.35pt] (s0)--(s2);
\draw[core,line width=1.35pt] (s0)--(s3);
\draw[core,line width=1.35pt] (s1)--(p1);
\draw[chain,line width=1.65pt] (p1v0)--(p1v1)--(p1v2)--(p1v3);
\draw[core,line width=1.35pt] (s1)--(p2);
\draw[chain,line width=1.65pt] (p2v0)--(p2v1)--(p2v2)--(p2v3);
\draw[core,line width=1.35pt] (s2)--(p3);
\draw[chain,line width=1.65pt] (p3v0)--(p3v1)--(p3v2)--(p3v3);
\draw[core,line width=1.35pt] (s2)--(p4);
\draw[chain,line width=1.65pt] (p4v0)--(p4v1)--(p4v2)--(p4v3);
\draw[core,line width=1.35pt] (s3)--(p5);
\draw[chain,line width=1.65pt] (p5v0)--(p5v1)--(p5v2)--(p5v3);
\draw[core,line width=1.35pt] (s3)--(p6);
\draw[chain,line width=1.65pt] (p6v0)--(p6v1)--(p6v2)--(p6v3);
\node[anchorpoint,inner sep=2.8pt,line width=.8pt] at (b1) {};
\node[black!55,fill=white,inner sep=1pt] at (3.300000000,1.732050808) {\(b_1\)};
\node[continuous-terminal,inner sep=2.3pt,line width=.7pt] at (p1v0) {};
\node[text=black,fill=white,inner sep=.7pt] at (4.550666420,1.818268590) {\(-4\)};
\node[continuous-terminal,inner sep=2.3pt,line width=.7pt] at (p1v1) {};
\node[text=black,fill=white,inner sep=.7pt] at (3.875166605,2.208268590) {\(-1\)};
\node[selected,inner sep=2.9pt,line width=.9pt] at (p1v2) {};
\node[text=choicegreen!60!black,fill=white,inner sep=.7pt] at (3.424833395,2.468268590) {\(\mathbf{1}\)};
\node[continuous-terminal,inner sep=2.3pt,line width=.7pt] at (p1v3) {};
\node[text=black,fill=white,inner sep=.7pt] at (2.974500185,2.728268590) {\(3\)};
\node[choicegreen!60!black,fill=white,inner sep=.7pt] at (2.818327044,1.917768776) {\(p_1\)};
\node[chainorange!85!black,font=\normalsize] at (4.077583302,2.818864595) {\(P_1\)};
\node[anchorpoint,inner sep=2.8pt,line width=.8pt] at (b2) {};
\node[black!55,fill=white,inner sep=1pt] at (3.300000000,-1.732050808) {\(b_2\)};
\node[selected,inner sep=2.9pt,line width=.9pt] at (p2v0) {};
\node[text=choicegreen!60!black,fill=white,inner sep=.7pt] at (2.774500185,-2.820000000) {\(\mathbf{-3}\)};
\node[continuous-terminal,inner sep=2.3pt,line width=.7pt] at (p2v1) {};
\node[text=black,fill=white,inner sep=.7pt] at (3.199666790,-2.598268590) {\(-2\)};
\node[continuous-terminal,inner sep=2.3pt,line width=.7pt] at (p2v2) {};
\node[text=black,fill=white,inner sep=.7pt] at (3.875166605,-2.208268590) {\(1\)};
\node[continuous-terminal,inner sep=2.3pt,line width=.7pt] at (p2v3) {};
\node[text=black,fill=white,inner sep=.7pt] at (4.550666420,-1.818268590) {\(4\)};
\node[choicegreen!60!black,fill=white,inner sep=.7pt] at (2.367993834,-2.177768775) {\(p_2\)};
\node[chainorange!85!black,font=\normalsize] at (4.077583302,-2.818864595) {\(P_2\)};
\node[anchorpoint,inner sep=2.8pt,line width=.8pt] at (b3) {};
\node[black!55,fill=white,inner sep=1pt] at (-3.150000000,1.991858429) {\(b_3\)};
\node[continuous-terminal,inner sep=2.3pt,line width=.7pt] at (p3v0) {};
\node[text=black,fill=white,inner sep=.7pt] at (-3.850000000,2.511858429) {\(-2\)};
\node[continuous-terminal,inner sep=2.3pt,line width=.7pt] at (p3v1) {};
\node[text=black,fill=white,inner sep=.7pt] at (-3.850000000,1.731858429) {\(1\)};
\node[selected,inner sep=2.9pt,line width=.9pt] at (p3v2) {};
\node[text=choicegreen!60!black,fill=white,inner sep=.7pt] at (-3.850000000,1.211858429) {\(\mathbf{3}\)};
\node[continuous-terminal,inner sep=2.3pt,line width=.7pt] at (p3v3) {};
\node[text=black,fill=white,inner sep=.7pt] at (-3.850000000,0.951858429) {\(4\)};
\node[choicegreen!60!black,fill=white,inner sep=.7pt] at (-3.070000000,1.461858429) {\(p_3\)};
\node[chainorange!85!black,font=\normalsize] at (-4.480000000,1.731858429) {\(P_3\)};
\node[anchorpoint,inner sep=2.8pt,line width=.8pt] at (b4) {};
\node[black!55,fill=white,inner sep=1pt] at (-0.150000000,3.723909236) {\(b_4\)};
\node[continuous-terminal,inner sep=2.3pt,line width=.7pt] at (p4v0) {};
\node[text=black,fill=white,inner sep=.7pt] at (0.875499815,3.940127019) {\(-3\)};
\node[continuous-terminal,inner sep=2.3pt,line width=.7pt] at (p4v1) {};
\node[text=black,fill=white,inner sep=.7pt] at (0.425166605,4.200127019) {\(-1\)};
\node[selected,inner sep=2.9pt,line width=.9pt] at (p4v2) {};
\node[text=choicegreen!60!black,fill=white,inner sep=.7pt] at (-0.250333210,4.590127019) {\(\mathbf{2}\)};
\node[continuous-terminal,inner sep=2.3pt,line width=.7pt] at (p4v3) {};
\node[text=black,fill=white,inner sep=.7pt] at (-0.700666420,4.850127019) {\(4\)};
\node[choicegreen!60!black,fill=white,inner sep=.7pt] at (-0.856839561,4.039627204) {\(p_4\)};
\node[chainorange!85!black,font=\normalsize] at (0.402416698,4.940723023) {\(P_4\)};
\node[anchorpoint,inner sep=2.8pt,line width=.8pt] at (b5) {};
\node[black!55,fill=white,inner sep=1pt] at (-0.150000000,-3.723909236) {\(b_5\)};
\node[continuous-terminal,inner sep=2.3pt,line width=.7pt] at (p5v0) {};
\node[text=black,fill=white,inner sep=.7pt] at (-0.675499815,-4.820000000) {\(-3\)};
\node[selected,inner sep=2.9pt,line width=.9pt] at (p5v1) {};
\node[text=choicegreen!60!black,fill=white,inner sep=.7pt] at (-0.250333210,-4.590127019) {\(\mathbf{-2}\)};
\node[continuous-terminal,inner sep=2.3pt,line width=.7pt] at (p5v2) {};
\node[text=black,fill=white,inner sep=.7pt] at (0.425166605,-4.200127019) {\(1\)};
\node[continuous-terminal,inner sep=2.3pt,line width=.7pt] at (p5v3) {};
\node[text=black,fill=white,inner sep=.7pt] at (1.100666420,-3.810127019) {\(4\)};
\node[choicegreen!60!black,fill=white,inner sep=.7pt] at (-0.856839561,-4.039627204) {\(p_5\)};
\node[chainorange!85!black,font=\normalsize] at (0.627583302,-4.810723023) {\(P_5\)};
\node[anchorpoint,inner sep=2.8pt,line width=.8pt] at (b6) {};
\node[black!55,fill=white,inner sep=1pt] at (-3.150000000,-1.991858429) {\(b_6\)};
\node[continuous-terminal,inner sep=2.3pt,line width=.7pt] at (p6v0) {};
\node[text=black,fill=white,inner sep=.7pt] at (-3.850000000,-0.951858429) {\(-4\)};
\node[selected,inner sep=2.9pt,line width=.9pt] at (p6v1) {};
\node[text=choicegreen!60!black,fill=white,inner sep=.7pt] at (-3.850000000,-1.731858429) {\(\mathbf{-1}\)};
\node[continuous-terminal,inner sep=2.3pt,line width=.7pt] at (p6v2) {};
\node[text=black,fill=white,inner sep=.7pt] at (-3.850000000,-2.511858429) {\(2\)};
\node[continuous-terminal,inner sep=2.3pt,line width=.7pt] at (p6v3) {};
\node[text=black,fill=white,inner sep=.7pt] at (-3.850000000,-2.771858429) {\(3\)};
\node[choicegreen!60!black,fill=white,inner sep=.7pt] at (-3.070000000,-1.481858429) {\(p_6\)};
\node[chainorange!85!black,font=\normalsize] at (-4.480000000,-1.861858429) {\(P_6\)};
\node[steiner,inner sep=2.8pt] at (s0) {};
\node[treeblue,fill=white,inner sep=.7pt] at (-0.850888560,-0.150000000) {\(s_0\)};
\node[steiner,inner sep=2.8pt] at (s1) {};
\node[treeblue,fill=white,inner sep=.7pt] at (1.359555720,-0.150000000) {\(s_1\)};
\node[steiner,inner sep=2.8pt] at (s2) {};
\node[treeblue,fill=white,inner sep=.7pt] at (-2.550777490,1.541858429) {\(s_2\)};
\node[steiner,inner sep=2.8pt] at (s3) {};
\node[treeblue,fill=white,inner sep=.7pt] at (-2.250555350,-1.431858429) {\(s_3\)};
\end{tikzpicture}
}
\end{minipage}\hfill
\begin{minipage}[c]{0.25\textwidth}
\small
\begin{tabular}{@{}l@{}}
\(A_1=\{-4,-1,\textcolor{choicegreen}{\underline{1}},3\}\)\\[8pt]
\(A_2=\{\textcolor{choicegreen}{\underline{-3}},-2,1,4\}\)\\[8pt]
\(A_3=\{-2,1,\textcolor{choicegreen}{\underline{3}},4\}\)\\[8pt]
\(A_4=\{-3,-1,\textcolor{choicegreen}{\underline{2}},4\}\)\\[8pt]
\(A_5=\{-3,\textcolor{choicegreen}{\underline{-2}},1,4\}\)\\[8pt]
\(A_6=\{-4,\textcolor{choicegreen}{\underline{-1}},2,3\}\)
\end{tabular}
\end{minipage}
\caption{Six input sets with Steiner budget $k=4$. Each black chain
$P_i$ represents $A_i$ near its gray anchor $b_i$. The green terminals
correspond to the underlined integers at right, whose sum is zero.
The red edges show the connecting tree $T'$ for these attachments.
The drawing is schematic; the anchors need not be terminals of the
new instance.}
\label{lowerI:fig:overview}
\end{figure}
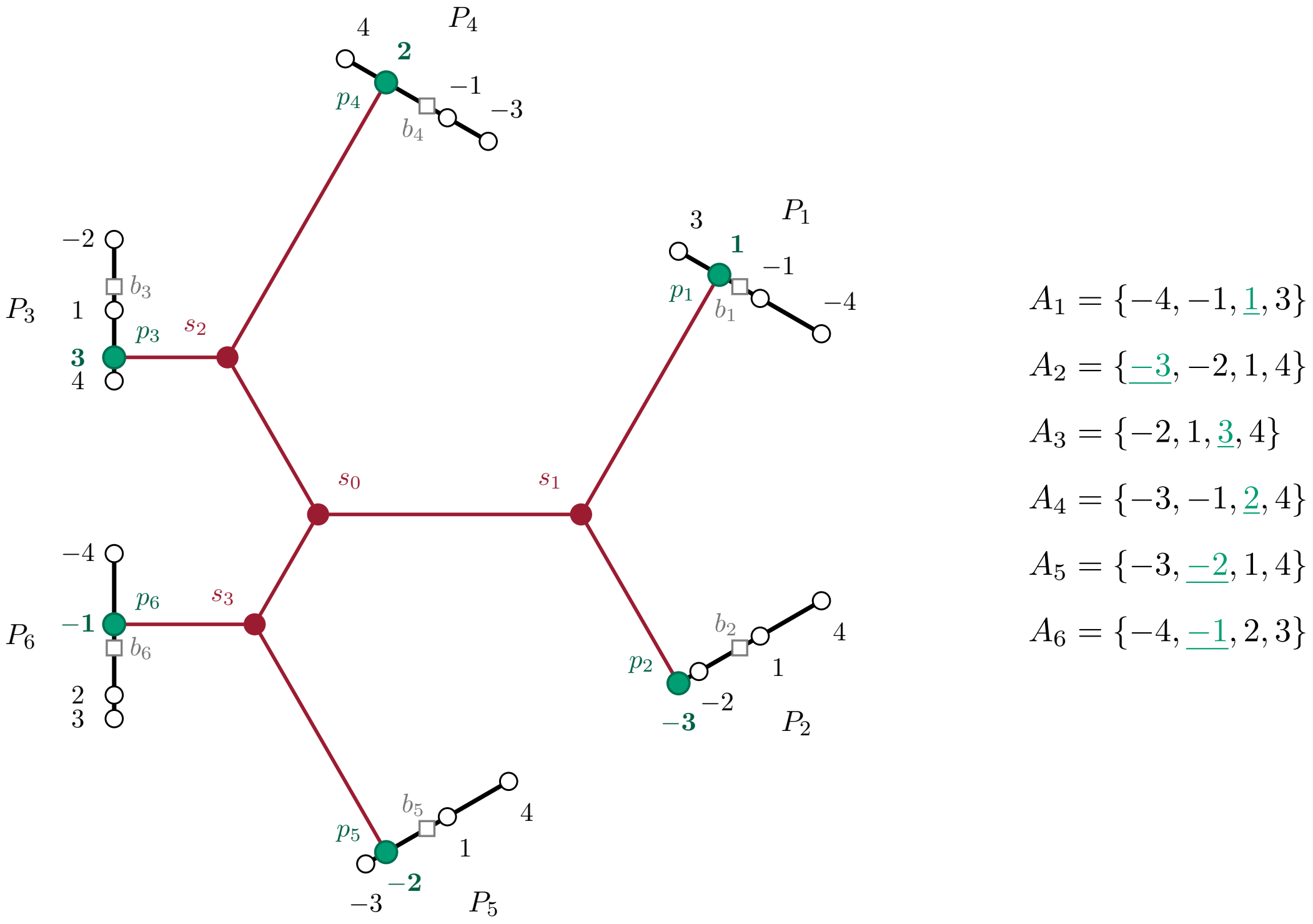

\paragraph{Continuous $k$-Steiner tree in the plane.}
In~\Cref{lowerI:sec:overview}, we prove that Continuous Euclidean $k$-Steiner Tree is W[1]-hard in
the plane by reducing from $r$-Sum. In $r$-Sum, we are given integer
sets $A_1,\ldots,A_r$ and ask whether we can choose one $a_i\in A_i$
from each set so that $\sum_i a_i=0$. Set $k=r-2$. We construct
points $b_1,\ldots,b_r$ whose unique Steiner minimal tree~$T$ has
exactly~$k$ Steiner points and has each~$b_i$ as a leaf
(see Figure~\ref{lowerI:fig:overview}). Let~$u_i$
point along the leaf edge of~$T$ toward~$b_i$, and let~$u_i^\perp$
be its counterclockwise rotation by~$\pi/2$. For one sufficiently
small $\varepsilon>0$, we place the terminals
$P_i=\{b_i+\varepsilon a u_i^\perp:a\in A_i\}$ near~$b_i$.
Thus the collinear terminals in~$P_i$ represent the integers in~$A_i$. We call the segments between consecutive terminals of~$P_i$
its \emph{chain}. The constructed instance has terminal set
$P=\bigcup_i P_i$, Steiner-point budget~$k$, and length bound
$\ell+c$, where $\ell=w(T)$ and~$c$ is the total length of the
chains. Figure~\ref{lowerI:fig:overview} shows the chains and one
chosen terminal on each of them.

We first establish the following structural lemma, whose formal version is
Lemma~\ref{lowerI:lem:clusters}.

\begin{informallemma}[Informal version]
For small enough \(\varepsilon>0\), some optimum consists of all chain edges
and a tree~\(T'\) with the topology of~\(T\), meeting each chain~\(P_i\)
at exactly one terminal~\(p_i\).
\end{informallemma}

Thus each input set contributes one chosen attachment. Write these
attachments as \(p_i=b_i+t_i u_i^\perp\), where \(t_i=\varepsilon a_i\)
and \(a_i\in A_i\). Consider a tree~\(R\) obtained from~\(T\) by moving
each leaf~\(b_i\) to~\(p_i\) and placing its internal vertices freely,
while preserving all adjacencies.

Orient the edges of~\(T\) arbitrarily and use the corresponding
orientations in~\(R\). The signed projections of the edges of~\(R\)
onto their reference directions sum to exactly~\(\ell\). Projecting
instead onto the perpendicular directions gives the sum \(\sum_i t_i\).
In both sums, the internal vertex positions cancel because the three
outward unit directions at each Steiner point of~\(T\) sum to zero.
The triangle inequality therefore gives \(w(R)\geq\ell\), with strict
inequality when \(\sum_i t_i\neq0\).

When \(\sum_i t_i=0\), a realization of length exactly~\(\ell\) can be
constructed by placing the Steiner points from pairs of leaves toward
the center. Since the chains have total length~\(c\), the constructed
instance has a solution of length at most \(\ell+c\) if and only if
the chosen integers satisfy \(\sum_i a_i=0\).

\paragraph{Discrete $k$-Steiner tree in high-dimensional space.} In~\Cref{sec:hardness}, we prove that Discrete Euclidean $k$-Steiner Tree is W[1]-hard in
$O(\log n)$ dimensions by reducing from Independent Set on a regular
graph~$G$ of degree~$\Delta$.
Our aim is to make the length bound enforce a choice of~$k$ independent
vertices. Since~$G$ is regular, every selected vertex is incident to
the same number of graph edges. We arrange that a covered graph edge gives
the same reduction in tree length whether one or both endpoints are selected. Thus choosing
adjacent vertices loses a potential saving.

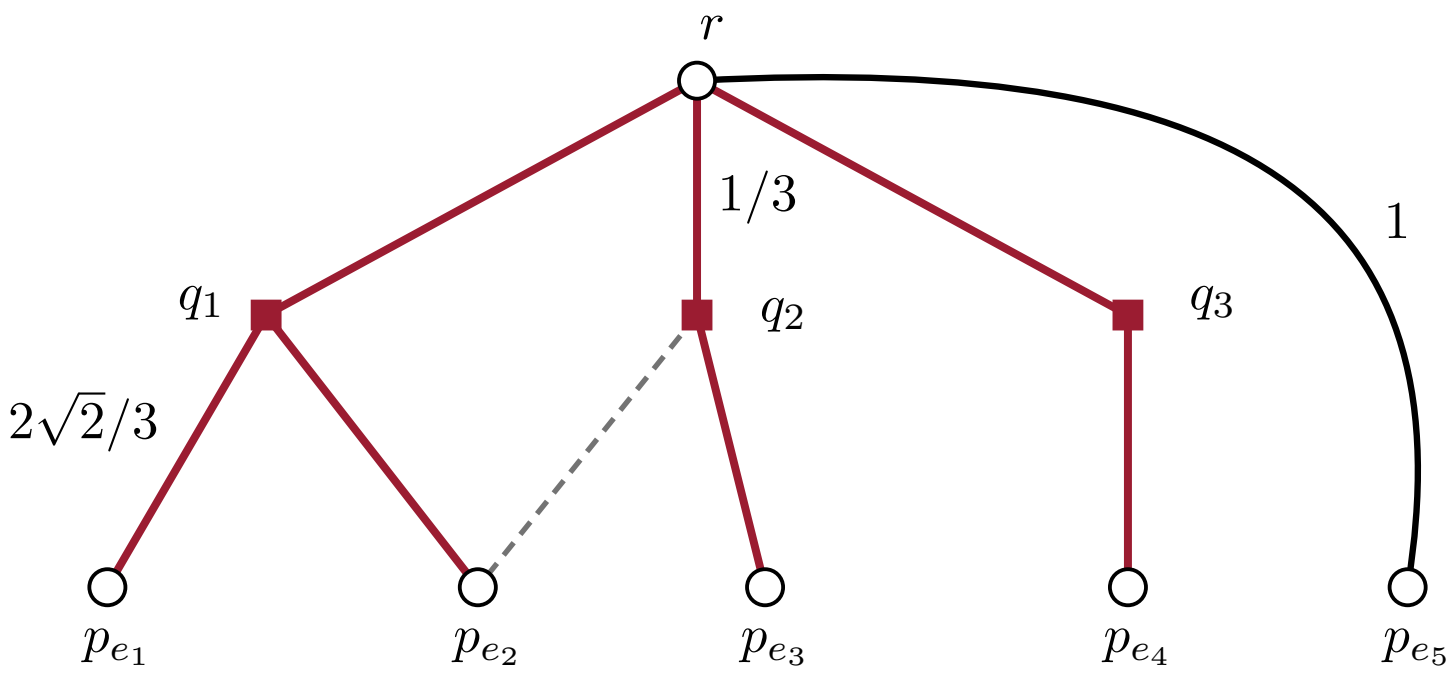
\begin{figure}[t]
\centering
\begin{tikzpicture}[x=1cm,y=1cm,font=\small]
\path[use as bounding box] (-4.95,-0.63) rectangle (5.30,3.85);
\coordinate (r) at (0,3.35);
\coordinate (q1) at (-2.85,1.80);
\coordinate (q2) at (0,1.80);
\coordinate (q3) at (2.85,1.80);
\coordinate (e1) at (-3.90,0);
\coordinate (e2) at (-1.45,0);
\coordinate (e3) at (0.45,0);
\coordinate (e4) at (2.85,0);
\coordinate (e5) at (4.70,0);
\draw[realedge] (r)--(q1) (r)--(q2) (r)--(q3);
\draw[realedge] (q1)--(e1) (q1)--(e2) (q2)--(e3) (q3)--(e4);
\draw[draw=black!55,densely dashed,line width=1pt] (q2)--(e2);
\draw[treeedge] (r) .. controls (3.75,3.55) and (5.10,2.45) .. (e5);
\node[fill=white,inner sep=1pt] at (0.40,2.58) {$1/3$};
\node[fill=white,inner sep=1pt] at (-4.06,1.10) {$2\sqrt2/3$};
\node[fill=white,inner sep=1pt] at (4.63,2.42) {$1$};
\node[terminal] at (r) {};
\node[candidate] at (q1) {};
\node[candidate] at (q2) {};
\node[candidate] at (q3) {};
\foreach \j in {1,...,5} \node[terminal] at (e\j) {};
\node[anchor=south] at (0.10,3.49) {$r$};
\node[anchor=east,xshift=1pt] at (-3.02,1.88) {$q_1$};
\node[anchor=west] at (0.28,1.80) {$q_2$};
\node[anchor=west] at (3.12,1.88) {$q_3$};
\foreach \j in {1,...,5}
  \node[anchor=north] at ([xshift=2pt,yshift=-4pt]e\j) {$p_{e_\j}$};
\end{tikzpicture}
\caption{MST connections for three selected candidates (red squares).
Steiner edges joining selected candidates to the root have length $1/3$.
The terminals $p_{e_1},\ldots,p_{e_4}$ join selected candidates by Steiner
edges of length $2\sqrt2/3$, while~$p_{e_5}$ joins the root by a backbone
edge of length $1$. The dashed Steiner edge to $p_{e_2}$ is an equally
short alternative, but only one attachment can be used. The drawing
is not to scale.}
\label{fig:coverage}
\label{fig:coverage-overview}
\end{figure}

We create a candidate $q_v$ for each vertex $v$, a terminal $p_e$
for each edge $e$, and a root terminal $r$. Each candidate is closer
to $r$ than to any other candidate. Each edge terminal is closer to
its endpoint candidates than to $r$, and closer to $r$ than to all
other candidates and edge terminals. Nearly orthogonal vectors in
two blocks of $O(\log n)$ coordinates give these distances. The first
block encodes edge--candidate incidence. The second sets the edge
terminals' common root distance and keeps them far apart.
Figure~\ref{fig:coverage} shows the resulting
connections.

These distances determine the minimum spanning tree for any selected
set~$S$ of candidates. Each selected candidate~$q_v\in S$ joins the
root~$r$ by a Steiner edge~$rq_v$. For a graph edge~$e=uv$, if at least
one of the candidates~$q_u,q_v$ belongs to~$S$, its terminal~$p_e$
joins one such selected candidate by a Steiner edge~$p_eq_u$ or~$p_eq_v$.
If neither candidate is selected,~$p_e$ joins~$r$ by a backbone
edge~$p_er$. By the choice of the constants in the construction, for each covered graph edge $e$, the Steiner edge at~$p_e$ reduces
the tree's length by $1-2\sqrt{2}/3$ compared with the backbone edge from~$p_e$ to~$r$.
Since~$G$ is regular,~$S$ covers exactly $\Delta|S|-|E(S)|$ graph edges,
where $E(S)=\{uv\in E(G):q_u,q_v\in S\}$. If both~$q_u$ and~$q_v$
are selected for~$e=uv$,~$p_e$ still uses only one connection, so the reduction
in length is counted once. We set the length bound~$\ell$ to the cost of
selecting~$k$ candidates for pairwise nonadjacent vertices. With the chosen
constants, the tree is longer than~$\ell$ if $|S|<k$ or $E(S)\ne\varnothing$.
Selecting an independent set of size~$k$ meets the bound~$\ell$, and any
selection that meets it gives an independent set of size~$k$.

\section{The structure of a solution}\label{sec:structure}

Fix a minimum spanning tree \(M\) of \(G[P]\). Every solution consists
of a forest \(F\) of Steiner edges and a forest of
backbone edges. Lemma~\ref{lem:exchange} shows that the latter
can be chosen from \(M\). We will express the best completion cost in
terms of the terminals touched by \(F\).

For a graph or an edge set \(H\), write \(w(H)\) for its total edge
weight.
We handle \(P=\varnothing\), \(\abs P=1\), and \(k=0\) directly, and hence
assume \(\abs P\ge2\) and \(k\ge1\).

For \(u,v\in P\), write \(M[u,v]\) for the unique path
in \(M\) from \(u\) to \(v\).
The exchange argument below is also the basis of the prescribed-forest
completion algorithms of Brazil et al.~\cite{Brazil2015}.

For now, imagine that the Steiner edges of a solution
have already been chosen. Deleting its backbone edges leaves
a forest $F$: every remaining edge touches a candidate, and every component
contains a terminal through which it can connect to the rest of the solution.

\begin{lemma}\label{lem:exchange}
Let \(F\) be a forest of Steiner edges with a terminal in each component.
Some minimum-weight tree on \(P\cup V(F)\) with Steiner edges exactly
\(F\) has all backbone edges in \(M\).
\end{lemma}
\begin{proof}
Take a minimum-weight tree satisfying the stated conditions. If it has
a backbone edge \(uv\notin E(M)\), perform the following exchange.
Delete \(uv\). Some edge \(e\) of the path \(M[u,v]\) crosses the resulting
cut. The minimum-spanning-tree cycle property gives \(w(e)\le w(uv)\).
Adding \(e\) restores a tree, preserves \(F\), and does not increase its
weight. The crossing edge \(e\) was not already present after
the deletion, since all remaining edges have both endpoints on
the same side of that cut. The number of backbone
edges outside \(M\) decreases by one. Repeating this step therefore
terminates at another such minimum-weight tree using only
edges of \(M\) outside \(F\).
\end{proof}

For fixed \(F\), contract its components in \(M\cup F\) and compute an MST.
Expanding the components and adding \(w(F)\) gives a minimum-weight tree
with Steiner edges exactly \(F\). It remains to find a good \(F\)
without enumerating its vertex choices.

\subsection{The geometric property}

In the Euclidean setting, we can bound the size of the attachment forest in terms of the number of selected candidates. The following
standard packing property is the only geometric fact used by the algorithm; see also Monma and Suri~\cite[p.~273]{Monma1992}.

\begin{lemma}\label{lem:degree}
In fixed dimension, Euclidean minimum spanning trees have bounded degree.
Hence any such tree with at most \(k\) candidates has \(O(k)\) Steiner edges.
\end{lemma}
\begin{proof}
Two edges incident to the same vertex make an angle of at least
\(\pi/3\). Otherwise the edge joining their other endpoints is
strictly shorter than the longer incident edge, contradicting the
cycle property. Normalize the incident directions to the unit sphere.
Their pairwise distances are at least one. Open balls of radius
\(1/2\) about these directions are disjoint and lie in a ball of radius
\(3/2\). Comparing volumes shows that the maximum degree is at most
\(3^d\) in dimension \(d\), a constant for fixed dimension. Summing the degrees at the selected candidates proves the
second assertion.
\end{proof}

By the degree bound, an MST on the terminals and the candidates chosen
by an optimum has \(O(k)\) Steiner edges, regardless of its total size.
Lemma~\ref{lem:exchange} preserves these edges, so the graph algorithm
may use \(b=O(k)\) in fixed dimension. The attachment forest may still
have several components (Figure~\ref{fig:mst-attached-forest}).

\subsection{The attachment value and the completion formula}

By Lemma~\ref{lem:exchange}, we may assume that all backbone edges
of a solution belong to \(M\). Its Steiner edges and their endpoints
form the \emph{attachment forest} \(F\), whose connected components are
the \emph{Steiner components}; its \emph{attachment set} is
\(A=V(F)\cap P\).
For a graph \(H\), write \(\cc(H)\) for its number of connected
components. For a nonempty attachment forest \(F\), each component contains at least one terminal from \(P\); write these components as \(F_1,\ldots,F_{\cc(F)}\), and put
\(A_i=V(F_i)\cap P\).
A \emph{completion} of \(F\) is a tree spanning \(P\cup(V(F)\cap Q)\)
that contains \(F\) and whose other edges are backbone edges.
Let \(\opt(F)\) denote the minimum weight of a completion.
The completion must span all of \(P\), including terminals outside
\(A\); it adds only backbone edges, so its Steiner edges are exactly
those of \(F\).

We now express the minimum completion weight using the fixed terminal
tree \(M\). The function \(\Phi\) measures the saving obtained by
joining a set of terminals into one component; an additional term
will account for an attachment forest with several components.

For \(u,v\in P\), define the bottleneck length
\[
 \ell(u,v)=\max_{e\in M[u,v]}w(e),\qquad \ell(u,u)=0.
\]
This is the first threshold at which~\(u\) and~\(v\) become
connected when we insert the edges of~\(M\) in order of weight.
For two attachment terminals, it is also the weight of the heaviest
edge that can be deleted from their path once they are connected
through a Steiner component.
It satisfies the ultrametric inequality
\(\ell(u,v)\le\max\{\ell(u,x),\ell(x,v)\}\).
Indeed, every edge of \(M[u,v]\) belongs to
\(M[u,x]\cup M[x,v]\), so its weight is bounded by the larger
of those two path maxima.
Distinct terminals may have bottleneck length zero.
For a nonempty set \(A\subseteq P\), define
\begin{equation}\label{eq:phi-definition}
 \Phi(A)=w\bigl(\MST(A,\ell)\bigr).
\end{equation}
Here \((A,\ell)\) is the complete graph on~\(A\) with edge weights~\(\ell\).
Set \(\Phi(\varnothing)=0\); also \(\Phi(A)=0\) when \(\abs A=1\).
The completion formula \eqref{eq:completion-connected} will show that a single-component attachment
forest with attachment set~\(A\) saves exactly~\(\Phi(A)\) in
backbone-edge weight. Its net improvement over~\(M\) is therefore
\(\Phi(A)-w(F)\), since its own edges must also be paid for.

Consider Kruskal's algorithm, which processes edges in increasing
weight order and adds an edge whenever it joins two distinct components.
As the weight threshold increases, we count the components of its forest
after all edges up to that threshold have been processed.
For a weighted graph~\(H\), let \(H_{\le t}\) be the spanning subgraph
with all vertices of~\(H\) and exactly its edges of weight at most~\(t\).
The following  identity expresses the MST weight in terms of these counts .

\begin{lemma}[Threshold formula for MST weight]\label{lem:phi-threshold}
Let~\(H\) be a  connected graph with nonnegative edge weights. Then
\begin{equation}\label{eq:mst-threshold}
 w\bigl(\MST(H)\bigr)
 =\int_0^\infty\bigl(\cc(H_{\le t})-1\bigr)\,dt.
\end{equation}
\end{lemma}
\begin{proof}
After Kruskal's algorithm has processed all edges of weight at most~\(t\), its forest has the same components as \(H_{\le t}\).
It therefore adds exactly \(\cc(H_{\le t})-1\) further edges, all
heavier than~\(t\). Integrating this count over all thresholds
counts each MST edge of weight~\(w\) for exactly~\(w\) units,
and gives \eqref{eq:mst-threshold}.
\end{proof}

For nonempty \(X\subseteq P\), let \(\cc_X(t)\) be the number of
components of \(M_{\le t}\) containing at least one vertex of~\(X\). Two terminals are in
the same such component exactly when their bottleneck length is
at most~\(t\). Hence \((X,\ell)_{\le t}\) has \(\cc_X(t)\)
components. Thus Equation~\eqref{eq:mst-threshold} applies to
\(\Phi(X)=w(\MST(X,\ell))\) with threshold component count
\(\cc_X(t)\).

For connected~$F$, the cost of the minimum completion has a particularly simple formula:

\begin{lemma}[Completion formula for connected~\(F\)]
\label{lem:completion-connected}
If~\(F\) is connected, then
\begin{equation}\label{eq:completion-connected}
 \opt(F)=w(M)+w(F)-\Phi(A).
\end{equation}
\end{lemma}
\begin{proof}
By Lemma~\ref{lem:exchange}, we may choose the remaining
edges from~\(M\), so their minimum total weight is the MST weight
of the graph obtained by contracting~\(F\) in \(M\cup F\).
Since~\(F\) is connected, contracting it merges all \(\cc_A(t)\)
components containing at least one vertex of~\(A\) into one; the other \(\cc(M_{\le t})-\cc_A(t)\)
components remain unchanged. Thus the contracted graph has
\(\cc(M_{\le t})-\cc_A(t)+1\) components at threshold~\(t\).

As observed above, \((A,\ell)_{\le t}\) has exactly \(\cc_A(t)\) components.
By Equation~\eqref{eq:mst-threshold}, the remaining edge weight is
\[
 \int_0^\infty\bigl((\cc(M_{\le t})-\cc_A(t)+1)-1\bigr)\,dt
 =\int_0^\infty\bigl((\cc(M_{\le t})-1)-(\cc_A(t)-1)\bigr)\,dt
 =w(M)-\Phi(A).
\]
Here the two terms are the MST weights of~\(M\) and \((A,\ell)\),
respectively, by \eqref{eq:mst-threshold}. Adding the fixed cost~\(w(F)\)
proves \eqref{eq:completion-connected}.
\end{proof}

For a forest with several components, an additional term accounts
for the cost of connecting those components. The next lemma gives the general formula \eqref{eq:completion}.
Recall that \(F_1,\ldots,F_{\cc(F)}\) have attachment sets
\(A_1,\ldots,A_{\cc(F)}\), with union~\(A\).
Define the \emph{component graph} \(C_F\) to be the complete graph with vertex set
\(\{1,\ldots,\cc(F)\}\) and edge weight
\[
 \min_{u\in A_i,\ v\in A_j}\ell(u,v)
 \quad\text{on }ij.
\]
Its edge weight is the first threshold at which a terminal-tree
component contains a terminal from~\(A_i\) and a terminal from~\(A_j\). Thus~\(C_F\) records
how the already connected components of~\(F\) become joined as
backbone edges are added.

The following lemma is illustrated in Example~\ref{ex:six} below.

\begin{lemma}[Completion formula]\label{lem:completion}
For every such forest~\(F\),
\begin{equation}\label{eq:completion}
 \opt(F)=w(M)+w(F)-\Phi(A)+w\bigl(\MST(C_F)\bigr).
\end{equation}
\end{lemma}
\begin{proof}
Fix a threshold \(t\ge0\).
Contract the components of~\(F\) in \(M\cup F\); loops can
be discarded and parallel edges retained. The cost~\(w(F)\) is
fixed, so we seek an MST using the remaining backbone edges.
Of the \(\cc(M_{\le t})\) terminal-tree
components, \(\cc(M_{\le t})-\cc_A(t)\) contain no vertex of~\(A\) and remain unchanged.
The other components merge into \(\cc((C_F)_{\le t})\) groups. To see this, form the
bipartite graph between components of~\(F\) and components of
\(M_{\le t}\) containing at least one vertex of~\(A\), with an edge for each nonempty intersection.
Two components of~\(F\) have a common neighbor exactly when their edge
in~\(C_F\) has weight at most~\(t\). Two vertices of \((C_F)_{\le t}\) are connected if and only if their
corresponding Steiner-component vertices are connected in the bipartite graph .

By Lemma~\ref{lem:exchange}, the remaining edges can be chosen from~\(M\).
The contracted graph has \(\cc(M_{\le t})-\cc_A(t)+\cc((C_F)_{\le t})\) components at threshold~\(t\). Equation~\eqref{eq:mst-threshold} therefore gives
\begin{equation}\label{eq:completion-integral}
\begin{aligned}
 \opt(F)-w(F)
 &=\int_0^\infty\bigl(\cc(M_{\le t})-\cc_A(t)+\cc((C_F)_{\le t})-1\bigr)\,dt\\
 &=\int_0^\infty\bigl((\cc(M_{\le t})-1)-(\cc_A(t)-1)+(\cc((C_F)_{\le t})-1)\bigr)\,dt\\
 &=w(M)-\Phi(A)+w\bigl(\MST(C_F)\bigr).
\end{aligned}
\end{equation}
The last equality in \eqref{eq:completion-integral} applies \eqref{eq:mst-threshold} to~\(M\), \((A,\ell)\),
and~\(C_F\), whose threshold component counts are respectively
\(\cc(M_{\le t})\), \(\cc_A(t)\), and \(\cc((C_F)_{\le t})\). This proves \eqref{eq:completion}.
\end{proof}

\begin{example}\label{ex:six}
Let~\(M\) be the path \(a,b,c,d,e,f\), with edge weights
\(1,3,1,5,1\), so \(w(M)=11\). Suppose that \(F=F_1\cup F_2\)
has two components with attachment sets
\[
 A_1=\{a,c,e\},\qquad A_2=\{b,d,f\},\qquad
 A=A_1\cup A_2=\{a,b,c,d,e,f\}.
\]
The bottleneck distances give
\[
 \Phi(A_1)=3+5=8,\qquad
 \Phi(A_2)=3+5=8,\qquad
 \Phi(A)=1+3+1+5+1=11.
\]
Applying Equation~\eqref{eq:completion-connected} to each component separately gives
\[
 \opt(F_1)=11+w(F_1)-8=w(F_1)+3,\qquad
 \opt(F_2)=11+w(F_2)-8=w(F_2)+3.
\]
In each case, the three weight-one edges of~\(M\) complete
\(F_i\) to a tree spanning all six terminals.

For both components together, contracting~\(F_1\) and~\(F_2\)
leaves five parallel backbone edges of weights \(1,3,1,5,1\).
The component graph has two vertices joined by an edge of weight
one, and hence
\[
 \opt(F_1\cup F_2)
 =11+w(F_1)+w(F_2)-11+1
 =w(F_1)+w(F_2)+1.
\]
Each component alone saves eight in backbone-edge weight relative
to~\(M\), but together they save only ten. Adding their individual
savings would give sixteen, overcounting by six.
\end{example}

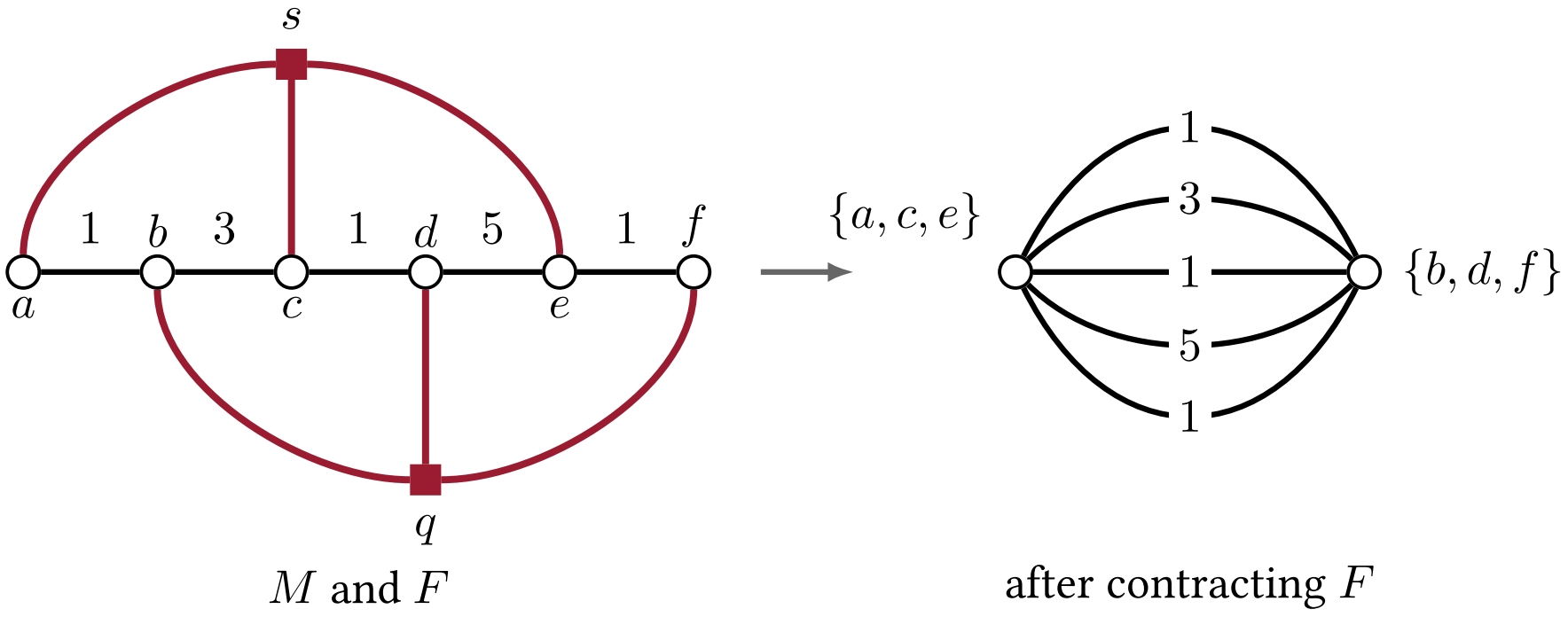
\begin{figure}[t]
\centering
\begin{tikzpicture}[line width=1.2pt,x=1cm,y=1cm,smalllabel]
 \foreach \x/\v/\side in {0/a/below,1/b/above,2/c/below,3/d/above,4/e/below,5/f/above}
  \node[terminal,label={[fill=white,inner sep=1pt]\side=3pt:\(\v\)}] (\v) at (\x,0) {};
 \foreach \u/\v/\w in {a/b/1,b/c/3,c/d/1,d/e/5,e/f/1}
  \draw[treeedge] (\u)--node[midway,above=4pt,fill=white,inner sep=1.5pt]{\(\w\)}(\v);
 \node[candidate,label=above:\(s\)] (s) at (2,1.55) {};
 \node[candidate,label=below:\(q\)] (q) at (3,-1.55) {};
 \begin{scope}[on background layer]
  \draw[realedge] (a) .. controls (0,.85) and (1.1,1.55) .. (s)
    (e) .. controls (4,.85) and (2.9,1.55) .. (s) (s)--(c);
  \draw[realedge] (b) .. controls (1,-.85) and (2.1,-1.55) .. (q)
    (f) .. controls (5,-.85) and (3.9,-1.55) .. (q) (q)--(d);
 \end{scope}
 \node at (2.5,-2.35) {\(M\) and~\(F\)};
 \draw[-{Latex[length=2mm]},black!60,line width=1.2pt] (5.5,0)--(6.2,0);
 \node[terminal,label={above left=3pt:\(\{a,c,e\}\)}] (ace) at (7.4,0) {};
 \node[terminal,label={right=3pt:\(\{b,d,f\}\)}] (bdf) at (10,0) {};
 \foreach \y/\w in {1.4/1,.7/3,0/1,-.7/5,-1.4/1}
  \draw[treeedge] (ace) .. controls (8.1,\y) and (9.3,\y) ..
   node[midway,fill=white,inner sep=2pt]{\(\w\)} (bdf);
 \node at (8.7,-2.35) {after contracting~\(F\)};
\end{tikzpicture}
\caption{The Steiner components  need not contribute independent
 savings. The backbone edges (black) belong to the terminal tree, and the
Steiner edges (dark red) form the attachment forest. Only one of the three
weight-one backbone edges can be kept after contraction.}\label{fig:completion}
\end{figure}

\subsection{Representative families for the attachment value}
\label{sec:phi-algorithms-overview}
The completion formula \eqref{eq:completion} separates the fixed terminal-tree cost~\(w(M)\) from the cost of the selected edges and the saving~\(\Phi\).
In Section~\ref{sec:joining-components}, we will incorporate the term
\(w(\MST(C_F))\) into the edge cost of a small auxiliary tree
(Lemma~\ref{lem:augmented}). Suppose a partial realization of this tree
has attachment set~\(A\) and weight~\(w\), and fix an outside realization
with attachment set~\(B\). Once its edges and the joining edges are
fixed, the objective has the form \(\text{constant}+w-\Phi(A\cup B)\).
Thus minimizing it amounts to maximizing \(\Phi(A\cup B)-w\),
subject to \(A\cap B=\varnothing\) and the other compatibility conditions.
Keeping only the cheapest partial choice, or the one with the largest~\(\Phi(A)\), is insufficient: different outside sets may favor different
partial choices.
Recall from Section~\ref{sec:algorithm-overview} that a representative family keeps an optimal partial choice for every
possible~\(B\), without knowing in advance which~\(B\) will be used.

\begin{example}\label{ex:continuations}
Return to the terminal tree of Example~\ref{ex:six}. Consider three
partial choices, with attachment sets \(\{a\}\), \(\{c\}\), and \(\{e\}\),
of weights one, two, and three. Their values after adding one more
terminal are as follows.
\[
\begin{array}{c@{\quad}c@{\quad}ccc}
\toprule
A&w&\Phi(A\cup\{b\})-w&
 \Phi(A\cup\{d\})-w&\Phi(A\cup\{f\})-w\\
\midrule
\{a\}&1&0&2&4\\
\{c\}&2&1&-1&3\\
\{e\}&3&2&2&-2\\
\bottomrule
\end{array}
\]
For every extension, the representative family must retain a choice
attaining the highest completed score. Different extensions may favor
different choices, so the retained family must preserve these maxima
simultaneously.
\end{example}

We use two deterministic constructions of representative families.
The combinatorial construction applies to arbitrary nonnegative real
edge weights and allows larger representative families to obtain the
running time used by our main algorithm.

\begin{restatable}[Combinatorial algorithm for representative families]{theorem}{compressiontheorem}\label{thm:phi-tree-separation}
Let~\(M\) be a tree on a set~\(P\) of~\(n\) vertices where edges
have non-negative weights. Let \(1\le r\le n\) and \(0\le p\le r\),
and let~\(\cA\) be a nonempty family of weighted \(p\)-element
subsets of~\(P\). Let~\(\Phi\) be defined as in
\eqref{eq:phi-definition}, with respect to~\(M\).
A representative subfamily of~\(\cA\) with respect to~\(\Phi\) of
size \(2^{O(r\log r)}n^{O(1)}\) can be constructed deterministically
in \(2^{O(r\log r)}\lvert\cA\rvert n^{O(1)}\) time on the real RAM.\space
\end{restatable}

Theorem~\ref{thm:phi-tree-separation} is proved in
Section~\ref{sec:phi-tree-separation}. Section~\ref{sec:algorithm}
uses this algorithm to prove our main result, Theorem~\ref{thm:euclidean}.
As alluded to in Section~\ref{sec:algorithm-overview}, for arbitrary real
edge weights we do not know how to construct representative families
of size \(\binom rp\) in \(2^{O(r)}|\cA|n^{O(1)}\) time.

\begin{restatable}[Algebraic algorithm for integer weights]{theorem}{integerrepresentativetheorem}
\label{thm:representative-integer}
Let~\(M\) be a tree on a set~\(P\) of~\(n\) vertices where edges
have integer weights in \([0,W]\). Let \(1\le r\le n\) and \(0\le p\le r\),
and let~\(\cA\) be a nonempty family of weighted \(p\)-element
subsets of~\(P\) with rational costs of at most~\(b\) bits. Let~\(\Phi\) be defined as in
\eqref{eq:phi-definition}, with respect to~\(M\).
A representative subfamily of size at most \(\binom rp\)
can be constructed by a deterministic algebraic algorithm in
\(2^{O(r)}|\cA|(n+W+b)^{O(1)}\) bit operations.
\end{restatable}

Theorem~\ref{thm:representative-integer} is proved in
Subsection~\ref{sec:representatives}. There we establish a more general
result for valuated matroids represented by polynomial matrices and
apply it to the matrix for~\(\Phi\) constructed in
Subsection~\ref{sec:phi-deterministic-representation}.
The integer-weight algorithm is used to obtain
Theorem~\ref{thm:graph-integer}.

\subsection{The merge tree}
\label{sec:merge-tree}

Many of the combinatorial results in this paper depend on minimum spanning tree cost
and its various interpretations. Equation~\eqref{eq:mst-threshold} gives this cost as an integral.
Another very useful viewpoint is the merge tree, which records the sequence of merges in Kruskal's algorithm.

The \emph{merge tree} \(\merge_M\) of~\(M\) records Kruskal's algorithm the following way.
Its leaves are the terminals. An internal vertex represents a
component created when some components merge, and its \emph{height}
is the weight at which that merge occurs. At each edge-weight threshold,
create one internal vertex for each newly formed component, with its
previous components as children. Thus internal vertices may have more
than two children. A vertex can be identified with its
set \(C\subseteq P\) of descendant leaves, called its \emph{cluster}.
Write~\(h(C)\) for its height, with singleton heights zero.
Clusters are laminar: any two are disjoint or one contains the other.
The root~\(\rho\) has cluster~\(P\). The height of the least common
ancestor of two distinct terminals \(u,v\) is~\(\ell(u,v)\).
Give each merge-tree edge length equal to its parent's height minus
its child's height. All lengths are nonnegative.
The construction also applies when~\(M\) is any tree with
nonnegative edge weights.

For nonempty \(X\subseteq P\), let \(\merge_M(X)\) be the union of the
paths in \(\merge_M\) from~\(\rho\) to the leaves in~\(X\). Its length
\(\operatorname{len}(\merge_M(X))\) counts each edge of the union once.

\begin{lemma}[Path-union formula]\label{lem:phi-path-union}
For every nonempty \(X\subseteq P\),
\begin{equation}\label{eq:phi-path-union}
 \Phi(X)=\operatorname{len}(\merge_M(X))-h(\rho).
\end{equation}
\end{lemma}
\begin{proof}
At a height~\(t\) strictly between consecutive merge heights,
\(\merge_M(X)\) has \(\cc_X(t)\) branches crossing that height. Hence
\begin{equation}\label{eq:merge-union-integral}
 \operatorname{len}(\merge_M(X))=\int_0^{h(\rho)}\cc_X(t)\,dt.
\end{equation}
Since \(\cc_X(t)=1\) above the root height, subtracting~\(h(\rho)\)
from \eqref{eq:merge-union-integral} gives~\(\Phi(X)\) by Equation~\eqref{eq:mst-threshold}.
Zero-length edges and equal merge heights do not affect the integral.
\end{proof}

A single terminal contributes zero; additional terminals contribute
branches beyond one root-to-leaf path. This interpretation is closely
related to phylogenetic diversity and its determinant
representations~\cite{Iriarte2010,Manon2011}.

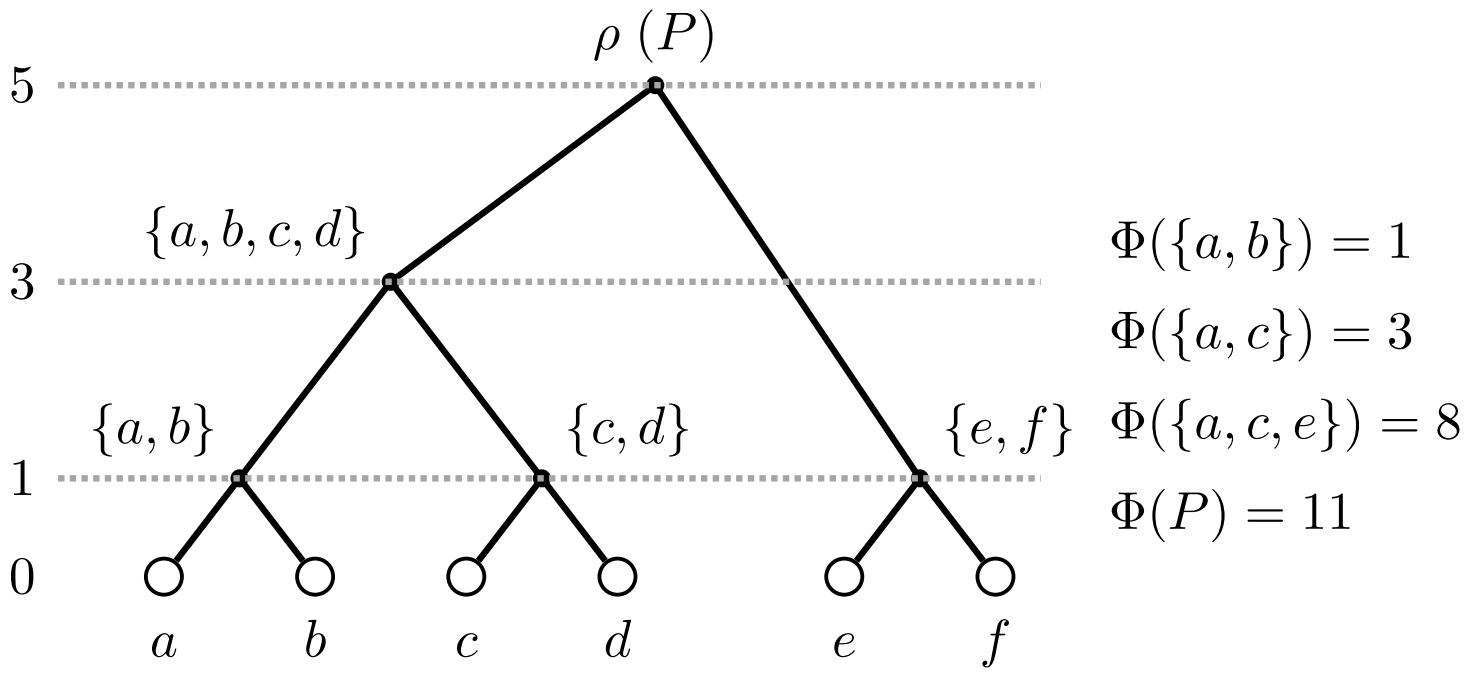
\begin{figure}[t]
\centering
\begin{tikzpicture}[line width=1.2pt,x=1cm,y=.65cm,smalllabel,
 every label/.append style={text height=1.5ex,text depth=.25ex}]
 \foreach \x/\v in {0/a,1/b,2/c,3/d,4.5/e,5.5/f}
  \node[terminal,label=below:\(\v\)] (\v) at (\x,0) {};
 \coordinate (ab) at (.5,1);
 \coordinate (cd) at (2.5,1);
 \coordinate (ef) at (5,1);
 \coordinate (abcd) at (1.5,3);
 \coordinate (root) at (3.25,5);
 \draw[treeedge] (a)--(ab)--(b) (c)--(cd)--(d) (e)--(ef)--(f)
  (ab)--(abcd)--(cd) (abcd)--(root)--(ef);
 \foreach \v in {ab,cd,ef,abcd,root} \fill (\v) circle (1.7pt);
 \node[above left,text height=1.8ex,text depth=.5ex] at (ab) {\(\{a,b\}\)};
 \node[above right,text height=1.8ex,text depth=.5ex] at (cd) {\(\{c,d\}\)};
 \node[above right,text height=1.8ex,text depth=.5ex] at (ef) {\(\{e,f\}\)};
 \node[above left] at (abcd) {\(\{a,b,c,d\}\)};
 \node[above] at (root) {\(\rho\; (P)\)};
 \foreach \h in {1,3,5} {
  \draw[densely dotted,black!35] (-.7,\h)--(5.8,\h);
  \node[left] at (-.7,\h) {\(\h\)};
 }
 \node[left] at (-.7,0) {\(0\)};
 \node[anchor=west,align=left] at (6.1,2)
  {\(\Phi(\{a,b\})=1\)\\[5pt]\(\Phi(\{a,c\})=3\)\\[5pt]
   \(\Phi(\{a,c,e\})=8\)\\[5pt]\(\Phi(P)=11\)};
\end{tikzpicture}
\caption{The merge tree of the six-terminal path with edge weights
\(1,3,1,5,1\). The height of the smallest cluster containing both terminals
is their bottleneck length.}\label{fig:merge}
\end{figure}

The merge tree also gives a simple way to find the minimum spanning tree corresponding to
the value \(\Phi(A)\) for a set of terminals \(A\): somewhat surprisingly,
a minimum spanning tree is formed by a path visiting $A$ in the left-to-right order as they appear in
the merge tree. This also implies (see Lemma~\ref{lem:phi-ordered-path} below)
that we can also evaluate \(\Phi(A)\) by going through the terminals in $A$ in this order
and summing bottleneck lengths between consecutive members of \(A\).

Fix an order of the children at each merge-tree vertex, and list
its leaves \(v_1,\ldots,v_n\) in depth-first order. Every cluster
is a consecutive interval in this order.
We use the depth-first traversal only to order the leaves; joining
consecutive selected leaves creates a simple path in the complete graph
\((A,\ell)\). Put
\[
 d_s=\ell(v_s,v_{s+1})\qquad(1\le s<n).
\]

\begin{lemma}[An ordered path realizes the attachment value]
\label{lem:phi-ordered-path}
Let \(A=\{v_{j_1},\ldots,v_{j_r}\}\), where
\(j_1<\cdots<j_r\). In the complete graph \((A,\ell)\), the edges joining consecutive
terminals in this order form a minimum spanning tree . In particular,
\begin{equation}\label{eq:phi-dfs-adjacencies}
 \Phi(A)=\sum_{a=1}^{r-1}\ell(v_{j_a},v_{j_{a+1}})
        =\sum_{a=1}^{r-1}\max_{j_a\le s<j_{a+1}}d_s.
\end{equation}
\end{lemma}
\begin{proof}
At each threshold~\(t\), the components of \(M_{\le t}\) are
clusters and hence intervals in the depth-first order. Those containing at least one terminal from~\(A\) partition its ordered list into \(\cc_A(t)\) consecutive
nonempty blocks. Consecutive selected terminals have bottleneck
distance greater than~\(t\) exactly when they lie in different
blocks. Thus the constructed path has exactly \(\cc_A(t)-1\) edges
that are heavier than~\(t\). Integrating and using
Equation~\eqref{eq:mst-threshold} proves that its weight is~\(\Phi(A)\),
so it is an MST.

For the second equality, the smallest cluster containing both terminals contains their entire interval in the leaf order.
Every intervening consecutive bottleneck distance is at most the
height of this cluster. The endpoints belong to different children
of the cluster, so some consecutive pair in their interval crosses
between its children and attains that height. The maximum in each
interval is therefore the bottleneck distance of its endpoints.
\end{proof}

\section{The fixed-parameter algorithm}\label{sec:algorithm}

Our algorithm is based on an auxiliary tree, called an augmented tree,
which we define below. Using the completion formula \eqref{eq:completion},
we reduce the problem to searching for realizations of these trees.
For each augmented tree, the dynamic program works bottom up, combining
partial realizations, and after combining the child subtrees it compresses
the resulting family to a smaller representative family in the sense of
Definition~\ref{def:representative}.

Section~\ref{sec:phi-tree-separation} provides a deterministic combinatorial
routine for the compression step (Theorem~\ref{thm:phi-tree-separation}).
This routine applies to arbitrary nonnegative real edge weights; using it
in the dynamic program yields Theorem~\ref{thm:euclidean}. Here we present
and analyze the dynamic program, treating this compression routine as a
black box.
\compressiontheorem*

\subsection[Augmented trees]{Augmented trees}\label{sec:joining-components}

For each pair of distinct terminals \(u,v\), introduce a \emph{virtual edge}
\(uv\) of weight~\(\ell(u,v)\). These are auxiliary edges, whose weights
need not equal the weights of the corresponding edges in~\(G\); they are
available even when \(uv\) is not an edge of~\(G\).

An \emph{augmented tree} is a tree~\(T\) on \(A\cup S\), where
\(\varnothing\ne A\subseteq P\) is a set of terminals and
\(\varnothing\ne S\subseteq Q\) is a set of candidates. Its edges are
of two types: Steiner edges with their original weights, and virtual
edges between terminals in~\(A\). Every terminal in~\(A\) must have
a neighbor in~\(S\). The weight~\(w(T)\) is the sum of the weights
of both types of edges.

\par
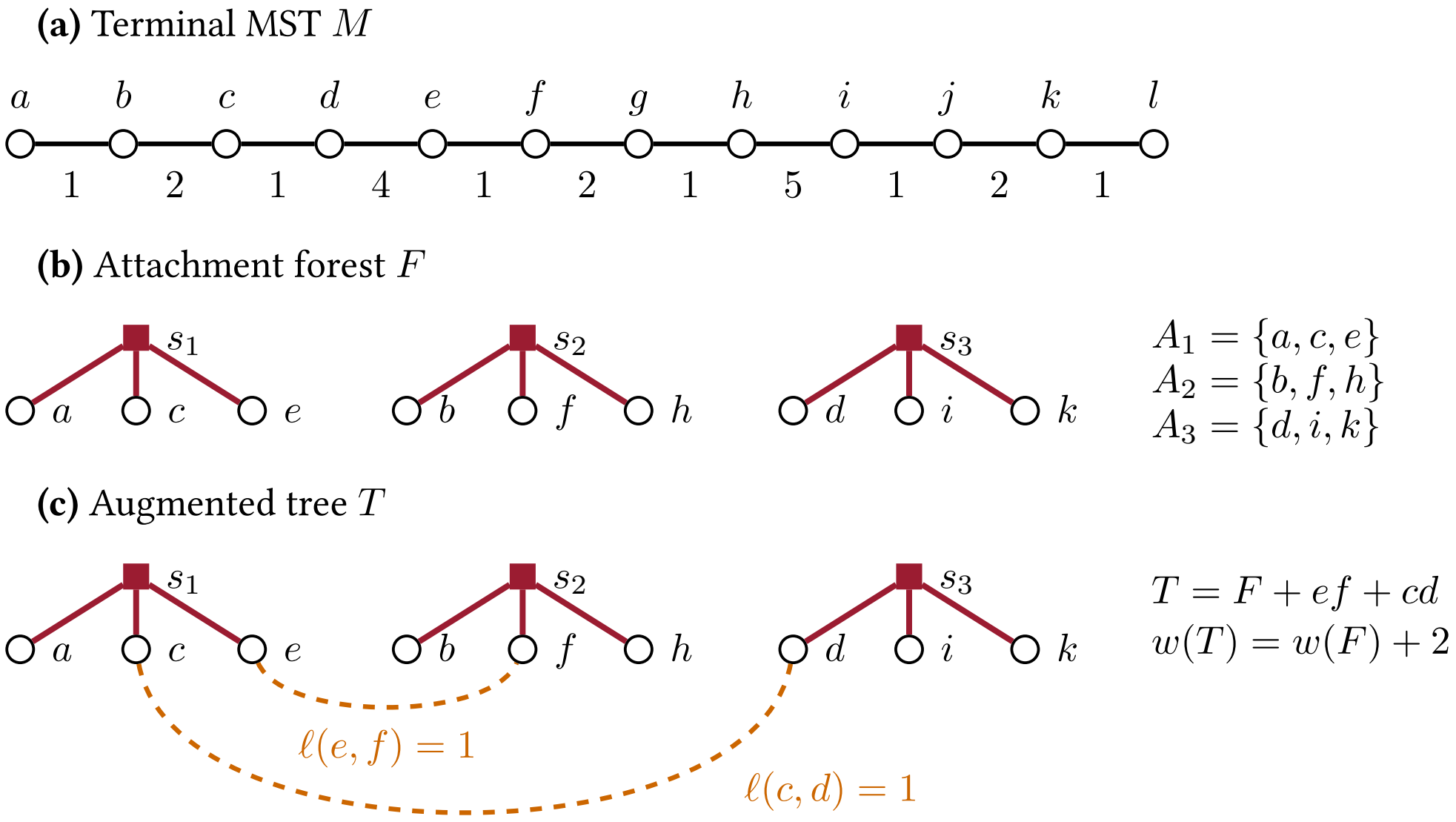
\begin{figure}[htbp]
\centering
\begin{tikzpicture}[line width=1.2pt,x=1.15cm,y=1cm,smalllabel,
 every label/.append style={text height=1.5ex,text depth=.25ex}]
 \node[anchor=west] at (0,1.05) {\textbf{(a)} Terminal MST~\(M\)};
 \foreach \v [count=\j from 0] in {a,b,c,d,e,f,g,h,i,j,k,l} {
  \node[terminal,label=above:\(\v\)] (M\v) at (.8*\j,0) {};
 }
 \foreach \u/\v/\w in {a/b/1,b/c/2,c/d/1,d/e/4,e/f/1,f/g/2,g/h/1,h/i/5,i/j/1,j/k/2,k/l/1}
  \draw[treeedge] (M\u)--node[below=3pt]{\(\w\)}(M\v);
 \foreach \offset/\prefix/\panel in {-2.38/F/b,-4.51/T/c} {
  \begin{scope}[yshift=\offset cm]
   \node[anchor=west] at (0,1.28) {\textbf{(\panel)}
       \ifnum\pdfstrcmp{\prefix}{F}=0 Attachment forest~\(F\)
       \else Augmented tree~\(T\)\fi};
   \foreach \base/\u/\v/\w/\s in {0/a/c/e/s_1,3/b/f/h/s_2,6/d/i/k/s_3} {
    \node[terminal,label={right=1pt:\(\u\)}] (\prefix\u) at (\base,0) {};
    \node[terminal,label={right=1pt:\(\v\)}] (\prefix\v) at (\base+.9,0) {};
    \node[terminal,label={right=1pt:\(\w\)}] (\prefix\w) at (\base+1.8,0) {};
    \node[candidate,label={right=1pt:\(\s\)}] (\prefix\s) at (\base+.9,.65) {};
    \draw[realedge] (\prefix\u)--(\prefix\s)--(\prefix\v)
                   (\prefix\s)--(\prefix\w);
   }
   \ifnum\pdfstrcmp{\prefix}{F}=0
    \node[anchor=west] at (8.65,.65) {\(A_1=\{a,c,e\}\)};
    \node[anchor=west] at (8.65,.25) {\(A_2=\{b,f,h\}\)};
    \node[anchor=west] at (8.65,-.15) {\(A_3=\{d,i,k\}\)};
   \else
    \node[anchor=west] at (8.65,.5) {\(T=F+ef+cd\)};
    \node[anchor=west] at (8.65,.05) {\(w(T)=w(F)+2\)};
   \fi
  \end{scope}
 }
 \draw[virtualedge] (Te) .. controls (2.05,-5.16) and (3.65,-5.16) ..
   node[pos=.5,below=1pt,text=orange!80!black]{\(\ell(e,f)=1\)} (Tf);
 \draw[virtualedge] (Tc) .. controls (1.2,-6.41) and (5.7,-6.41) ..
   node[pos=.82,below right=1pt,text=orange!80!black]{\(\ell(c,d)=1\)} (Td);
\end{tikzpicture}
\caption{Constructing an augmented tree with three Steiner
components and twelve terminals. Panel (a) shows the fixed terminal
MST~\(M\), with backbone edges (black) and their weights indicated. Panels (b) and (c) show the
attachment forest and the augmented tree, respectively; squares are
candidates and circles are terminals. Steiner edges (dark red) form the
attachment forest. The dashed orange virtual edges
\(ef\) and \(cd\) have bottleneck weight one in~\(M\), and join the
three components with minimum total virtual weight.}
\label{fig:augmented-tree}
\end{figure}

Deleting the virtual edges leaves an attachment forest~\(F\) with attachment
set~\(A\). The virtual edges join the components of~\(F\) into a single
tree. We will show that they can be chosen with total weight
\(w(\MST(C_F))\), incorporating the component-joining term of the
completion formula \eqref{eq:completion} into~\(w(T)\).
Figure~\ref{fig:augmented-tree} illustrates this construction.

The following lemma shows that the problem can be formulated as finding an augmented
tree minimizing $w(T)-\Phi(A)$.
\begin{lemma}[Augmented trees]\label{lem:augmented}
Let~\(F\) be a nonempty attachment forest such that each connected component
contains at least one terminal from~\(P\), and let~\(A\) be its attachment set. One can add
\(\cc(F)-1\) virtual edges to obtain an augmented tree~\(T\) such that
\begin{equation}\label{eq:augmented-completion}
 \opt(F)=w(M)+w(T)-\Phi(A).
\end{equation}
Conversely, let~\(T\) be any augmented tree with terminal set~\(A\)
and attachment forest~\(F\). Then
\begin{equation}\label{eq:upper}
 w(M)+w(T)-\Phi(A)\ge\opt(F).
\end{equation}
\end{lemma}
\begin{proof}
Take an MST of~\(C_F\). For each of its edges \(ij\), choose endpoints
in \(A_i,A_j\) attaining its weight and add the corresponding virtual
edge. The union with~\(F\) is a tree, and \eqref{eq:augmented-completion} follows
from Equation~\eqref{eq:completion}.

For the converse, every component of~\(F\) contains a terminal;
otherwise that component could not be joined to the rest of~\(T\) by
virtual edges. Every component also contains a candidate,
by the condition on terminal neighbors. After contracting~\(F\), the
virtual edges form a tree on its components. Each has weight at least
the corresponding edge of~\(C_F\). Their total weight is therefore at
least \(w(\MST(C_F))\), which proves \eqref{eq:upper}.
\end{proof}

If an optimum attachment forest has at most~\(b\) edges, it has at most~\(b\) attachment vertices and at most~\(b\) candidate vertices.
Lemma~\ref{lem:augmented} reduces the problem to trees on at most \(2b\)
vertices. Every augmented tree yields a feasible completion of weight
at most \(w(M)+w(T)-\Phi(A)\), and an optimum attachment forest yields equality.
The value~\(w(M)\) is fixed, so the algorithm need only minimize
\(w(T)-\Phi(A)\) over these small trees, respecting the candidate
budget. The number of different structures of these trees can be bounded
by a function of~\(b\). For each tree structure, the dynamic program
searches for assignments of terminals and Steiner candidates to its vertices.

\subsection[Augmented tree templates and their realizations]{Augmented tree templates and their realizations}

We first enumerate the possible structures of augmented trees, which we
call \emph{augmented tree templates}. A template specifies only the tree
structure, root, left-to-right child orders, and vertex roles. Its vertices
have not yet been assigned to vertices of~\(G\), and its edges have no
weights until such an assignment is made.

\begin{definition}[Augmented tree template]\label{def:augmented-pattern}
For the input bounds \(b,k\), an \emph{augmented tree template} is
an abstract rooted tree~\(T\) with a left-to-right order on the children
of each vertex and with each vertex assigned either a terminal role
or a candidate role. An edge between two terminal-role vertices is
called \emph{virtual}; every other edge is called a \emph{Steiner edge}.
The following conditions must hold:
\begin{enumerate}
\item \(T\) has at most \(2b\) vertices and at least one vertex of each role;
\item at most~\(k\) vertices have a candidate role;
\item every terminal-role vertex has a candidate-role neighbor;
\item there are at most~\(b\) Steiner edges.
\end{enumerate}
\end{definition}

In the rest of this section, \emph{template} means an augmented tree
template. The following lemma bounds their number.
\begin{lemma}[Enumerating augmented tree templates]\label{lem:pattern-enumeration}
For given bounds \(b,k\), there are \(2^{O(b)}\) augmented tree
templates up to isomorphism preserving the root, child orders, and
roles. They can all be enumerated in \(2^{O(b)}\) time.
\end{lemma}
\begin{proof}
A depth-first traversal encodes a rooted ordered tree on~\(h\)
vertices by a balanced string of \(h-1\) opening and \(h-1\)
closing parentheses, recording the traversal down and back along
each edge. Thus there are at most \(4^{h-1}\) structures and at most
\(2^h\) assignments of terminal and candidate roles to each structure.
Summing over \(1\le h\le2b\) gives \(2^{O(b)}\) possibilities.
To enumerate them, generate the parenthesis strings, discard those
that are not balanced, and try every role assignment for each
remaining structure. Testing the conditions of
Definition~\ref{def:augmented-pattern} takes~\(O(b)\) time per
assignment, which is absorbed into the exponential bound.
\end{proof}

A \emph{realization} of an augmented tree template~\(T\) is a map
\(\varphi:V(T)\to P\cup Q\) satisfying the following conditions:
\begin{enumerate}[label=(\roman*)]
\item \textbf{Roles.} If~\(x\) has a terminal role, then
\(\varphi(x)\in P\); if it has a candidate role, then \(\varphi(x)\in Q\).
\item \textbf{Terminal injectivity.} For distinct terminal-role vertices
\(x,y\), we have \(\varphi(x)\ne\varphi(y)\). Candidate images may repeat.
\item \textbf{Distinct adjacent images.} For every \(xy\in E(T)\),
\(\varphi(x)\ne\varphi(y)\).
\item \textbf{Steiner edges.} For each Steiner edge \(xy\),
\(\varphi(x)\varphi(y)\in E(G)\), and its realized weight is
\(w(\varphi(x)\varphi(y))\).
\item \textbf{Virtual edges.} Each virtual edge \(xy\) has weight \(\ell(\varphi(x),\varphi(y))\); its images need not be
adjacent in~\(G\).
\end{enumerate}
The cost~\(w\) is the sum of these weights over all template edges.
If~\(A\) is the set of terminal images, we seek a realization
minimizing \(w-\Phi(A)\).

\begin{lemma}[From a template realization to a solution]
\label{lem:pattern-identification}
Let a template realization have cost~\(w\), terminal-image set~\(A\),
and candidate-image set~\(S\). There is a tree in~\(G\) with vertex
set \(P\cup S\) of weight at most \(w(M)+w-\Phi(A)\), with at most~\(b\) Steiner edges and \(|S|\le k\).
Given the template and its realization, such a tree can be constructed
deterministically in \((\abs G+b)^{O(1)}\) time on the real RAM.
\end{lemma}
\begin{proof}
First suppose the realization is injective. Its image is an augmented
tree of weight~\(w\), with terminal set~\(A\) and candidate set~\(S\). Delete its virtual edges to obtain an attachment forest~\(F\).
Lemma~\ref{lem:augmented} gives
\[
 \opt(F)\le w(M)+w-\Phi(A).
\]
An optimum completion is a tree in~\(G\) on \(P\cup S\). Its
Steiner edges are exactly those of~\(F\), so there are
at most~\(b\) edges, and \(|S|\le k\) by
Definition~\ref{def:augmented-pattern}.

Among all template realizations with image sets \(A,S\) and cost at most~\(w\), choose one whose template has the fewest vertices. If two
candidate-role vertices have the same image, identifying them creates a
unique cycle. Remove a virtual edge of this cycle if one exists, and
otherwise any cycle edge. Every terminal retains a candidate neighbor:
either no Steiner edge is removed, or every terminal on the cycle has
two incident Steiner edges. The resulting tree admits a valid realization
with the same image sets, no greater cost, and fewer vertices, a
contradiction. Thus the chosen realization is injective, and the first
case gives the required tree.

For construction, repeatedly identify vertices with the same candidate
image and remove a cycle edge as above. Each such step can be carried out in polynomial time in the template size,
and there are at most \(2b\) such steps. Once the realization is
injective, delete its virtual edges to obtain~\(F\). Contract the
components of~\(F\) in \(M\cup F\), discard loops, and compute an
MST of the resulting multigraph. Expanding the contracted components
and restoring the edges of~\(F\) gives an optimum completion by
Lemma~\ref{lem:exchange}. These operations, including computing~\(M\) if necessary, take \((\abs G+b)^{O(1)}\) time.
\end{proof}

We now describe the dynamic program for a fixed augmented tree template~\(T\) with~\(r\) terminal roles. Every compression uses this same total~\(r\),
not the number of terminal roles currently in a partial template. Templates
with \(r>|P|\) have no realization and can be skipped.

\subsection{The dynamic programming table}

For a vertex~\(u\) of the fixed template~\(T\), let \(\child(u)\) be its
number of children, ordered as \(u_1,\ldots,u_{\child(u)}\).
For \(0\le i\le\child(u)\), let~\(T_{u,i}\) consist of~\(u\) and the
complete subtrees rooted at its first~\(i\) children.
In particular~\(T_{u,0}\) is the one-vertex tree. We call these
subtrees \emph{partial templates}; they inherit the roles and child
orders of~\(T\), but need not themselves satisfy all conditions of
Definition~\ref{def:augmented-pattern}.

A \emph{realization of a partial template} \(T_{u,i}\) is a map
\(\varphi:V(T_{u,i})\to P\cup Q\) satisfying the realization
conditions above, restricted to the vertices and edges of~\(T_{u,i}\).
Its cost is defined by the same rule, summing only over edges of~\(T_{u,i}\). The map need not extend to a realization of all of~\(T\).
In particular, a terminal-role vertex whose candidate neighbors lie
outside the partial template need not yet have a candidate neighbor.

We first define the full table, before compression.
For a host~\(v\), let \(\cD[u,i,v]\) contain all pairs \((A,w)\)
arising from realizations of~\(T_{u,i}\) whose root~\(u\) is mapped to~\(v\).
Here~\(A\) is the set of terminal images and~\(w\) is the realization cost.
Every pair stores one realizing map of its template vertices, witnessing its cost~$w$.

If~\(v\) does not have the type prescribed by the role~\(u\), the entry
is empty.
All attachment sets in a fixed entry have the same size, namely the
number of terminal roles in~\(T_{u,i}\).

The algorithm stores a representative subfamily
\(\widehat{\cD}[u,i,v]\subseteq\cD[u,i,v]\).
Its invariant is Definition~\ref{def:representative}:
for every possible set of outside terminals of the required size,
it preserves the best completed value \(\Phi(A\cup B)-w\).

\subsection{The recurrence and its correctness}

The base entries, when the host type matches the role, are
\begin{equation}\label{eq:dpbase}
\cD[u,0,v]=
\begin{cases}
 \{(\{v\},0)\},&u\text{ is a terminal role},\\
 \{(\varnothing,0)\},&u\text{ is a candidate role}.
\end{cases}
\end{equation}
These singleton families are already representative.

For the transition, take a possible host \(v'\ne v\) for child~\(u_i\).
If \(uu_i\) is Steiner, require \(vv'\in E(G)\) and use weight
\(w(vv')\); if it is virtual, use weight~\(\ell(v,v')\).
In the recurrences below, write \(w_{uu_i}(v,v')\) for this prescribed
edge weight. The full recurrence forms
\begin{equation}\label{eq:dptransition}
\begin{split}
\cD[u,i,v]=
\bigcup_{\substack{v'\ne v\\v'\text{ fits role of }u_i\\}}
\bigl\{\,(&A\cup A',
        w+w'+w_{uu_i}(v,v')):\\[-2pt]
       &(A,w)\in\cD[u,i-1,v],\\[-2pt]
       &(A',w')\in\cD[u_i,\child(u_i),v'],\quad A\cap A'=\varnothing\,\bigr\},
\end{split}
\end{equation}
omitting hosts for which a Steiner joining edge is absent. The
condition \(A\cap A'=\varnothing\) enforces terminal injectivity.
There is no disjointness condition on the candidate images.

\begin{lemma}\label{lem:recurrence}
Equations~\eqref{eq:dpbase} and~\eqref{eq:dptransition} give exactly
the full families defined above.
\end{lemma}
\begin{proof}
A realization of~\(T_{u,i}\) restricts to a realization of~\(T_{u,i-1}\) rooted at~\(v\), and one of the child subtree rooted
at some~\(v'\). Their attachment sets are disjoint and their costs
add, together with the joining edge. Conversely, two realizations
in a transition have disjoint terminal images by the explicit test.
Their candidate images may intersect, which is allowed. Combining
their maps and adding the joining edge therefore gives a realization
of~\(T_{u,i}\) with the stated attachment set and cost, even when
some image edges are repeated. The parent vertex is counted only
in the first realization.
\end{proof}

We next justify compression of this recurrence. We need to show that if we replace every $\cD[.,.,.]$
 on the right-hand side of \eqref{eq:dptransition} with a representative subfamily, the result is still a representative subfamily of the left-hand side.
 Instead of showing this directly in a problem-specific way, we show that every operation
 on the right-hand side preserves representative families. Here, \emph{preserved under an operation}
 means that applying the
operation to representative subfamilies gives a representative
subfamily of the result of applying it to the full input families.
For example, if~\(\widehat{\cA}\) represents~\(\cA\) and~\(\widehat{\cB}\) represents~\(\cB\), then it is clear that
\(\widehat{\cA}\cup\widehat{\cB}\) represents \(\cA\cup\cB\).
In each case, the total number~\(r\) of attachments is fixed.

\begin{lemma}\label{lem:composition}
Fix~\(r\). Each of the following operations preserves representative
families for~\(\Phi\) and~\(r\) attachments: replacing every input
family by a representative subfamily produces a representative
subfamily of the output.
\begin{enumerate}
\item \textbf{Union.} For weighted families \(\cA_1,\ldots,\cA_m\)
of \(p\)-element sets, where \(0\le p\le r\), define
\[
 \bigcup_{j=1}^{m}\cA_j
 =\{(A,w): (A,w)\in\cA_j\text{ for some }j\in\{1,\ldots,m\}\}.
\]
\item \textbf{Common cost shift.} For a weighted family~\(\cA\)
of \(p\)-element sets, where \(0\le p\le r\), and a fixed
\(\delta\in\mathbb R\), define
\[
 \operatorname{shift}_{\delta}(\cA)
 =\{(A,w+\delta):(A,w)\in\cA\}.
\]
\item \textbf{Disjoint product.} For weighted families~\(\cA\)
and~\(\cA'\) of~\(p\)- and \(p'\)-element sets, respectively,
where \(p+p'\le r\), define
\[
 \cA\star\cA'
 =\{(A\cup A',w+w'):(A,w)\in\cA,\ (A',w')\in\cA',\quad
                        A\cap A'=\varnothing\}.
\]
\end{enumerate}
\end{lemma}
\begin{proof}
Unions and common cost shifts follow directly from
\eqref{eq:representative}.
For a product, take pairs \((A,w)\), \((A',w')\) with disjoint sets,
and fix outside terminals~\(B\) disjoint from both, with
\(\abs{A\cup A'\cup B}=r\).
Replace \((A,w)\) by a representative using \(A'\cup B\) as its
extension. If the replacement is \((\widehat A,\widehat w)\),
then~\(\widehat A\) is disjoint from \(A'\cup B\), and
\[
 \Phi(\widehat A\cup A'\cup B)-\widehat w-w'
 \ge \Phi(A\cup A'\cup B)-w-w'.
\]
Here the second factor's cost~\(w'\) is the same on both sides.
Next replace \((A',w')\), using \(\widehat A\cup B\) as its
extension. The resulting \((\widehat A',\widehat w')\) is
disjoint from that extension and satisfies
\[
 \Phi(\widehat A\cup\widehat A'\cup B)
       -\widehat w-\widehat w'
 \ge \Phi(\widehat A\cup A'\cup B)-\widehat w-w'.
\]
Both extensions have the required cardinality because the
partial set sizes are fixed and sum to at most~\(r\).
Chaining the inequalities gives a compatible pair from the
product of the representative families with at least the
original completed score.
The reverse inequality follows because representatives are
subfamilies.
\end{proof}

\begin{corollary}[Representative-family recurrence]
\label{cor:representative-recurrence}
Suppose the input families are representative subfamilies of their
corresponding full table entries. Then the family
\[
\begin{aligned}
\widetilde{\cD}[u,i,v]
={}&\bigcup_{\substack{v'\ne v\\v'\text{ fits role of }u_i}}
\bigl\{(A\cup A',w+w'+w_{uu_i}(v,v')):\\[-2pt]
& (A,w)\in\widehat{\cD}[u,i-1,v],\quad
(A',w')\in\widehat{\cD}[u_i,\child(u_i),v'],\quad
A\cap A'=\varnothing\bigr\}
\end{aligned}
\]
represents \(\cD[u,i,v]\).
\end{corollary}
\begin{proof}
We now apply Lemma~\ref{lem:composition} to
\eqref{eq:dptransition}. For fixed \(v,v'\), the transition takes a
disjoint product and shifts its costs by the joining-edge weight;
it then takes the union over vertices~\(v'\) that fit the role of~\(u_i\).
Thus evaluating the recurrence on the stored representative subfamilies
gives a representative subfamily of \(\cD[u,i,v]\).
If this family is nonempty, compress it by
Theorem~\ref{thm:phi-tree-separation} to obtain \(\widehat{\cD}[u,i,v]\);
otherwise, store the empty family.
\end{proof}

We are now ready to prove Theorems~\ref{thm:euclidean}
and~\ref{thm:graph-integer} using the dynamic program above.

\begin{proof}[Proof of Theorems~\ref{thm:euclidean} and~\ref{thm:graph-integer}]
We first prove Theorem~\ref{thm:euclidean}.
For a graph~\(G\) with nonnegative edge weights and connected
\(G[P]\), we seek a minimum-weight tree
spanning~\(P\) with at most~\(b\) Steiner edges and~\(k\) candidates.
Let~\(M\) be a minimum spanning tree of \(G[P]\). For \(b\le1\), return~\(M\). Templates with at most one terminal role cannot improve on~\(M\),
so assume \(b\ge2\) and consider templates with \(r\ge2\) terminal roles.

For each such template, compute the representative-family table
using Corollary~\ref{cor:representative-recurrence}.
At the root, all~\(r\) terminals have been chosen. The only extension
is empty, so each stored family preserves the minimum of
\(w-\Phi(A)\). Minimize this value over root hosts and templates,
and add~\(w(M)\). Compare these values with~\(w(M)\), the value
obtained by selecting no candidates. Lemma~\ref{lem:pattern-identification} makes
every value an upper bound on the weight of a feasible solution,
and the augmented tree obtained from an optimum attachment forest
attains equality by \eqref{eq:augmented-completion}.
Applying Lemma~\ref{lem:pattern-identification} to the stored minimizing
realization constructs an optimum tree in \((\abs G+b)^{O(1)}\) time.
If the terminal MST attains the best value, return~\(M\) directly.

\par

All bottleneck lengths~\(\ell(u,v)\) can be precomputed in polynomial
time from~\(M\). For a fixed template, there are~\(O(b)\) child-prefix
subtrees~\(T_{u,i}\), and hence the dynamic programming table has
\(O(b|V(G)|)\) entries. By Theorem~\ref{thm:phi-tree-separation}, each
entry stores a family of size at most
\(S_r=2^{O(r\log r)}|P|^{O(1)}\). A transition generates at most
\(|V(G)|S_r^2\) pairs before compression. Each pair stores a witness
realization with~\(O(b)\) vertices.

Since the combinatorial filter is linear in the input family size,
it computes each compressed family in
\(2^{O(r\log r)}\abs G^{O(1)}\) time, including the generation
of the transition pairs. The polynomial exponent is independent of~\(r\). Since \(r\le2b\), summing over the table entries and the
\(2^{O(b)}\) templates from Lemma~\ref{lem:pattern-enumeration}
gives total time
\[
 2^{O(b\log b)}\abs G^{O(1)}.
\]
For Euclidean input, \(k\le1\) is handled by enumerating the allowed
candidate sets. Otherwise, the complete terminal graph is connected and
Lemma~\ref{lem:degree} gives \(b=O(k)\).
Computing all relevant Euclidean lengths and a terminal MST is
polynomial. Theorem~\ref{thm:euclidean} follows.

For Theorem~\ref{thm:graph-integer}, set the dynamic program's candidate
budget to~\(b\) and use
Theorem~\ref{thm:representative-integer} instead of
Theorem~\ref{thm:phi-tree-separation} for compression. Original and
virtual edge weights lie in \([0,W]\), so stored costs are integers
of \(O(\log(bW+2))\) bits. Each stored family now has size at most
\(\binom rp\le2^r\); the same analysis therefore gives
\(2^{O(b)}(\abs G+W)^{O(1)}\) bit operations.
\end{proof}

\Needspace{8\baselineskip}
\section[Combinatorial computation of representative families]{Combinatorial computation of representative families}
\label{sec:phi-tree-separation}

This section provides the deterministic combinatorial routine used to
compress the families of partial realizations in
Section~\ref{sec:algorithm}, proving Theorem~\ref{thm:phi-tree-separation}.
The construction uses tree colorings and applies to arbitrary nonnegative
real edge weights. It uses only combinatorial operations, sums, and
comparisons.\space

\compressiontheorem*

\subsection{Separating path unions using bit strings}
\label{sec:phi-bit-string-separation}

By Equation~\eqref{eq:phi-path-union}, \(\Phi(A\cup B)\) is determined
by the length of \(\merge_M(A\cup B)\). We seek edge colorings for which
this length is the sum of a contribution from~\(A\) and a contribution
from~\(B\). We construct a small family of red--blue edge colorings of
the entire merge tree \(\merge_M\) such that every disjoint pair
\(A,B\) of total size at most~\(r\) is separated by some coloring
in the family.\space

We say that a red--blue edge coloring~\(\chi\) of \(\merge_M\)
\emph{separates} disjoint leaf sets \(A,B\) if
\[
 \merge_M(A)\setminus\merge_M(B)\text{ is red},\qquad
 \merge_M(B)\setminus\merge_M(A)\text{ is blue}.
\]
Common edges and unused edges have no prescribed color. Write
\(\operatorname{red}_\chi(X)\) and \(\operatorname{blue}_\chi(X)\)
for the total length of red and blue edges in \(\merge_M(X)\).
Figure~\ref{fig:merge-tree-coloring}(a) illustrates the two subtrees
and their shared edges.\space

Each edge contributing to the red length of~\(A\) or the blue length
of~\(B\) belongs to \(\merge_M(A\cup B)\) and is counted at most once.
For a separating coloring, an edge exclusive to one set has its
required color, and a shared edge is counted once regardless of its color.

\begin{observation}\label{obs:phi-colored-length}
For every red--blue edge coloring~\(\chi\) of \(\merge_M\)
and disjoint leaf sets \(A,B\),
\begin{equation}\label{eq:phi-colored-lower-bound}
 \operatorname{red}_\chi(A)+\operatorname{blue}_\chi(B)\le\operatorname{len}(\merge_M(A\cup B)).
\end{equation}
If~\(\chi\) separates~\(A\) and~\(B\), then equality holds.
\end{observation}

\subsubsection{The coloring procedure}

Order the children of each internal vertex of the merge tree
\(\merge_M\) from left to right by decreasing number of descendant
leaves, breaking ties arbitrarily. Call the edge to the leftmost child
\emph{heavy} and all other child edges \emph{light}; see
Figure~\ref{fig:merge-tree-coloring}(b). Traverse \(\merge_M\) depth
first, visiting children from left to right. Each edge is processed
once, when the traversal first moves from its parent to its child.\space

Let~\(m\) be the number of internal vertices of \(\merge_M\).
This tree has \(n+m\) vertices and hence \(n+m-1\) edges.
Each internal vertex chooses exactly one heavy child edge, so there
are exactly~\(m\) heavy edges. The remaining
\((n+m-1)-m=n-1\) edges are light. Number the light edges
\(1,\ldots,n-1\) in their traversal order.\space

We construct the edge coloring by storing an auxiliary color at
 each vertex. Each edge receives the color stored at its child endpoint;
 the root's stored color initializes the procedure.

A string
\[
 x=(x_0,x_1,\ldots,x_{n-1})\in\{0,1\}^{n}
\]
determines a coloring as follows. Represent stored vertex colors by
zero (red) and one (blue). The bit~\(x_0\) sets the root color;
each later bit specifies whether to keep or change the parent's color.
\begin{enumerate}
\item Store the color \(c(\rho)=x_0\) at the root and set a
counter \(j=0\).
\item When processing an edge \(uv\) from parent to child,
increment~\(j\) if the edge is light, and set
\[
 c(v)=
 \begin{cases}
   c(u),&uv\text{ is heavy},\\
   c(u)+x_j\pmod 2,&uv\text{ is light}.
 \end{cases}
\]
Give the edge \(uv\) color~\(c(v)\).
\end{enumerate}
Thus a heavy edge does not change color, while a light edge uses
the next unread bit to decide whether to change it. On returning
from a child subtree, the traversal uses the parent's stored color
for the next child. The counter is global and is not reset.
Write~\(\chi_x\) for the resulting edge coloring.

Every light step at least halves the number of descendant leaves.
Indeed, if a light child has~\(a\) descendant leaves, the heavy child
has at least~\(a\), so their parent has at least \(2a\).
Consequently a root-to-leaf path contains at most
\(\log n\) light edges.\space

\subsubsection{Prescribing positions}
Next we show that, for each disjoint pair~$A$ and~$B$, we can obtain a separating coloring; in fact,
we need to only prescribe a small number of bits in the string~$x$ to obtain a separating coloring.

\begin{figure}[t]
\centering
\begingroup
\definecolor{acolor}{RGB}{183,48,55}
\definecolor{bcolor}{RGB}{32,102,174}
\definecolor{setA}{RGB}{196,112,0}
\definecolor{setB}{RGB}{0,126,83}
\definecolor{outside}{RGB}{190,190,190}
\definecolor{pref}{RGB}{0,119,104}
\newcommand{\keyline}[2]{\textcolor{#1}{\rule[.5ex]{1.3em}{#2}}}
\newsavebox{\mergecoloringbox}
\begin{lrbox}{\mergecoloringbox}
\begin{minipage}{\linewidth}
\begin{minipage}[t]{.325\linewidth}\vspace{0pt}
\parbox[t][2.8em][t]{\linewidth}{\footnotesize\textbf{(a) \(\merge_M(A)\) and \(\merge_M(B)\)}}\par\smallskip
\centering
\begin{tikzpicture}[x=.43cm,y=.66cm,line cap=round,line join=round]
\path[use as bounding box] (-.35,-.55) rectangle (9.35,3.45);
\coordinate (v10) at (9.000,0.000);
\coordinate (v9) at (8.000,0.000);
\coordinate (vRR) at (8.500,1.000);
\coordinate (v8) at (7.000,0.000);
\coordinate (v7) at (6.000,0.000);
\coordinate (v6) at (5.000,0.000);
\coordinate (vRL) at (6.000,1.000);
\coordinate (vR) at (7.000,2.000);
\coordinate (v5) at (4.000,0.000);
\coordinate (v4) at (3.000,0.000);
\coordinate (vLR) at (3.500,1.000);
\coordinate (v3) at (2.000,0.000);
\coordinate (v2) at (1.000,0.000);
\coordinate (v1) at (0.000,0.000);
\coordinate (vLL) at (1.000,1.000);
\coordinate (vL) at (2.000,2.000);
\coordinate (vroot) at (4.500,3.000);
\draw[setA,line width=1.5pt] ($(vroot)+(0.01428cm,-0.03196cm)$) -- ($(vL)+(0.01428cm,-0.03196cm)$);
\draw[setB,line width=1.5pt] ($(vroot)+(-0.01428cm,0.03196cm)$) -- ($(vL)+(-0.01428cm,0.03196cm)$);
\draw[setA,line width=1.5pt] ($(vroot)+(0.01428cm,0.03196cm)$) -- ($(vR)+(0.01428cm,0.03196cm)$);
\draw[setB,line width=1.5pt] ($(vroot)+(-0.01428cm,-0.03196cm)$) -- ($(vR)+(-0.01428cm,-0.03196cm)$);
\draw[setB,line width=1.5pt] (vL) -- (vLL);
\draw[setA,line width=1.5pt] (vL) -- (vLR);
\draw[outside,line width=0.8pt] (vLL) -- (v1);
\draw[setB,line width=1.5pt] (vLL) -- (v2);
\draw[outside,line width=0.8pt] (vLL) -- (v3);
\draw[setA,line width=1.5pt] (vLR) -- (v4);
\draw[outside,line width=0.8pt] (vLR) -- (v5);
\draw[setA,line width=1.5pt] (vR) -- (vRL);
\draw[setB,line width=1.5pt] (vR) -- (vRR);
\draw[setA,line width=1.5pt] (vRL) -- (v6);
\draw[outside,line width=0.8pt] (vRL) -- (v7);
\draw[outside,line width=0.8pt] (vRL) -- (v8);
\draw[setB,line width=1.5pt] (vRR) -- (v9);
\draw[setB,line width=1.5pt] (vRR) -- (v10);
\node[circle,fill=white,draw=black!60,line width=.6pt,inner sep=1.1pt] at (vroot) {};
\node[circle,fill=white,draw=black!60,line width=.6pt,inner sep=1.1pt] at (vL) {};
\node[circle,fill=white,draw=black!60,line width=.6pt,inner sep=1.1pt] at (vLL) {};
\node[circle,fill=white,draw=outside,line width=.6pt,inner sep=1.1pt] at (v1) {};
\node[below=4pt,text=black!45,font=\footnotesize] at (v1) {\(1\)};
\node[circle,fill=white,draw=setB,line width=1pt,inner sep=2pt] at (v2) {};
\node[below=4pt,text=setB,font=\footnotesize] at (v2) {\(2\)};
\node[circle,fill=white,draw=outside,line width=.6pt,inner sep=1.1pt] at (v3) {};
\node[below=4pt,text=black!45,font=\footnotesize] at (v3) {\(3\)};
\node[circle,fill=white,draw=black!60,line width=.6pt,inner sep=1.1pt] at (vLR) {};
\node[circle,fill=white,draw=setA,line width=1pt,inner sep=2pt] at (v4) {};
\node[below=4pt,text=setA,font=\footnotesize] at (v4) {\(4\)};
\node[circle,fill=white,draw=outside,line width=.6pt,inner sep=1.1pt] at (v5) {};
\node[below=4pt,text=black!45,font=\footnotesize] at (v5) {\(5\)};
\node[circle,fill=white,draw=black!60,line width=.6pt,inner sep=1.1pt] at (vR) {};
\node[circle,fill=white,draw=black!60,line width=.6pt,inner sep=1.1pt] at (vRL) {};
\node[circle,fill=white,draw=setA,line width=1pt,inner sep=2pt] at (v6) {};
\node[below=4pt,text=setA,font=\footnotesize] at (v6) {\(6\)};
\node[circle,fill=white,draw=outside,line width=.6pt,inner sep=1.1pt] at (v7) {};
\node[below=4pt,text=black!45,font=\footnotesize] at (v7) {\(7\)};
\node[circle,fill=white,draw=outside,line width=.6pt,inner sep=1.1pt] at (v8) {};
\node[below=4pt,text=black!45,font=\footnotesize] at (v8) {\(8\)};
\node[circle,fill=white,draw=black!60,line width=.6pt,inner sep=1.1pt] at (vRR) {};
\node[circle,fill=white,draw=setB,line width=1pt,inner sep=2pt] at (v9) {};
\node[below=4pt,text=setB,font=\footnotesize] at (v9) {\(9\)};
\node[circle,fill=white,draw=setB,line width=1pt,inner sep=2pt] at (v10) {};
\node[below=4pt,text=setB,font=\footnotesize] at (v10) {\(10\)};
\node[above=3pt,font=\small] at (vroot) {\(\rho\)};
\end{tikzpicture}
\par\smallskip\raggedright\footnotesize

\begin{tabular}{@{}lp{.73\linewidth}@{}}
\keyline{setA}{1.5pt} & \(\merge_M(A)\) only\\[4pt]
\keyline{setB}{1.5pt} & \(\merge_M(B)\) only\\[4pt]
\keyline{outside}{.8pt} & Outside \(\merge_M(A\cup B)\)
\end{tabular}

\end{minipage}
\hfill
\begin{minipage}[t]{.325\linewidth}\vspace{0pt}
\parbox[t][2.8em][t]{\linewidth}{\footnotesize\textbf{(b) Heavy and preferred edges}}\par\smallskip
\centering
\begin{tikzpicture}[x=.43cm,y=.66cm,line cap=round,line join=round]
\path[use as bounding box] (-.35,-.55) rectangle (9.35,3.45);
\coordinate (v10) at (9.000,0.000);
\coordinate (v9) at (8.000,0.000);
\coordinate (vRR) at (8.500,1.000);
\coordinate (v8) at (7.000,0.000);
\coordinate (v7) at (6.000,0.000);
\coordinate (v6) at (5.000,0.000);
\coordinate (vRL) at (6.000,1.000);
\coordinate (vR) at (7.000,2.000);
\coordinate (v5) at (4.000,0.000);
\coordinate (v4) at (3.000,0.000);
\coordinate (vLR) at (3.500,1.000);
\coordinate (v3) at (2.000,0.000);
\coordinate (v2) at (1.000,0.000);
\coordinate (v1) at (0.000,0.000);
\coordinate (vLL) at (1.000,1.000);
\coordinate (vL) at (2.000,2.000);
\coordinate (vroot) at (4.500,3.000);
\draw[pref!25,line width=7pt] (vroot) -- (vL) -- (vLL) -- (v2);
\draw[pref!25,line width=7pt] (vLR) -- (v4);
\draw[pref!25,line width=7pt] (vR) -- (vRL) -- (v6);
\draw[pref!25,line width=7pt] (vRR) -- (v9);
\draw[black!85,line width=2.1pt] (vroot) -- (vL);
\draw[black!85,line width=0.8pt] (vroot) -- (vR);
\draw[black!85,line width=2.1pt] (vL) -- (vLL);
\draw[black!85,line width=0.8pt] (vL) -- (vLR);
\draw[outside,line width=2.1pt] (vLL) -- (v1);
\draw[black!85,line width=0.8pt] (vLL) -- (v2);
\draw[outside,line width=0.8pt] (vLL) -- (v3);
\draw[black!85,line width=2.1pt] (vLR) -- (v4);
\draw[outside,line width=0.8pt] (vLR) -- (v5);
\draw[black!85,line width=2.1pt] (vR) -- (vRL);
\draw[black!85,line width=0.8pt] (vR) -- (vRR);
\draw[black!85,line width=2.1pt] (vRL) -- (v6);
\draw[outside,line width=0.8pt] (vRL) -- (v7);
\draw[outside,line width=0.8pt] (vRL) -- (v8);
\draw[black!85,line width=2.1pt] (vRR) -- (v9);
\draw[black!85,line width=0.8pt] (vRR) -- (v10);
\node[circle,fill=white,draw=black!60,line width=.6pt,inner sep=1.1pt] at (vroot) {};
\node[circle,fill=white,draw=black!60,line width=.6pt,inner sep=1.1pt] at (vL) {};
\node[circle,fill=white,draw=black!60,line width=.6pt,inner sep=1.1pt] at (vLL) {};
\node[circle,fill=white,draw=outside,line width=.6pt,inner sep=1.1pt] at (v1) {};
\node[below=4pt,text=black!45,font=\footnotesize] at (v1) {\(1\)};
\node[circle,fill=white,draw=setB,line width=1pt,inner sep=2pt] at (v2) {};
\node[below=4pt,text=setB,font=\footnotesize] at (v2) {\(2\)};
\node[circle,fill=white,draw=outside,line width=.6pt,inner sep=1.1pt] at (v3) {};
\node[below=4pt,text=black!45,font=\footnotesize] at (v3) {\(3\)};
\node[circle,fill=white,draw=black!60,line width=.6pt,inner sep=1.1pt] at (vLR) {};
\node[circle,fill=white,draw=setA,line width=1pt,inner sep=2pt] at (v4) {};
\node[below=4pt,text=setA,font=\footnotesize] at (v4) {\(4\)};
\node[circle,fill=white,draw=outside,line width=.6pt,inner sep=1.1pt] at (v5) {};
\node[below=4pt,text=black!45,font=\footnotesize] at (v5) {\(5\)};
\node[circle,fill=white,draw=black!60,line width=.6pt,inner sep=1.1pt] at (vR) {};
\node[circle,fill=white,draw=black!60,line width=.6pt,inner sep=1.1pt] at (vRL) {};
\node[circle,fill=white,draw=setA,line width=1pt,inner sep=2pt] at (v6) {};
\node[below=4pt,text=setA,font=\footnotesize] at (v6) {\(6\)};
\node[circle,fill=white,draw=outside,line width=.6pt,inner sep=1.1pt] at (v7) {};
\node[below=4pt,text=black!45,font=\footnotesize] at (v7) {\(7\)};
\node[circle,fill=white,draw=outside,line width=.6pt,inner sep=1.1pt] at (v8) {};
\node[below=4pt,text=black!45,font=\footnotesize] at (v8) {\(8\)};
\node[circle,fill=white,draw=black!60,line width=.6pt,inner sep=1.1pt] at (vRR) {};
\node[circle,fill=white,draw=setB,line width=1pt,inner sep=2pt] at (v9) {};
\node[below=4pt,text=setB,font=\footnotesize] at (v9) {\(9\)};
\node[circle,fill=white,draw=setB,line width=1pt,inner sep=2pt] at (v10) {};
\node[below=4pt,text=setB,font=\footnotesize] at (v10) {\(10\)};
\node[above=3pt,font=\small] at (vroot) {\(\rho\)};
\end{tikzpicture}
\par\smallskip\raggedright\footnotesize

\begin{tabular}{@{}lp{.73\linewidth}@{}}
\keyline{black}{2.1pt} & Heavy edge\\[4pt]
\keyline{black}{.8pt} & Light edge\\[4pt]
\tikz[baseline=-.4ex]{\draw[pref!25,line width=7pt,line cap=round] (0,0)--(.46,0);\draw[black,line width=.8pt] (0,0)--(.46,0);} & Preferred edge (background)\\[4pt]
\keyline{outside}{.8pt} & Outside the selected subtree
\end{tabular}

\end{minipage}
\hfill
\begin{minipage}[t]{.325\linewidth}\vspace{0pt}
\parbox[t][2.8em][t]{\linewidth}{\footnotesize\textbf{(c) Coloring of the selected subtree}}\par\smallskip
\centering
\begin{tikzpicture}[x=.43cm,y=.66cm,line cap=round,line join=round]
\path[use as bounding box] (-.35,-.55) rectangle (9.35,3.45);
\coordinate (v10) at (9.000,0.000);
\coordinate (v9) at (8.000,0.000);
\coordinate (vRR) at (8.500,1.000);
\coordinate (v8) at (7.000,0.000);
\coordinate (v7) at (6.000,0.000);
\coordinate (v6) at (5.000,0.000);
\coordinate (vRL) at (6.000,1.000);
\coordinate (vR) at (7.000,2.000);
\coordinate (v5) at (4.000,0.000);
\coordinate (v4) at (3.000,0.000);
\coordinate (vLR) at (3.500,1.000);
\coordinate (v3) at (2.000,0.000);
\coordinate (v2) at (1.000,0.000);
\coordinate (v1) at (0.000,0.000);
\coordinate (vLL) at (1.000,1.000);
\coordinate (vL) at (2.000,2.000);
\coordinate (vroot) at (4.500,3.000);
\draw[bcolor,line width=2.1pt] (vroot) -- (vL);
\draw[acolor,line width=0.8pt] (vroot) -- (vR);
\draw[bcolor,line width=2.1pt] (vL) -- (vLL);
\draw[acolor,line width=0.8pt] (vL) -- (vLR);
\draw[outside,line width=2.1pt] (vLL) -- (v1);
\draw[bcolor,line width=0.8pt] (vLL) -- (v2);
\draw[outside,line width=0.8pt] (vLL) -- (v3);
\draw[acolor,line width=2.1pt] (vLR) -- (v4);
\draw[outside,line width=0.8pt] (vLR) -- (v5);
\draw[acolor,line width=2.1pt] (vR) -- (vRL);
\draw[bcolor,line width=0.8pt] (vR) -- (vRR);
\draw[acolor,line width=2.1pt] (vRL) -- (v6);
\draw[outside,line width=0.8pt] (vRL) -- (v7);
\draw[outside,line width=0.8pt] (vRL) -- (v8);
\draw[bcolor,line width=2.1pt] (vRR) -- (v9);
\draw[bcolor,line width=0.8pt] (vRR) -- (v10);
\node[circle,fill=bcolor,draw=white,line width=.3pt,inner sep=1.3pt] at (vroot) {};
\node[circle,fill=bcolor,draw=white,line width=.3pt,inner sep=1.3pt] at (vL) {};
\node[circle,fill=bcolor,draw=white,line width=.3pt,inner sep=1.3pt] at (vLL) {};
\node[circle,fill=outside,draw=white,line width=.3pt,inner sep=1.3pt] at (v1) {};
\node[below=4pt,text=black!45,font=\footnotesize] at (v1) {\(1\)};
\node[circle,fill=bcolor,draw=white,line width=.3pt,inner sep=2.2pt] at (v2) {};
\node[below=4pt,text=bcolor,font=\footnotesize] at (v2) {\(2\)};
\node[circle,fill=outside,draw=white,line width=.3pt,inner sep=1.3pt] at (v3) {};
\node[below=4pt,text=black!45,font=\footnotesize] at (v3) {\(3\)};
\node[circle,fill=acolor,draw=white,line width=.3pt,inner sep=1.3pt] at (vLR) {};
\node[circle,fill=acolor,draw=white,line width=.3pt,inner sep=2.2pt] at (v4) {};
\node[below=4pt,text=acolor,font=\footnotesize] at (v4) {\(4\)};
\node[circle,fill=outside,draw=white,line width=.3pt,inner sep=1.3pt] at (v5) {};
\node[below=4pt,text=black!45,font=\footnotesize] at (v5) {\(5\)};
\node[circle,fill=acolor,draw=white,line width=.3pt,inner sep=1.3pt] at (vR) {};
\node[circle,fill=acolor,draw=white,line width=.3pt,inner sep=1.3pt] at (vRL) {};
\node[circle,fill=acolor,draw=white,line width=.3pt,inner sep=2.2pt] at (v6) {};
\node[below=4pt,text=acolor,font=\footnotesize] at (v6) {\(6\)};
\node[circle,fill=outside,draw=white,line width=.3pt,inner sep=1.3pt] at (v7) {};
\node[below=4pt,text=black!45,font=\footnotesize] at (v7) {\(7\)};
\node[circle,fill=outside,draw=white,line width=.3pt,inner sep=1.3pt] at (v8) {};
\node[below=4pt,text=black!45,font=\footnotesize] at (v8) {\(8\)};
\node[circle,fill=bcolor,draw=white,line width=.3pt,inner sep=1.3pt] at (vRR) {};
\node[circle,fill=bcolor,draw=white,line width=.3pt,inner sep=2.2pt] at (v9) {};
\node[below=4pt,text=bcolor,font=\footnotesize] at (v9) {\(9\)};
\node[circle,fill=bcolor,draw=white,line width=.3pt,inner sep=2.2pt] at (v10) {};
\node[below=4pt,text=bcolor,font=\footnotesize] at (v10) {\(10\)};
\node[above=3pt,font=\small] at (vroot) {\(\rho\)};
\end{tikzpicture}
\par\smallskip\raggedright\footnotesize

\begin{tabular}{@{}lp{.73\linewidth}@{}}
\keyline{acolor}{1.4pt} & Red edge\\[4pt]
\keyline{bcolor}{1.4pt} & Blue edge\\[4pt]
\keyline{black}{2.1pt} & Thick edges remain heavy\\[4pt]
\keyline{outside}{.8pt} & Outside the selected subtree
\end{tabular}

\end{minipage}
\end{minipage}
\end{lrbox}
\usebox{\mergecoloringbox}
\endgroup
\caption{Separating colorings of a merge tree, with
\(A=\{4,6\}\) and \(B=\{2,9,10\}\).
(a) The subtrees \(\merge_M(A)\) and \(\merge_M(B)\); shared edges
have parallel orange and green strokes.
(b) Thick edges are heavy; pale bands mark preferred edges within
\(\merge_M(A\cup B)\). The edge into \(2\) is light but preferred,
since its heavy sibling into \(1\) lies outside the selected subtree.
(c) The prescribed coloring on \(\merge_M(A\cup B)\).
The preferred path from \(\rho\) ends at \(2\) and is blue.
The preferred paths ending at \(4\) and \(6\) are red; those ending
at \(9\) and \(10\) are blue, with the latter a single vertex.
Each edge receives its child's stored color. Shared edges may have
either color.}
\label{fig:merge-tree-coloring}
\end{figure}
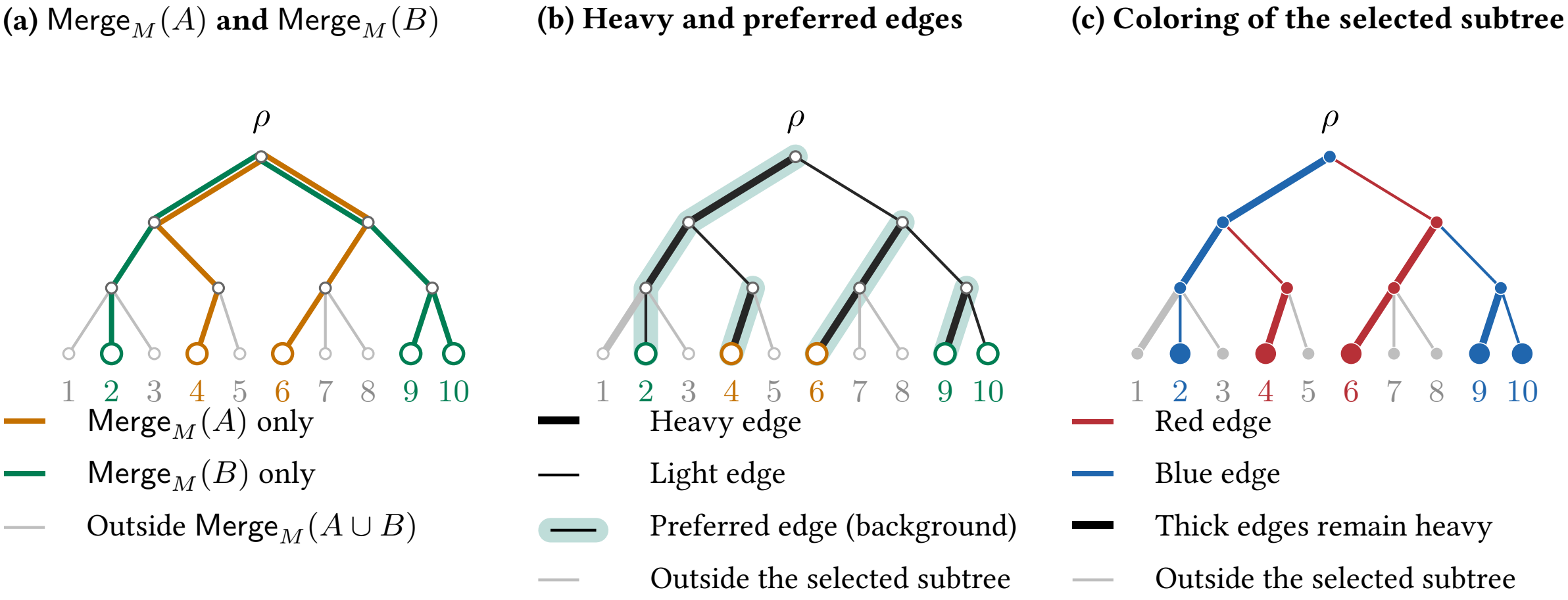

\begin{lemma}\label{lem:phi-prescribed-bits}
Let \(A,B\) be disjoint leaf sets of \(\merge_M\) with
\(1\le\abs{A\cup B}\le r\). There are disjoint sets
\(Z^0,Z^1\subseteq\{0,\ldots,n-1\}\) such that
\[
\begin{aligned}
 \abs{Z^0}+\abs{Z^1}
   &\le 1+r\log n,\\
 \abs{Z^1}&\le\abs{A\cup B},
\end{aligned}
\]
and every string~\(x\) satisfying
\[
 x_j=0\quad(j\in Z^0),\qquad x_j=1\quad(j\in Z^1)
\]
produces a coloring~\(\chi_x\) separating \(A,B\). Moreover, its
stored vertex colors differ across at most \(\abs{A\cup B}-1\)
edges of \(\merge_M(A\cup B)\).\space

\end{lemma}
\begin{proof}
The leaves of \(\merge_M(A\cup B)\) are exactly the
\(\abs{A\cup B}\) selected leaves; see
Figure~\ref{fig:merge-tree-coloring}(a). At each internal vertex of
this subtree, choose one \emph{preferred child}: use its heavy child
in \(\merge_M\) if that child belongs to \(\merge_M(A\cup B)\),
and otherwise choose any child in the selected subtree.
Thus every nonpreferred child edge of \(\merge_M(A\cup B)\) is
light in the original merge tree. The preferred edges are highlighted
in Figure~\ref{fig:merge-tree-coloring}(b).\space

Keeping only preferred edges partitions the vertices of
\(\merge_M(A\cup B)\) into \emph{preferred paths}, including possible
single-vertex paths: each vertex has at most one preferred child and
at most one parent. Each preferred path ends at a selected leaf,
and each selected leaf ends exactly one preferred path. There are
therefore exactly \(\abs{A\cup B}\) preferred paths; see
Figure~\ref{fig:merge-tree-coloring}(b). First assign vertex colors:
color every vertex of a preferred path red if its leaf belongs to~\(A\), and color it blue if its leaf belongs to~\(B\). Then assign
edge colors: give each edge \(uv\), directed from parent to child,
the vertex color of~\(v\), as in Figure~\ref{fig:merge-tree-coloring}(c).
Every heavy edge in \(\merge_M(A\cup B)\) is preferred, so its
endpoints lie on the same preferred path and have the same color.
These preferred paths depend on \(A,B\) and may include light edges;
they differ from the global heavy paths, along which the coloring
procedure always copies the stored color.\space

The resulting edge coloring separates \(A,B\), as illustrated in
Figure~\ref{fig:merge-tree-coloring}(c). Indeed, if an edge belongs to
\(\merge_M(A)\setminus\merge_M(B)\), all selected leaves below its
child endpoint belong to~\(A\). Following preferred children reaches
one of these leaves, so the edge is red. The same argument makes
every edge of \(\merge_M(B)\setminus\merge_M(A)\) blue.\space

We construct a bit string~\(x^*\) for the entire merge tree by
setting~\(x^*_0\) to the prescribed color of the root (red is zero
and blue is one) and setting the bit of each light edge in
\(\merge_M(A\cup B)\) to one if its endpoints have different
prescribed vertex colors, and to zero otherwise. Set the bits of
all light edges outside this subtree to zero.\space

Only edges joining different preferred paths can have a one-bit.
There are exactly \(\abs{A\cup B}-1\) such edges, one entering
each preferred path other than the preferred path containing the root.
Together with the root bit, this gives at most \(\abs{A\cup B}\)
ones. It also bounds the number of color-changing edges within
\(\merge_M(A\cup B)\) by \(\abs{A\cup B}-1\).\space

Finally, let~\(J\) consist of position \(0\) and the indices of
all light edges in \(\merge_M(A\cup B)\). Since each of the
\(\abs{A\cup B}\) root-to-leaf paths contains at most
\(\log n\) light edges,
\[
 \abs J\le1+\abs{A\cup B}\log n\le1+r\log n.
\]
Set \(Z^1=\{j\in J:x^*_j=1\}\) and \(Z^0=J\setminus Z^1\).
Every string agreeing with~\(x^*\) on~\(J\) reproduces the prescribed
vertex colors on \(\merge_M(A\cup B)\), by induction from the root:
heavy edges preserve the color, and light edges make precisely the
prescribed changes. Every root-to-selected-leaf path stays inside this
subtree, so bits outside~\(J\) do not affect it. Thus every such string
has the same separating edge coloring and the same bound on
color-changing edges in the selected subtree. This proves all the
claimed bounds.\space

\end{proof}

\subsubsection{A standard hashing family}

We use the following standard family of hash functions
due to Naor, Schulman, and
Srinivasan.\space

\begin{lemma}[{Naor, Schulman, and Srinivasan~\cite[Lemma~2]{Naor1995}\space}]
\label{lem:small-set-polynomial-hashing}
Let \(n,s\ge2\) be integers. One can deterministically construct
a family \(\mathcal F\) of
\(O(s^6\log s\log n)\) functions

\[
 h:\{0,\ldots,n-1\}\longrightarrow\{0,\ldots,s^2-1\},
\]

such that for every set~\(J\) of at most~\(s\) positions,
some \(h\in\mathcal F\) is injective on~\(J\).
All function tables can be constructed in time polynomial in
\(n+s\).
\end{lemma}

\begin{corollary}[Strings with prescribed zeros and ones]
\label{cor:sparse-one-bit-family}
For integers \(n,s\ge2\) and \(r\ge1\), one can deterministically
construct a family \(\mathcal X\subseteq\{0,1\}^n\) such that every
pair of disjoint position sets \(Z^0,Z^1\), with
\(\abs{Z^0}+\abs{Z^1}\le s\) and \(\abs{Z^1}\le r\), is realized
by a string that is zero on~\(Z^0\) and one on~\(Z^1\).
The family has size at most \(s^{O(r)}\log n\).
Its enumeration takes this bound times a polynomial in \(n+s+r\).\space
\end{corollary}
\begin{proof}

Take~\(\mathcal F\) from Lemma~\ref{lem:small-set-polynomial-hashing}.
For every \(h\in\mathcal F\) and every
\(Y\subseteq\{0,\ldots,s^2-1\}\) with \(\abs Y\le r\), include
 the string
\[
 x_i=\begin{cases}1,&h(i)\in Y,\\0,&h(i)\notin Y.\end{cases}
\]
For prescribed \(Z^0,Z^1\), choose~\(h\) injective on \(Z^0\cup Z^1\)
and take \(Y=h(Z^1)\). Since \(\abs{h(Z^1)}\le r\), this choice
is enumerated. Injectivity ensures
\(h(Z^0)\cap h(Z^1)=\varnothing\), so the string is one on~\(Z^1\) and zero on~\(Z^0\). Counting the choices gives
\[
 \abs{\mathcal X}
 \le \abs{\mathcal F}\sum_{j=0}^{\min(r,s^2)}\binom{s^2}{j}
 \le (r+1)\abs{\mathcal F}s^{2r}
 \le s^{O(r)}\log n.
\]
Enumerating these choices and writing their strings gives the
claimed time bound; duplicate strings may simply be enumerated again.\space

\end{proof}

Combining the sufficient bit prescriptions with the hashing construction
gives a small family containing a separating coloring for every relevant
pair \(A,B\).

\begin{corollary}\label{cor:phi-bit-string-colorings}
For \(n\ge2\) and \(1\le r\le n\), one can deterministically construct a family
of \(2^{O(r\log r)}n^{O(1)}\) red--blue edge colorings of \(\merge_M\)
such that every disjoint pair of leaf sets of total size at most~\(r\) is separated by some coloring in the family whose stored
vertex colors differ across at most \(r-1\) edges of
\(\merge_M(A\cup B)\).\space
The construction takes \(2^{O(r\log r)}n^{O(1)}\) time,
independently of the edge lengths.
\end{corollary}
\begin{proof}
Apply Corollary~\ref{cor:sparse-one-bit-family} with
\(s=\lceil1+r\log n\rceil\). Apply the coloring procedure to each
string in the resulting family and take the family of edge colorings
so obtained. For any fixed nonempty \(A\cup B\),
Lemma~\ref{lem:phi-prescribed-bits} supplies the sets \(Z^0,Z^1\),
and some enumerated string satisfies their prescription. Its coloring
separates \(A,B\) and has at most \(\abs{A\cup B}-1\le r-1\)
color-changing edges in \(\merge_M(A\cup B)\). When both sets are
empty, every coloring separates them and the selected union has no edges.\space

The number of strings is at most
\begin{equation}\label{eq:coloring-family-size}
 \bigl(2+r\log n\bigr)^{O(r)}\log n
   \le r^{O(r)}(\log n)^{O(r)}
   \le 2^{O(r\log r)}n^{O(1)}.
\end{equation}
For the last inequality in \eqref{eq:coloring-family-size}, take
\(a=cr\), where \(c>0\) is a fixed constant bounding the exponent
on \(\log n\), and put \(u=(\log n)/a\). Since \(u\le2^u\),
\[
 (\log n)^{cr}=a^a u^a\le a^a2^{au}=(cr)^{cr}n.
\]
The extra factor \((cr)^{cr}\), together with \(r^{O(r)}\), is
absorbed into \(2^{O(r\log r)}\). Each string produces its coloring
by one traversal of \(\merge_M\) in linear time. This also gives
the claimed running time bound.\space
\end{proof}

\subsection{Selecting a representative family}
\label{sec:phi-selecting-family}

We now use the separating colorings to select at most one input pair
per coloring and show that the selected pairs form a representative family.

\begin{proof}[Proof of Theorem~\ref{thm:phi-tree-separation}]
The cases \(p=0\) and \(p=r\) are immediate: retain a
minimum-cost empty set in the first case, and a pair
maximizing \(\Phi(A)-w\) in the second. We may therefore
assume \(0<p<r\) and \(n\ge2\).

Construct \(\merge_M\) and the coloring family from
Corollary~\ref{cor:phi-bit-string-colorings}. For each coloring~\(\chi\), call an input pair \((A,w)\) \emph{eligible}
if the edge incident with each leaf of~\(A\) is red and
\[
 \bigl|\{uv\in E(\merge_M(A)):c(u)\ne c(v)\}\bigr|\le r,
\]
where~\(c\) is the stored vertex coloring of~\(\chi\). The second
condition counts parent--child color changes only within
\(\merge_M(A)\); the root bit is not counted.\space
Among the eligible pairs, retain one maximizing
\begin{equation}\label{eq:coloring-selection-score}
 \operatorname{red}_\chi(A)-w.
\end{equation}
Retain nothing if there is no eligible pair. Let~\(\widehat{\cA}\) be the union of these choices.

Fix a completion~\(B\) of size \(r-p\) for which a compatible
input pair exists, and let \((A,w)\) maximize
\(\Phi(A\cup B)-w\). Choose the separating coloring~\(\chi\)
provided by Corollary~\ref{cor:phi-bit-string-colorings}, with at most
\(r-1\) color-changing edges in \(\merge_M(A\cup B)\).
In particular, its restriction to \(\merge_M(A)\) satisfies the
color-change bound. Every leaf edge of~\(A\) is red and every
leaf edge of~\(B\) is blue, because \(A\cap B=\varnothing\).
Thus \((A,w)\) is eligible.\space The retained pair \((A',w')\) for this coloring
is also eligible. Every leaf of~\(A'\) has a red incident edge,
whereas every leaf of~\(B\) has a blue incident edge. Hence
\(A'\cap B=\varnothing\). By the choice of the retained pair,
\[
 \operatorname{red}_\chi(A')-w'\ge \operatorname{red}_\chi(A)-w.
\]
By Equation~\eqref{eq:phi-path-union} and
Observation~\ref{obs:phi-colored-length}, applying its inequality to
\(A',B\) and its equality case to the separated pair \(A,B\),\space
\begin{equation}\label{eq:coloring-representative-score}
\begin{aligned}
 \Phi(A'\cup B)-w'
 &\ge \operatorname{red}_\chi(A')+\operatorname{blue}_\chi(B)-h(\rho)-w'\\
 &\ge \operatorname{red}_\chi(A)+\operatorname{blue}_\chi(B)-h(\rho)-w\\
 &=\Phi(A\cup B)-w.
\end{aligned}
\end{equation}
 The reverse inequality
between the two maxima follows from
\(\widehat{\cA}\subseteq\cA\).
Thus~\(\widehat{\cA}\) is representative in the sense of
Definition~\ref{def:representative}.

Each coloring contributes at most one pair, giving the size bound.
For each input pair, a bottom-up traversal of \(\merge_M\)
identifies \(\merge_M(A)\), sums its red edge lengths, and counts
edges whose stored endpoint colors differ. Together with inspecting
the leaf edges of~\(A\), this checks eligibility in~\(O(n)\) time
per pair and \(O(|\cA|n)\) time per coloring, giving the claimed
real-RAM running time.\space

For later length comparisons, fix a coloring~\(\chi\) and an
eligible pair \((A,w)\). The quantity \(\operatorname{red}_\chi(A)\)
has a short expression in the underlying edge weights.
The subtree \(\merge_M(A)\) has \(O(|A|)\) branching vertices.
Split at these vertices and at the at most~\(r\) color-changing edges.
Its red edges then form \(O(|A|+r)=O(r)\) directed path segments,
each of whose lengths telescopes to the difference of its endpoint
heights. Every nonzero height is an edge weight of~\(M\).
Thus \(\operatorname{red}_\chi(A)\) is a signed sum of~\(O(r)\)
underlying edge weights, computable by this same traversal.
In the Euclidean dynamic program in fixed dimension, \(r=O(k)\),
and each stored cost is also a sum of~\(O(k)\) original or virtual
edge weights. A virtual bottleneck weight equals an original terminal
MST edge length. Comparing two eligible scores therefore reduces to~\(O(k)\) signed distances after telescoping. For integer input
coordinates, Corollary~\ref{cor:length-comparison-bits} gives
\(2^{O(k)}N^{O(1)}\) bit operations per comparison, where~\(N\) is
the total binary coordinate encoding length. This conclusion concerns
these geometric costs; the abstract theorem permits arbitrary real costs.

For integer edge weights of at most~\(\beta\) bits and rational costs of at most~\(b\) bits, each sum has\space \(O(\beta+\log n)\) bits,
so computing and comparing scores with rational costs takes polynomial
time in \(n+\beta+b\). The coloring family can also be enumerated within the stated bound.\space
\end{proof}

\subsection{Length comparisons with bit operations}
\label{sec:length-comparisons}

For integer input coordinates, Euclidean distances are square roots
of nonnegative integers. We use the following standard separation
bound; see also Eisenbrand, Haeberle, and
Singer~\cite[Section~1, equation~(2)]{EisenbrandHaeberleSinger2024}.

\begin{theorem}[Burnikel, Fleischer, Mehlhorn, and Schirra~\cite{BurnikelFleischerMehlhornSchirra2000}]
\label{thm:square-root-separation}
Let
\[
 z=\sum_{i=1}^{t}x_i\sqrt{a_i},
\]
where \(t\ge1\), \(x_i\in\Z\), and the~\(a_i\) are positive
integers. If \(z\ne0\), then
\[
 |z|\ge\left(t\max_{1\le i\le t}\bigl(|x_i|\sqrt{a_i}\bigr)\right)^{-(2^t-1)}.
\]
\end{theorem}

\begin{corollary}\label{cor:length-comparison-bits}
Let \(z=\sum_{i=1}^t\sigma_i\sqrt{a_i}\), where \(t\ge1\),
\(\sigma_i\in\{-1,1\}\), and the~\(a_i\) are nonnegative integers
whose total binary encoding length is~\(N\). Approximating each
square root to \(2^{O(t)}N\) bits of precision suffices to determine
the sign of~\(z\), including whether \(z=0\). These approximations and
the sign determination can be computed deterministically using
\(2^{O(t)}N^{O(1)}\) bit operations.
\end{corollary}

\begin{proof}
If all~\(a_i\) are zero, return zero. Otherwise, let~\(L\) be the
maximum binary encoding length of the~\(a_i\), and put
\[
 h=\lceil\log_2 t\rceil+\lceil L/2\rceil,
 \qquad B=(2^t-1)h,
 \qquad \delta=2^{-B}.
\]
Since \(t\max_i\sqrt{a_i}\le t2^{L/2}\le2^h\),
Theorem~\ref{thm:square-root-separation}, omitting zero terms if
necessary, gives \(|z|\ge\delta\) whenever \(z\ne0\).
Approximate each square root with absolute error at
most \(\delta/(4t)\), and let~\(\widehat z\) be the resulting signed
sum. Then \(|z-\widehat z|\le\delta/4\). If \(z=0\), we have
\(|\widehat z|\le\delta/4\); otherwise, \(|\widehat z|\ge3\delta/4\)
and~\(\widehat z\) has the same sign as~\(z\). Thus the test
\(|\widehat z|<\delta/2\) detects zero, and otherwise the sign of~\(\widehat z\) is the answer.

The required accuracy uses \(O(B+\log t+L)=O(2^tN)\)
bits, including the \(O(N)\)-bit integer part. Standard algorithms
compute~\(p\) fractional bits of the square root of an \(L\)-bit
nonnegative integer in \((L+p)^{O(1)}\) bit operations; see Brent and
Zimmermann~\cite[Sections~3.5 and~4.2.3]{BrentZimmermann2010}.
Taking \(p=O(2^tN)\), computing the~\(t\) approximations and
performing the additions and threshold test therefore takes
\(2^{O(t)}N^{O(1)}\) bit operations.
\end{proof}

\begin{corollary}[Bit complexity of the discrete Euclidean algorithm]
\label{cor:euclidean-bit-complexity}
For every fixed dimension~\(d\), Discrete Euclidean
\(k\)-Steiner Tree with fixed-point input coordinates can be solved
deterministically in \(2^{O(k\log k)}N^{O(1)}\) bit operations,
where~\(N\) is the total binary encoding length of the coordinates
of the terminal and candidate points.
\end{corollary}

\begin{proof}
Our goal is to show that all comparisons between lengths
throughout the algorithm can be handled using
Corollary~\ref{cor:length-comparison-bits}. It suffices to verify that
every comparison in the algorithm reduces to determining the sign of a
signed sum of~\(O(k)\) square roots of nonnegative integers.

Multiply all coordinates by a common power of two to obtain
integer coordinates. This preserves the optimal solution and increases
the total encoding length by at most a polynomial factor in~\(N\).
Every Euclidean edge length is now the square root of a nonnegative
integer of \(N^{O(1)}\) bits. Individual lengths can be ordered by
comparing their squares, so the terminal MST, its merge tree, and the
values~\(\ell(u,v)\) can be constructed in polynomial time.

Use the bounded-budget dynamic program of
Section~\ref{sec:algorithm} with \(b=O(k)\), as supplied by
Lemma~\ref{lem:degree}. Each partial realization has~\(O(k)\) edges,
so its cost is a sum of~\(O(k)\) distances: a virtual edge contributes
the length of an edge of the fixed terminal MST. Store these costs
as lists of distances rather than numerical sums. By the
height-difference argument in the proof of
Theorem~\ref{thm:phi-tree-separation}, for each coloring~\(\chi\)
and eligible pair \((A,w)\), the quantity
\(\operatorname{red}_\chi(A)\) is a signed sum of~\(O(k)\)
terminal-MST edge lengths. Comparing the selection scores
\(\operatorname{red}_\chi(A)-w\) in
\eqref{eq:coloring-selection-score} therefore reduces to determining
the sign of a signed sum of~\(O(k)\) square roots.
The cases \(p=0\) and \(p=r\) have the same property, since~\(\Phi(A)\) is the sum of at most \(r-1=O(k)\) values of~\(\ell(u,v)\).

At the end of the dynamic program, compare the values
\(w-\Phi(A)\) with one another and with zero. The common summand~\(w(M)\) cancels, so these comparisons also involve only~\(O(k)\)
distance terms; one never needs to compare sums containing all
terminal-MST edges. Corollary~\ref{cor:length-comparison-bits}
therefore implements every such comparison exactly, including ties,
in \(2^{O(k)}N^{O(1)}\) bit operations. All remaining operations
manipulate combinatorial data or polynomial-length integers.
Multiplying this cost by the number of operations in
Theorem~\ref{thm:euclidean}, and using \(n\le N\), gives
\(2^{O(k\log k)}N^{O(1)}\) bit operations.
\end{proof}

\section{Algebraic computation of representative families}\label{sec:valuated-algorithm}

In this section, we prove Theorem~\ref{thm:representative-integer}, the algebraic version of computing representative families with respect to the function $\Phi$.

\integerrepresentativetheorem*

First we introduce valuated matroids and their representations using polynomial matrices. We show that $\Phi$ indeed has such a representation. Finally, we show how to compute representative families for any valuated matroid represented this way.

\subsection{Valuated matroids}\label{sec:valuated-matroids}

To obtain a faster algorithm for polynomially
bounded integer weights, we now introduce the algebraic framework.

A \emph{matroid of rank~\(r\)} on a finite ground set~\(U\) can be
specified by a nonempty family \(\mathcal B\subseteq\binom Ur\),
whose members are called \emph{bases}, satisfying the
\emph{basis-exchange axiom}: for all \(A,B\in\mathcal B\) and
\(e\in A\setminus B\), there is an \(f\in B\setminus A\) such that
\(A-e+f\in\mathcal B\). A set is \emph{independent} if it is
contained in a basis. Here and below,
\(A-e+f=(A\setminus\{e\})\cup\{f\}\).

A standard consequence is the \emph{symmetric basis-exchange property}:
for any bases \(A,B\) and any \(e\in A\setminus B\), there is an
\(f\in B\setminus A\) such that \emph{both}
\[
 A-e+f\in\mathcal B
 \qquad\text{and}\qquad
 B-f+e\in\mathcal B.
\]
Thus the same pair of elements can be exchanged in both directions
while preserving both bases. The valuated exchange axiom below
strengthens this property by also comparing the sum of their values.

A valuated matroid additionally assigns a value to each basis, with
an exchange rule controlling how these values change. We use the
maximum convention throughout~\cite{Dress1992,Speyer2008}.

\begin{definition}[Valuated matroid]\label{def:valuated-matroid}
A rank-\(r\) valuated matroid on a finite set~\(U\) is a function
\(\nu:\binom Ur\to\mathbb R\cup\{-\infty\}\), not identically
\(-\infty\), with the following property. If \(A,B\) have finite
value and \(e\in A\setminus B\), there exists \(f\in B\setminus A\)
such that
\[
 \nu(A)+\nu(B)\le
 \nu(A-e+f)+\nu(B-f+e).
\]
\end{definition}

The finite-valued sets form the bases of an ordinary matroid: the
inequality ensures that both exchanged sets are bases. Conversely,
assigning value zero to every basis of a matroid, and \(-\infty\)
to the other \(r\)-sets, satisfies this axiom by symmetric basis
exchange. Adding an element weight~\(w_e\) for every element of a
basis gives another example, because the total weight of the two
bases is unchanged by a symmetric exchange.

In our application, the ground set is the terminal set~\(P\). The
underlying matroid is the rank-\(r\) uniform matroid: its elements are
individual terminals, and its bases are all \(r\)-element subsets of~\(P\). A basis~\(C\) represents a completed attachment set. We assign
each basis~\(C\) the value~\(\Phi(C)\), as defined in
Equation~\eqref{eq:phi-definition}. These values are generally not sums
of fixed individual terminal weights. Subsection~\ref{sec:phi-deterministic-representation} constructs a
determinant-degree representation of these values, which establishes
the valuated-matroid property.

\subsection{Rational functions and determinant values}\label{sec:degree-field}

An ordinary polynomial in~\(t\) is a finite sum \(f(t)=\sum_{i=0}^d a_i t^i\), with coefficients in~\(\mathbb Q\) and nonnegative integer exponents. For \(f\ne0\),
its degree is the largest index with nonzero coefficient, after
cancellation. These polynomials form the ring \(\mathbb Q[t]\).
In our inputs and outputs, ordinary polynomials are represented
explicitly by a list of coefficients indexed by their corresponding
powers of~\(t\).

We work over the rational-function field \(\F=\mathbb Q(t)\).
Its elements are fractions \(f/g\), where \(f,g\in\mathbb Q[t]\)
and \(g\ne0\). Thus \(\mathbb Q[t]\subseteq\mathbb Q(t)\). Define
\[
 \deg(f/g)=\deg f-\deg g\quad(f\ne0),
 \qquad \deg0=-\infty.
\]
This is well-defined: if \(f/g=f'/g'\ne0\), then \(fg'=f'g\),
and the product rule for polynomial degrees gives
\(\deg f+\deg g'=\deg f'+\deg g\).
Although polynomial exponents are nonnegative, a rational function
can have negative degree. For example,
\[
 \left(\frac{t^3+1}{t+1}\right)^{-1}
 =\frac{t+1}{t^3+1},\qquad
 \deg\left(\frac{t+1}{t^3+1}\right)=-2.
\]
Inversion exchanges numerator and denominator; no series expansion
is involved.

The degree satisfies
\begin{equation}\label{eq:degree-rules}
 \deg(fg)=\deg f+\deg g,
 \qquad \deg(f+g)\le\max\{\deg f,\deg g\}.
\end{equation}
The product rule is stated for nonzero factors; zeros use the
\(-\infty\) convention.

Let~\(U\) be a finite ground set and let~\(X\) be a matrix over~\(\F\) with \(r\ge1\) rows and columns indexed by~\(U\).
For \(A\subseteq U\), write~\(X_A\) for its columns in a fixed
ground-set order. For \(\abs A=r\), define
\begin{equation*}
 \Psi(A)=\deg\det X_A.
\end{equation*}
Thus \(\Psi(A)=-\infty\) when those columns are dependent.
If~\(X\) has full row rank, its nonsingular \(r\)-column sets are
the bases of a linear matroid, and their determinant degrees give a
\emph{representable valuated matroid}
\cite{Dress1992,Speyer2008}. The exchange axiom follows from the classical theorem below. Our algorithms use this matrix representation, rather
than only an oracle for the values of the abstract valuated matroid.
The arguments also allow rank-deficient~\(X\), when every
\(r\)-element set has value \(-\infty\).

Throughout this section, a \emph{minor} is the determinant of a square
submatrix. Its degree is the degree of that determinant, not the
largest degree among its entries. For example,
\[
 \det\begin{pmatrix}t^3+1&t^3\\1&1\end{pmatrix}=1,
\]
whose degree is zero, although some entries have degree three.

The following classical result of Dress and Wenzel shows that
determinant degrees define a valuated matroid.

\begin{theorem}[{\cite{Dress1992}}]
\label{prop:det-valuated-exchange}
Let~\(X\) be a full-row-rank \(r\)-by-\(|U|\) matrix over~\(\F\),
with columns indexed by a finite set~\(U\). For each
\(A\in\binom Ur\), let~\(X_A\) contain the columns indexed by~\(A\), in a fixed ground-set order. Then
\[
 \Psi(A)=\deg\det X_A,
 \qquad\text{with }\deg0=-\infty,
\]
defines a rank-\(r\) valuated matroid on~\(U\).
\end{theorem}

The following lemma allows us to compute these degrees via interpolation.

\begin{lemma}[{\cite[Sections~5.2 and~5.5]{vonZurGathenGerhard2013}}]
\label{lem:determinant-interpolation}
Let \(H\in\mathbb Q[t]^{m\times m}\) have entries of degree at
most~\(d\), with rational coefficients of at most~\(b\) bits,
given explicitly. One can compute the polynomial \(\det H\)
and its degree (including \(-\infty\) for zero) deterministically in
\((m+d+b)^{O(1)}\) bit operations.
The output has degree at most \(md\) and coefficient bit lengths
polynomial in \(m,d,b\).
\end{lemma}

\subsection{A deterministic matrix for the attachment value}\label{sec:phi-deterministic-representation}

In this section the terminal edge weights are nonnegative integers.
We construct a matrix over \(\mathbb Q[t]\), using the degree
defined in Subsection~\ref{sec:degree-field}. Use the previously fixed
depth-first leaf order \(v_1,\ldots,v_n\) from Section~\ref{sec:merge-tree}.
Recall that \(d_s=\ell(v_s,v_{s+1})\). Lemma~\ref{lem:phi-ordered-path}
expresses~\(\Phi(A)\) as the sum of the maximum \(d_s\)-values
between consecutive selected terminals.

Define the~\(r\) by~\(n\) matrix~\(X\) via its entries as follows:

\begin{equation}\label{eq:matrix}
 X_{1,j}=1,\qquad
 X_{i+1,j}=\sum_{s<j}s^{i-1}t^{d_s}
 \quad(1\le i<r,\ 1\le j\le n).
\end{equation}

The matrix~\(X\) uses only integer coefficients, of bit length
\(O(r\log n)\). For \(r=1\), take just the row of ones.
\begin{lemma}[Prefix-sum representation]\label{lem:determinant}
For every \(A\subseteq P\) of size~\(r\),
\[
 \deg\det X_A=\Phi(A).
\]
Every such determinant is nonzero.
\end{lemma}

\begin{proof}
The assertion is immediate for \(r=1\).
For \(r\ge2\), list the selected indices as
\(j_1<\cdots<j_r\). Starting with the last selected column and
working backward, subtract the preceding selected column from
each column after the first. Thus the new column at position
\(a+1\) is \(X_{j_{a+1}}-X_{j_a}\), with both columns on the
right taken from the original matrix. Each subtraction preserves
the determinant. It changes the first row to
\((1,0,\ldots,0)\), and the prefix sums telescope:
\[
 X_{i+1,j_{a+1}}-X_{i+1,j_a}
 =\sum_{s=j_a}^{j_{a+1}-1}s^{i-1}t^{d_s}.
\]
Expansion along the first row has positive cofactor sign and reduces
\(\det X_A\) to the determinant with columns
\begin{equation}\label{eq:prefix-difference-columns}
 \sum_{j_a\le s<j_{a+1}}t^{d_s}(1,s,\ldots,s^{r-2})^{\mathsf T},
 \qquad 1\le a<r.
\end{equation}
To spell out the expansion, put
\(J_a=\{j_a,\ldots,j_{a+1}-1\}\) for \(1\le a<r\), and
\(u(s)=(1,s,\ldots,s^{r-2})^{\mathsf T}\).
Linearity in the first column replaces the sum in
Equation~\eqref{eq:prefix-difference-columns}, for \(a=1\), by a sum of
determinants, one for each \(s_1\in J_1\). Here~\(s_1\) is the
running index for the first column's sum:
\[
 \det X_A
 =\sum_{s_1\in J_1}
 \det\left[
 t^{d_{s_1}}u(s_1)
 \;\middle|\;
 \sum_{s_2\in J_2}t^{d_{s_2}}u(s_2)
 \;\middle|\;\cdots\;\middle|\;
 \sum_{s_{r-1}\in J_{r-1}}t^{d_{s_{r-1}}}u(s_{r-1})
 \right].
\]
For \(r=2\), the other columns are absent.
Repeating this in each column, and then pulling its scalar
\(t^{d_{s_a}}\) outside the determinant, gives
\begin{align*}
 \det X_A
 &=\sum_{s_1\in J_1}\cdots\sum_{s_{r-1}\in J_{r-1}}
       \det\bigl[t^{d_{s_1}}u(s_1)\mid\cdots\mid
                     t^{d_{s_{r-1}}}u(s_{r-1})\bigr]\\
 &=\sum_{s_1\in J_1}\cdots\sum_{s_{r-1}\in J_{r-1}}
       t^{d_{s_1}+\cdots+d_{s_{r-1}}}
       \det\begin{pmatrix}
          1&1&\cdots&1\\
          s_1&s_2&\cdots&s_{r-1}\\
          \vdots&\vdots&&\vdots\\
          s_1^{r-2}&s_2^{r-2}&\cdots&s_{r-1}^{r-2}
       \end{pmatrix}.
\end{align*}
By the standard Vandermonde determinant formula, the last determinant
is \(\prod_{1\le a<b<r}(s_b-s_a)\).
Consequently,
\begin{equation}\label{eq:phi-positive-expansion}
 \det X_A
 =
 \sum_{\substack{j_a\le s_a<j_{a+1}\\1\le a<r}}
 \left(\prod_{1\le a<b<r}(s_b-s_a)\right)
 t^{\,\sum_{a=1}^{r-1}d_{s_a}}.
\end{equation}
The intervals~\(J_a\) are disjoint and ordered, so every summand has
\(s_1<\cdots<s_{r-1}\) and a strictly positive coefficient.
The empty product is one. If several summands have the same
exponent, their coefficients add to a strictly positive number.
Every exponent in the expansion has the form
\(\sum_{a=1}^{r-1}d_{s_a}\), where \(s_a\in J_a\).
For each such choice,
\[
 \sum_{a=1}^{r-1}d_{s_a}
 \le \sum_{a=1}^{r-1}\max_{s\in J_a}d_s.
\]
Choosing each \(s_a\in J_a\) to attain \(\max_{s\in J_a}d_s\) gives
equality. Since all coefficients in the expansion are positive, this
exponent occurs with a nonzero coefficient. Consequently, using
Lemma~\ref{lem:phi-ordered-path} for the final equality,
\[
 \deg\det X_A
 =\sum_{a=1}^{r-1}\max_{s\in J_a}d_s
 =\Phi(A).\qedhere
\]
\end{proof}

\begin{example}\label{ex:matrix}
In Example~\ref{ex:six}, the depth-first order is \(a,b,c,d,e,f\)
and the consecutive bottleneck distances are \(1,3,1,5,1\).
For \(r=3\), the matrix is
\[
 X=\begin{pmatrix}
 1&1&1&1&1&1\\
 0&t&t+t^3&2t+t^3&2t+t^3+t^5&3t+t^3+t^5\\
 0&t&t+2t^3&4t+2t^3&4t+2t^3+4t^5&9t+2t^3+4t^5
 \end{pmatrix}.
\]
The determinant on columns \(a,c,f\) is
\(2t^8+3t^6+4t^4+6t^2\),
of degree \(8=\ell(a,c)+\ell(c,f)\).
\end{example}

\subsection{Representative families from determinant degrees}\label{sec:representatives}

For a matrix~\(X\) with columns indexed by~\(U\) and a set
\(C\subseteq U\), write~\(X_C\) for the submatrix consisting of the
columns indexed by~\(C\). We use the convention \(\deg0=-\infty\).

We now show how the minors of a matrix representing a valuated matroid
can be used to construct representative families. Weighted families and
representative families are as in Definition~\ref{def:representative}.
The input consists of pairs \((A,w)\), where~\(A\) is a \(p\)-element
set of column indices in~\(U\) and~\(w\) is its cost. A representative
family retains a subfamily of these same pairs. For each disjoint
extension~\(B\) of size \(r-p\), completing~\(A\) to an \(r\)-element
set, it preserves the maximum completed score
\(\deg\det X_{A\cup B}-w\).

The following example illustrates how a representative subfamily
preserves the best completed value for every extension.

\begin{example}\label{ex:valuated-representative}
Take \(U=\{a,b,c\}\), \(r=2\), and
\[
 X=\begin{pmatrix}1&1&1\\0&t&t^2\end{pmatrix},
\]
with columns ordered \(a,b,c\). Its three maximal determinants are~\(t\), \(t^2\), and \(t^2-t\), so
\[
 \Psi(\{a,b\})=1,\qquad
 \Psi(\{a,c\})=\Psi(\{b,c\})=2.
\]
Let~\(\cA\) contain each singleton with cost zero. The completed
scores are shown below; the pairs shown in bold form a representative subfamily.
An overlapping extension has score \(-\infty\).
\[
\begin{array}{c@{\qquad}ccc}
\toprule
 &B=\{a\}&B=\{b\}&B=\{c\}\\
\midrule
\boldsymbol{(\{a\},0)}&-\infty&1&2\\
(\{b\},0)&1&-\infty&2\\
\boldsymbol{(\{c\},0)}&2&2&-\infty\\
\midrule
\text{maximum of all rows}&2&2&2\\
\text{maximum of bold pairs}&2&2&2\\
\bottomrule
\end{array}
\]
No single row preserves all extensions, but the two retained rows do.
\end{example}

Let~\(X\) have~\(r\) rows with entries in \(\mathbb Q[t]\).
Put \(q=\binom rp\). Write \(X[I,A]\) for the submatrix on
rows~\(I\) and columns~\(A\).
For a \(p\)-element set~\(A\), define the vector
\[
 y_A=\bigl(\det X[I,A]\bigr)_{I\in\binom{[r]}p}\in\mathbb Q[t]^q.
\]
Thus~\(y_A\) has dimension \(q=\binom rp\). For \(p=0\), it is
the one-dimensional vector \((1)\), using the convention that the
empty determinant is one.

To prove Theorem~\ref{thm:representative-integer}, we establish the
following more general statement for polynomial matrices. Applying it
to the matrix in Lemma~\ref{lem:determinant} gives the stated
integer-weight algorithm for~\(\Phi\).

\begin{theorem}[Representative families from polynomial matrices]
\label{thm:valuated}
Let \(X\in\mathbb Q[t]^{r\times n}\), where \(1\le r\le n\),
with columns indexed by a set~\(U\). Suppose its entries have
degree at most~\(d\), and define
\[
 \Psi(C)=\deg\det X_C\qquad(C\in\tbinom Ur).
\]
Let \(0\le p\le r\) and let~\(\cA\) be a nonempty family of
weighted pairs \((A,w)\), with \(A\in\binom Up\) and rational cost~\(w\).
If all coefficients of~\(X\) and all costs have at most~\(b\) bits, a representative subfamily of~\(\cA\) with respect to~\(\Psi\),
of size at most \(\binom rp\), can be constructed
deterministically in time \(2^{O(r)}\lvert\cA\rvert(n+d+b)^{O(1)}\),
measured in bit operations.
\end{theorem}

The next lemma selects a small family of vectors with polynomial entries.
We denote the inner product of~\(u\) and~\(v\) by \(\langle u,v\rangle\).
We will apply the lemma to the vectors~\(y_A\), computing their
entries by interpolation. The completed score for~\(A\) and its extension~\(B\) is evaluated by pairing~\(y_A\) with a vector~\(z_B\) that depends
only on~\(B\).

Fix \(B\subseteq U\) of size \(r-p\). The generalized Laplace expansion
of the determinant of the block matrix \([X_A\mid X_B]\) along its first~\(p\) columns~\cite[Theorem~25.6.1]{Godsil2021} gives
\[
 \det[\,X_A\mid X_B\,]
 =\sum_{I\in\binom{[r]}p}
  (-1)^{\sum_{i\in I}i+p(p+1)/2}
  \det X\bigl[I,A\bigr]\,\det X\bigl[[r]\setminus I,\,B\bigr].
\]
For fixed~\(B\), define the vector
\[
 z_B=\bigl((-1)^{\sum_{i\in I}i+p(p+1)/2}
       \det X\bigl[[r]\setminus I,\,B\bigr]\bigr)_{I\in\binom{[r]}p}.
\]

Like~\(y_A\), the vector~\(z_B\) lies in \(\mathbb Q[t]^q\) and has
dimension \(q=\binom rp\), with coordinates indexed by the same
\(p\)-element row sets~\(I\). Then
\begin{equation}\label{eq:laplace}
 \langle z_B,y_A\rangle=\det[\,X_A\mid X_B\,].
\end{equation}
If \(A\cap B\ne\varnothing\), a repeated column makes this
determinant zero. If the sets are disjoint, reordering columns gives
\(X_{A\cup B}\) up to a sign. Taking degrees and subtracting the input cost gives
\begin{equation}\label{eq:extension-degree}
 \deg\langle z_B,y_A\rangle-w=
 \begin{cases}
 \Psi(A\cup B)-w,&A\cap B=\varnothing,\\
 -\infty,&A\cap B\ne\varnothing.
 \end{cases}
\end{equation}
We need a small subfamily preserving the maximum of these scores
for every vector paired with the input vectors.

We now consider the vectors~\(y_A\) as vectors in \(\mathbb Q(t)^q\).
Our goal is to retain a small subfamily of the weighted pairs \((y_A,w)\)
that preserves the maximum completed score for every extension~\(B\).
Choosing an arbitrary basis of their linear span need not preserve the
completed scores. For example, suppose two one-dimensional vectors
are \((1)\) and \((t)\), both with cost zero. Either vector spans both over~\(\mathbb Q(t)\), but pairing them with \((1)\) gives degrees \(0\) and
\(1\), respectively. Retaining only \((1)\) therefore loses the maximum
score. Retaining \((t)\) works instead: the discarded vector satisfies
\((1)=t^{-1}(t)\), with a coefficient of negative degree. The next lemma
controls the degrees of the coefficients expressing discarded vectors
in terms of retained vectors, ensuring that the completed scores are
preserved.

The following lemma can be deduced from a combination of results on
valuated matroids and modules over valuation rings
\cite{DressWenzel1990,BattistellaEtAl2024,ChernikovMennen2023}.
We give a self-contained proof.

\begin{lemma}[Selection of weighted vectors]\label{lem:basis}
Let~\(\mathcal V\) be a nonempty family of pairs \((y,w)\), where
\(y\in\mathbb Q[t]^q\), \(q\ge1\), and \(w\in\mathbb Q\).
Suppose every coordinate polynomial has degree at most~\(d\),
and all its coefficients and all costs have at most~\(b\) bits.
A subfamily of at most~\(q\) pairs preserving
\[
 \max_{(y,w)\in\mathcal V}
       \bigl(\deg\langle z,y\rangle-w\bigr)
 \qquad\text{for every }z\in\mathbb Q[t]^q
\]
can be constructed deterministically in time
\(|\mathcal V|(q+d+b)^{O(1)}\), measured in bit operations.
\end{lemma}

\begin{proof}
We use the fraction field \(\F=\mathbb Q(t)\) for spans,
independence, and linear-combination coefficients.
We will only retain pairs \((y_1,w_1),\ldots,(y_m,w_m)\) whose vectors are
independent. We want to maintain the following invariant throughout our procedure:
every processed pair \((y,w)\) has a representation
\begin{equation}\label{eq:weighted-span-invariant}
 y=\sum_{i=1}^m a_i y_i,
 \qquad\text{such that}\qquad \deg a_i\le w-w_i\quad\text{for every }i.
\end{equation}

\smallskip\noindent\emph{Process a new pair.}
Initially the list is empty. For a new pair \((y,w)\), append it
if~\(y\) is outside the current span. Otherwise independence makes
the coefficients in \(y=\sum_i a_i y_i\) unique. Define
\[
 \delta_i=\deg a_i-w+w_i.
\]
If all \(\delta_i\le0\), discard the pair. Otherwise choose~\(j\)
maximizing~\(\delta_j\) and replace \((y_j,w_j)\) by \((y,w)\).
The zero vector is always discarded, including when the list is
empty and its representation is the empty sum.

\smallskip\noindent\emph{Verify the easy invariant cases.}
Appending leaves all old representations valid, with coefficient
zero on the new vector. The new vector represents itself with
coefficient one, of degree \(0=w-w\). Discarding is allowed exactly
when its coefficients satisfy \eqref{eq:weighted-span-invariant}.

\smallskip\noindent\emph{Verify a replacement.}
Since \(\delta_j>0\), the coefficient~\(a_j\) is nonzero. Solve
for the removed vector:
\begin{equation}\label{eq:basis-replacement}
 y_j=a_j^{-1}y-\sum_{i\ne j}(a_i/a_j)y_i.
\end{equation}
The new coefficients satisfy the bounds appropriate to cost~\(w_j\):
\begin{equation}\label{eq:basis-replacement-degrees}
\begin{aligned}
 \deg(a_j^{-1})
 &=-\deg a_j=w_j-w-\delta_j<w_j-w,\\
 \deg(a_i/a_j)
 &=\deg a_i-\deg a_j
   =w_j-w_i+\delta_i-\delta_j\le w_j-w_i
       \qquad(i\ne j,\ a_i\ne0).
\end{aligned}
\end{equation}
The last inequality in \eqref{eq:basis-replacement-degrees} follows from the maximality of~\(\delta_j\).

Next, we verify that every earlier pair \((y',w')\) continues to
satisfy the invariant after replacing \((y_j,w_j)\) by \((y,w)\).
Write \(y'=\sum_i h_i y_i\), with \(\deg h_i\le w'-w_i\).
Substitute \eqref{eq:basis-replacement}. The coefficient
of the new vector~\(y\) is \(h_j/a_j\), with degree at most
\[
 (w'-w_j)+(w_j-w)=w'-w.
\]
The coefficient of each remaining~\(y_i\) is
\(h_i-h_j a_i/a_j\). Its degree is at most
\[
 \max\{w'-w_i,(w'-w_j)+(w_j-w_i)\}=w'-w_i
\]
by the degree rules \eqref{eq:degree-rules}, the earlier pair's
invariant \eqref{eq:weighted-span-invariant}, and the replacement bounds
\eqref{eq:basis-replacement-degrees}. Thus the invariant survives for every
earlier pair. It also holds for the newly retained pair \((y,w)\).
The new list spans the old one by \eqref{eq:basis-replacement}, and~\(y\) belonged to the old span. Its~\(m\) vectors therefore still
span an \(m\)-dimensional space and remain independent.

\smallskip\noindent\emph{Deduce preservation of every inner product.}
Fix \(z\in\mathbb Q[t]^q\). For any processed pair \((y,w)\),
linearity and \eqref{eq:weighted-span-invariant} give
\[
 \langle z,y\rangle
 =\left\langle z,\sum_i a_i y_i\right\rangle
 =\sum_i a_i\langle z,y_i\rangle.
\]
By \eqref{eq:degree-rules}, the degree of a sum is at most the
maximum degree of its summands, and product degrees add. After
subtracting~\(w\), these facts give the first inequality below;
the invariant's coefficient bounds give the second.
\begin{align*}
 \deg\langle z,y\rangle-w
 &\le\max_i\bigl(\deg a_i+\deg\langle z,y_i\rangle-w\bigr)\\
 &\le\max_i\bigl(\deg\langle z,y_i\rangle-w_i\bigr).
\end{align*}
Throughout the procedure, the retained vectors remain linearly
independent in the \(q\)-dimensional space \(\mathbb Q(t)^q\).
Consequently, the resulting subfamily contains at most~\(q\) pairs,
as claimed.

\smallskip\noindent\emph{Implementation and running time.}
We implement the keep, discard, and replace decisions using determinants
of matrices. For a matrix~\(H\) and a set of row indices~\(J\), write
\(H[J]\) for the submatrix consisting of those rows and all columns;
for a vector~\(v\), write \(v[J]\) for its restriction to those
coordinates. Store the retained vectors~\(y_i\) as the columns of a
matrix~\(Y\), together with the corresponding weights~\(w_i\) and a
set~\(I\) of~\(m\) row indices such that \(Y[I]\) is nonsingular.
Initially, \(m=0\), \(I=\varnothing\), and \(\det Y[I]=1\).

To determine whether a new vector~\(y\) lies in the span of the retained
vectors, compute \(\det([Y\mid y][I\cup\{j\}])\) for each
\(j\notin I\). If one of these determinants is nonzero, the columns
of \([Y\mid y]\) are linearly independent. Thus~\(y\) lies outside
the current span, and we append the pair \((y,w)\) to the retained
family. We also add the corresponding row index~\(j\) to~\(I\).

Suppose all the tested determinants vanish. The rows of \([Y\mid y]\)
indexed by~\(I\) are linearly independent because \(Y[I]\) is
nonsingular. For each \(j\notin I\), the vanishing determinant of
\([Y\mid y][I\cup\{j\}]\) therefore implies that row~\(j\) lies in
the span of those rows. Thus \([Y\mid y]\) has row rank~\(m\) and
hence column rank~\(m\), so~\(y\) lies in the span of the retained
vectors. If \(m=q\), the retained vectors already span the whole
space, and no determinant tests are needed.

In the dependent case, write \(y=Ya\). The coefficient vector~\(a\)
is the unique solution of the square linear system
\[
 Y[I]a=y[I],
\]
whose coefficient matrix \(Y[I]\) is nonsingular. For each~\(i\),
let \(Y^{(i)}\) be the matrix obtained from~\(Y\) by replacing
column~\(i\) by~\(y\). Applying Cramer's rule to this system gives
\[
 a_i=\frac{\det Y^{(i)}[I]}{\det Y[I]}.
\]
Taking degrees, we obtain
\[
 \deg a_i=\deg\det Y^{(i)}[I]-\deg\det Y[I].
\]

We store \(\deg\det Y[I]\) together with the retained family.
Computing the degrees of \(\det Y^{(i)}[I]\), for \(1\le i\le m\),
therefore gives all coefficient degrees \(\deg a_i\) and hence all
values~\(\delta_i\). If we append~\(y\) using row~\(j\), the selected
square matrix becomes \([Y\mid y][I\cup\{j\}]\), whose determinant
degree was already computed when checking span membership. If we
replace column~\(j\) by~\(y\), the selected square matrix becomes
\(Y^{(j)}[I]\), whose determinant degree was already computed for
Cramer's rule. In either case, we store the degree already computed
for the new selected square matrix.

Checking span membership requires at most \(q-m\) determinant
computations. In the dependent case, we compute the additional~\(m\)
determinants \(\det Y^{(i)}[I]\). Updating the stored degree requires
no further determinant computation, so each input pair requires at
most~\(q\) determinant computations in total.

Each matrix involved has at most~\(q\) rows and columns, and its
entries are coordinates of actual input vectors, of degree at most~\(d\) and coefficient bit length at most~\(b\).
Lemma~\ref{lem:determinant-interpolation} computes its determinant
and degree in \((q+d+b)^{O(1)}\) bit operations.
The comparisons of the integer degrees and rational costs also take
polynomial time.
\end{proof}

We are now ready to prove Theorem~\ref{thm:valuated}.
The construction is a degree-sensitive version of the exterior-algebra
method for representative families~\cite{Marx2009,Fomin2016}.

\begin{proof}[Proof of Theorem~\ref{thm:valuated}]
Apply Lemma~\ref{lem:basis} with \(q=\binom rp\) to the pairs
\((y_A,w)\), and retain the corresponding input pairs \((A,w)\).
For each extension~\(B\), preservation of the scores for~\(z_B\) and
\eqref{eq:extension-degree} give precisely
\eqref{eq:representative}. This proves the existence and size claims
of Theorem~\ref{thm:valuated}.

We now compute the vectors~\(y_A\) needed by Lemma~\ref{lem:basis}
and bound their encoding lengths. The case \(p=0\) uses the constant vector
\((1)\), so assume \(p\ge1\).

For each input set~\(A\) and each \(I\in\binom{[r]}p\),
Lemma~\ref{lem:determinant-interpolation} computes the coordinate
\(f_{I,A}(t)=\det X[I,A]\). Since the matrix has size \(p\le r\),
the lemma gives \((r+d+b)^{O(1)}\) time per coordinate,
degree at most \(pd\), and coefficient bit length
\(B=(r+d+b)^{O(1)}\).

Each vector~\(y_A\) has~\(q\) coordinates, each of degree at
most \(pd\). For each pair \((A,w)\in\cA\), compute~\(y_A\) and
pass \((y_A,w)\) to Lemma~\ref{lem:basis}, retaining the corresponding
original pair \((A,w)\) whenever the lemma retains \((y_A,w)\).
Compute the vectors~\(y_A\) one at a time, so there is no need to
store all \(\lvert\cA\rvert\) vectors simultaneously.
The lemma takes
\[
 \lvert\cA\rvert(q+pd+B+b)^{O(1)}
 =2^{O(r)}\lvert\cA\rvert(n+d+b)^{O(1)}
\]
bit operations. Constructing the vectors and reading~\(X\)
fit within the same bound, since \(q\le2^r\), \(r\le n\), and
\(\lvert\cA\rvert\ge1\). This proves the theorem.
\end{proof}

\integerrepresentativetheorem*

\begin{proof}[Proof of Theorem~\ref{thm:representative-integer}]
If \(n<r\), no compatible completed \(r\)-set exists, and the empty
family suffices. Otherwise Lemma~\ref{lem:determinant} constructs
\(X\in\mathbb Z[t]^{r\times n}\) with
\(\deg\det X_C=\Phi(C)\) for every \(r\)-set~\(C\). Its entries
have degree at most~\(W\) and coefficient bit length
\(O(r\log n)\). Apply Theorem~\ref{thm:valuated} with
\(d=W\) and bit bound \(b+O(r\log n)\). Since \(r\le n\),
its running time is \(2^{O(r)}|\cA|(n+W+b)^{O(1)}\) bit
operations. If \(W\le n^{O(1)}\), this becomes
\(2^{O(r)}|\cA|(n+b)^{O(1)}\) bit operations.
\end{proof}

\section{Continuous Steiner tree in a polynomial grid}
\label{cont:sec:integer-grid}

The continuous problem admits a pseudopolynomial fixed-parameter
algorithm when the terminal coordinates are integers of bounded magnitude.
We give an FPT-sized discretization and then use the algorithm of
Theorem~\ref{thm:euclidean} to find an optimum tree.
Our goal is to prove the following theorem.

\continuousgridtheorem*

\begin{lemma}[{Rubinstein, Thomas, and Weng~\cite{Rubinstein1992};
Brazil et al.~\cite{Brazil2024}}]
\label{cont:lem:grid-decomposition}
For a finite set \(P\subseteq\R^2\) with \(\abs P\ge2\),
there is an optimal tree with at most~\(k\) Steiner points having
the following properties.
\begin{enumerate}[label=(\roman*)]
\item Every Steiner point has degree three or four. The edges at
a degree-three point meet at angles of \(2\pi/3\); those at a degree-four
point form two segments.
\item Splitting at terminals and separating the two pairs of collinear
edges at each degree-four point gives pieces whose leaves are terminals and
whose internal vertices are degree-three Steiner points.
Each original degree-four point is the intersection
of edges from two pieces.
\end{enumerate}
\end{lemma}

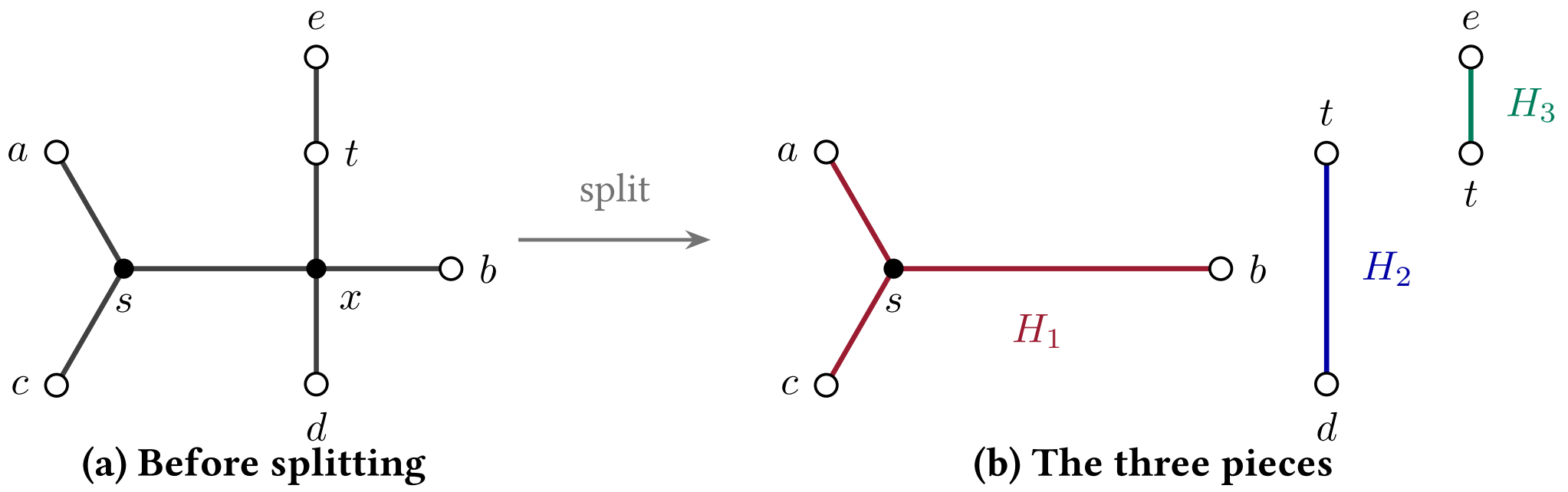
\begin{figure}[htbp]
\centering
\begin{tikzpicture}[x=.83cm,y=.83cm,font=\small,
  terminal/.style={circle,draw=black,fill=white,inner sep=1.9pt,line width=.7pt},
  junction/.style={circle,draw=black,fill=black,inner sep=1.6pt},
  piece/.style={line width=1.25pt},
  every label/.style={font=\small}]
\draw[piece,black!75] (-2,0)--(-2.7,1.2124)
  (-2,0)--(-2.7,-1.2124) (-2,0)--(1.4,0)
  (0,-1.2)--(0,2.2);
\node[terminal,label=left:$a$] at (-2.7,1.2124) {};
\node[terminal,label=left:$c$] at (-2.7,-1.2124) {};
\node[terminal,label=right:$b$] at (1.4,0) {};
\node[terminal,label=below:$d$] at (0,-1.2) {};
\node[terminal,label=right:$t$] at (0,1.2) {};
\node[terminal,label=above:$e$] at (0,2.2) {};
\node[junction,label=below:$s$] at (-2,0) {};
\node[junction,label=below right:$x$] at (0,0) {};
\node[font=\small\bfseries] at (-.65,-2.05) {(a) Before splitting};

\draw[-{Stealth[length=2.2mm]},black!55,line width=.9pt]
  (2.1,.3)--(4.1,.3) node[midway,above=3pt] {split};

\draw[piece,steinerred] (6,0)--(5.3,1.2124)
  (6,0)--(5.3,-1.2124) (6,0)--(9.4,0);
\node[terminal,label=left:$a$] at (5.3,1.2124) {};
\node[terminal,label=left:$c$] at (5.3,-1.2124) {};
\node[terminal,label=right:$b$] at (9.4,0) {};
\node[junction,label=below:$s$] at (6,0) {};
\node[text=steinerred] at (7.5,-.65) {$H_1$};

\draw[piece,blue!65!black] (10.5,-1.2)--(10.5,1.2);
\node[terminal,label=below:$d$] at (10.5,-1.2) {};
\node[terminal,label=above:$t$] at (10.5,1.2) {};
\node[text=blue!65!black,anchor=west] at (10.7,0) {$H_2$};

\draw[piece,choicegreen!80!black] (12,1.2)--(12,2.2);
\node[terminal,label=below:$t$] at (12,1.2) {};
\node[terminal,label=above:$e$] at (12,2.2) {};
\node[text=choicegreen!80!black,anchor=west] at (12.2,1.7) {$H_3$};
\node[font=\small\bfseries] at (8.7,-2.05) {(b) The three pieces};
\end{tikzpicture}
\caption{The decomposition in Lemma~\ref{cont:lem:grid-decomposition}.
Hollow circles are terminals; filled circles are Steiner points.
Splitting at the terminal~\(t\) gives a separate leaf copy in each of~\(H_2\) and~\(H_3\). Separating the two pairs of collinear edges at the
degree-four point~\(x\) makes~\(x\) an interior point of an edge in
each of~\(H_1\) and~\(H_2\), rather than a vertex. Only the degree-three
point~\(s\) remains as an internal vertex. The pieces are translated
for clarity.}
\label{fig:continuous-decomposition}
\end{figure}

A piece with~\(r\) internal vertices has \(r+2\) leaves, so
every piece has at most \(k+2\) leaves.
Figure~\ref{fig:continuous-decomposition} illustrates the decomposition.

We identify~\(\R^2\) with~\(\mathbb C\) and set
\(\zeta=e^{i\pi/3}=(1+i\sqrt3)/2\).
Notice that~\(\zeta\) is a sixth root of unity, i.e.,
\(\zeta^6=1\).
The following form of Melzak's
equilateral construction~\cite{Melzak1961} records both the supporting
line of an edge and the algebraic form of its auxiliary endpoints.

A Steiner tree is \emph{pure} if its terminals are exactly its
leaves and every other vertex has degree three with incident angles
\(2\pi/3\).\footnote{Such a tree is also called a \emph{full tree} or
a \emph{full Steiner tree}. We prefer the terminology \emph{pure}
because it emphasizes that every internal vertex is a Steiner vertex.}

\begin{lemma}[Auxiliary endpoints of an edge]
\label{cont:lem:grid-melzak}
Let~\(H\) be a pure Steiner tree whose leaves have positions
\(p_1,\ldots,p_t\in\mathbb C\) and whose edges have positive length.
For every edge~\(e\) of~\(H\), let \(I,J\) be the partition
of its leaf indices obtained by deleting~\(e\). There are exponents
\(a_1,\ldots,a_t\in\{0,\ldots,5\}\) such that the distinct points
\[
 q_I=\sum_{j\in I}\zeta^{a_j}p_j,
 \qquad
 q_J=\sum_{j\in J}\zeta^{a_j}p_j
\]
lie on the supporting line of~\(e\).
\end{lemma}

\begin{proof}
Consider an internal vertex~\(s\) with two leaf neighbors \(u,v\)
and third neighbor~\(y\).
The key rotation step of Melzak's algorithm can be described
in complex coordinates as follows.
Order the leaves so that, for some unit complex
number~\(d\) and positive reals \(a,b\),
\[
 u=s+ad,\qquad
 v=s+b\zeta^2d,\qquad
 y-s\in\R_{>0}\zeta^4d.
\]
Using \(\zeta+\zeta^{-1}=1\), define
\[
 q=\zeta u+\zeta^{-1}v
   =s+(a+b)\zeta d.
\]
Thus \(q,s,y\) are collinear, with~\(s\) strictly between~\(q\) and~\(y\). Replace the three edges \(su,sv,sy\) by \(qy\), and replace
\(u,v,s\) by the new leaf~\(q\). The new edge has positive length,
the direction of the edge at~\(y\) is unchanged, and the angles at all
remaining internal vertices stay equal to \(2\pi/3\). Reversing the
order of the leaves gives the other equilateral orientation.
Figure~\ref{fig:melzak-rotation} illustrates this step.

\begin{figure}[htbp]
\centering
\begin{tikzpicture}[x=.96cm,y=.96cm,font=\small,
  point/.style={circle,draw=black,fill=white,inner sep=1.8pt,line width=.7pt},
  junction/.style={circle,fill=black,inner sep=1.6pt},
  vector/.style={-{Stealth[length=2mm]},line width=1.05pt},
  every label/.style={font=\small}]
\coordinate (s) at (0,0);
\coordinate (u) at (2,0);
\coordinate (v) at (-.8,1.385641);
\coordinate (y) at (-1,-1.732051);
\coordinate (q) at (1.8,3.117691);
\draw[black!40,densely dotted] (u)--(v)--(q)--cycle;
\draw[vector,blue!65!black] (s)--(u)
  node[midway,below=3pt] {$ad$};
\draw[vector,blue!65!black] (s)--(v)
  node[midway,left=3pt] {$b\zeta^2d$};
\draw[vector,blue!65!black] (s)--(y)
  node[midway,right=3pt] {$c\zeta^4d$};
\draw[vector,steinerred,dashed] (s)--(q)
  node[midway,right=3pt] {$(a+b)\zeta d$};
\node[junction,label=below right:$s$] at (s) {};
\node[point,label=right:$u$] at (u) {};
\node[point,label=left:$v$] at (v) {};
\node[point,label=below:$y$] at (y) {};
\node[point,label=above:$q$] at (q) {};
\node[font=\small\bfseries] at (.65,-2.45) {(a) The rotation step};

\draw[-{Stealth[length=2.2mm]},black!55,line width=.9pt]
  (3.7,.65)--(5.1,.65);

\begin{scope}[xshift=7.1cm]
\draw[black!30,dashed,line width=.7pt] (0,0)--(2,0)
  (0,0)--(-.8,1.385641);
\draw[steinerred,line width=1.4pt] (-1,-1.732051)--(1.8,3.117691);
\draw[vector,steinerred] (0,0)--(1.8,3.117691)
  node[midway,right=3pt] {$(a+b)\zeta d$};
\draw[vector,steinerred] (0,0)--(-1,-1.732051)
  node[midway,right=3pt] {$c\zeta^4d$};
\node[circle,draw=black!50,fill=white,inner sep=1.5pt,
  label=left:$s$] at (0,0) {};
\node[point,label=below:$y$] at (-1,-1.732051) {};
\node[point,label=above:{$q=\zeta u+\zeta^{-1}v$}] at (1.8,3.117691) {};
\node[text=black!55,anchor=west] at (2.08,0) {$u$};
\node[text=black!55,anchor=east] at (-.88,1.385641) {$v$};
\node[font=\small\bfseries] at (.65,-2.45) {(b) The replacement segment};
\end{scope}
\end{tikzpicture}
\caption{Melzak's rotation step in complex coordinates. Here~\(d\) is a unit complex number, \(a,b,c>0\), and
\(y=s+c\zeta^4d\). The dotted triangle \(uvq\) is equilateral.
The auxiliary point satisfies \(q=s+(a+b)\zeta d\), so \(q,s,y\)
are collinear, with~\(s\) between~\(q\) and~\(y\).
Replacing \(su,sv,sy\) by \(qy\) removes \(u,v,s\) and makes~\(q\) a new leaf; the former position of~\(s\) is marked only for reference.}
\label{fig:melzak-rotation}
\end{figure}
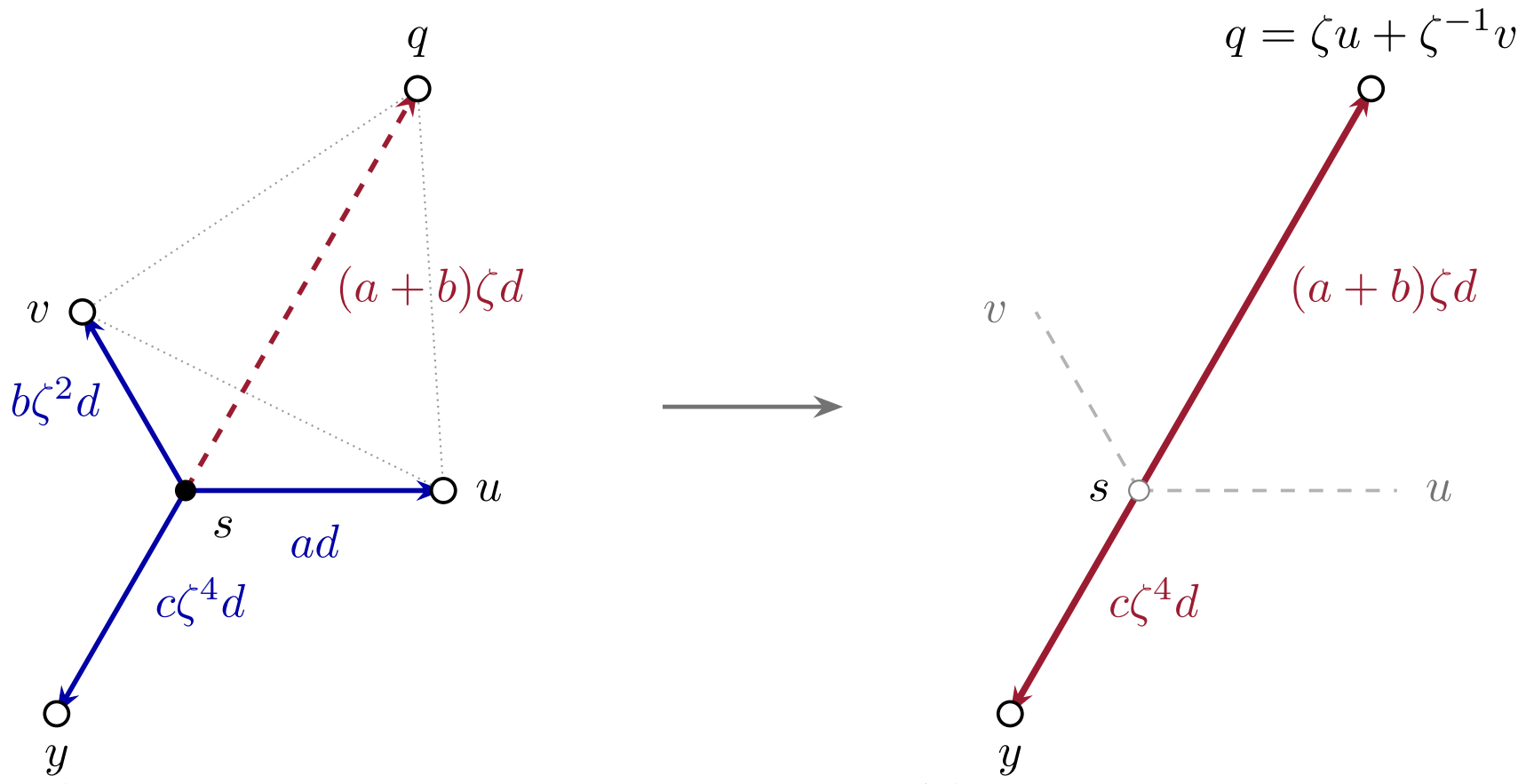

Root each component of \(H-e\) at the endpoint of~\(e\) it
contains, and apply this reduction from the leaves towards the root in
both components. Each rooted component is a full binary tree, so the
required pair of leaf neighbors always exists until that component has
been reduced to one auxiliary leaf.
When a reduction reaches an endpoint of the surviving edge, it extends
that edge along its existing supporting line. The final segment
therefore lies on the supporting line of the original~\(e\), contains~\(e\), and has positive length. Its endpoints \(q_I,q_J\) are distinct.

Initially, each leaf expression consists of its own terminal
with coefficient one. Each reduction multiplies the two child
expressions by~\(\zeta\) and~\(\zeta^{-1}\), respectively, and adds
them. The two expressions use disjoint sets of original leaf indices.
Consequently, every original leaf on a given side occurs exactly once
in its final expression, with a coefficient that is a power of~\(\zeta\). Since \(\zeta^6=1\), the exponents can be reduced modulo
six. This proves the asserted formulas.
\end{proof}

In our algorithm and in the following lemmas, each element of
\(\Q(\sqrt3)\) is represented symbolically in the form
\(a+b\sqrt3\), where \(a,b\in\Q\) are stored as integer
numerators and positive integer denominators in binary. Arithmetic and
comparisons are performed exactly, with their costs measured in terms
of the bit lengths of these representations.

\begin{lemma}[A universal finite candidate set]
\label{cont:lem:grid-candidates}
Given integers \(k\ge1\) and \(L\ge1\), one can construct a set
\(\mathcal Q_{k,L}\subseteq\Q(\sqrt3)^2\) of size
\(O((kL)^{16})\) in \((k+L)^{O(1)}\) bit operations such that every
terminal set \(P\subseteq[L]^2\) has a minimum-length continuous
Euclidean \(k\)-Steiner tree whose Steiner points all belong to~\(\mathcal Q_{k,L}\).
\end{lemma}

\begin{proof}
If \(\abs P\le1\), the empty Steiner set is optimal, so the
assertion holds. Otherwise choose an optimum and its decomposition
from Lemma~\ref{cont:lem:grid-decomposition}. Each piece has at most
\(k+2\) leaves.

Put \(B=2(k+2)L\), and enumerate
\begin{equation}\label{cont:eq:grid-auxiliary-set}
 U_{k,L}=\left\{
 \frac{a+b\sqrt3}{2}+i\frac{c+d\sqrt3}{2}:
 a,b,c,d\in\Z,\quad
 \max\{\abs a,\abs b,\abs c,\abs d\}\le B
 \right\}.
\end{equation}
For an integer point \(p=x+iy\) with
\(\abs x,\abs y\le L\), each of the six
rotations \(\zeta^a p\) has the form in
\eqref{cont:eq:grid-auxiliary-set} with all four integer coefficients
bounded in absolute value by \(2L\). For example,
\[
 \zeta p=\frac{x-y\sqrt3}{2}
          +i\frac{y+x\sqrt3}{2},
 \qquad
 \zeta^2p=\frac{-x-y\sqrt3}{2}
          +i\frac{-y+x\sqrt3}{2};
\]
the remaining rotations follow from \(\zeta^3=-1\).
Thus every sum of at most \(k+2\) such rotated terminals belongs to~\(U_{k,L}\).

Let~\(\mathcal L_{k,L}\) be the set of lines through distinct
pairs of points of~\(U_{k,L}\), and let~\(\mathcal Q_{k,L}\) consist
of the intersections of all pairs of nonparallel lines in~\(\mathcal L_{k,L}\). We show that this construction contains all
Steiner points of the chosen optimum. By
Lemma~\ref{cont:lem:grid-melzak}, every edge of
every piece therefore has its supporting line in~\(\mathcal L_{k,L}\),
since both auxiliary endpoints belong to~\(U_{k,L}\).
Each degree-three Steiner point is the intersection of two nonparallel
edge lines of its piece, and each original degree-four Steiner point
is the intersection of its two supporting lines through its pairs of
collinear edges. Hence all Steiner points of this optimum lie in~\(\mathcal Q_{k,L}\).

It remains to bound the size and construction time.
There are \((2B+1)^4=O((kL)^4)\) points in~\(U_{k,L}\), so
\[
 \abs{\mathcal L_{k,L}}\le\binom{\abs{U_{k,L}}}{2},
 \qquad
 \abs{\mathcal Q_{k,L}}\le
 \binom{\abs{\mathcal L_{k,L}}}{2}
 =O((kL)^{16}).
\]

Line coefficients and intersection coordinates belong to
\(\Q(\sqrt3)\). Their rational coefficients have bit length
\(O(\log(kL+1))\), since each is obtained by a constant number of
field operations on coordinates from~\(U_{k,L}\). Using the symbolic
representation above, arithmetic and comparisons take polynomial time
in these bit lengths. Enumerating pairs and removing duplicates
therefore takes \((k+L)^{O(1)}\) bit operations.
\end{proof}

We are now ready to conclude the proof of
Theorem~\ref{cont:thm:integer-grid}.

\begin{proof}[Proof of Theorem~\ref{cont:thm:integer-grid}]
Handle \(\abs P\le1\) directly and \(k=0\) by computing a
terminal MST. Otherwise construct~\(\mathcal Q_{k,L}\) as in
Lemma~\ref{cont:lem:grid-candidates}, and set
\(Q=\mathcal Q_{k,L}\setminus P\). Every solution restricted to~\(Q\)
is a feasible continuous solution. Conversely, the lemma supplies a
continuous optimum whose Steiner points belong to~\(Q\). Therefore
\[
 \min_{S\subseteq Q,\ \abs S\le k}
       w\bigl(\MST(P\cup S)\bigr)
 =\opt(P,k).
\]
Apply Theorem~\ref{thm:euclidean} in dimension two to \((P,Q,k)\).
Its running time, together with the candidate construction, is
\[
 2^{O(k\log k)}
 \bigl(n+(kL)^{16}\bigr)^{O(1)}
 =2^{O(k\log k)}(n+L)^{O(1)}.
\]
The polynomial powers of~\(k\) are absorbed into the parameter
factor, giving the claimed running time.
The Turing-machine implementation is established in
Corollary~\ref{cont:cor:integer-grid-bits} below.
The discrete solution and its MST are also an optimal solution to
the continuous instance.
\end{proof}

\begin{corollary}[Turing-machine implementation]
\label{cont:cor:integer-grid-bits}
Let~\(P\) be a set of~\(n\) points from an \(L\times L\) integer
grid. Given an integer \(k\ge1\), a minimum-length continuous
Euclidean \(k\)-Steiner tree for~\(P\) can be found deterministically
on a Turing machine in time
\(2^{O(k\log k)}(n+L)^{O(1)}\).
\end{corollary}

\begin{proof}
We implement the algorithm of Theorem~\ref{cont:thm:integer-grid}
using finite binary encodings and exact comparisons. The cases
\(\abs P\le1\) are immediate. Otherwise,
Lemma~\ref{cont:lem:grid-candidates} constructs
\(O((kL)^{16})\) candidates in \((k+L)^{O(1)}\) bit operations.
Each candidate coordinate belongs to \(\Q(\sqrt3)\), with rational
coefficients of \(O(\log(k+L))\) bits. Squared distances between
terminals and candidates belong to the same field and have
coefficients of this bit length. Comparing individual distances is
equivalent to comparing their squares, which takes polynomial
time by the exact field representation described above. Thus the
terminal MST, merge tree, and bottleneck lengths can be constructed
using bit operations. Unlike the fixed-point inputs in
Corollary~\ref{cor:euclidean-bit-complexity}, the candidate coordinates
need not be rational; we therefore justify the required length
comparisons over \(\Q(\sqrt3)\).

Consider a comparison
\[
 z=\sum_{j=1}^t\sigma_j\sqrt{d_j},
 \qquad \sigma_j\in\{-1,1\},\quad
 d_j\in\Q(\sqrt3),\quad d_j\ge0,
\]
where the rational coefficients representing the~\(d_j\) have total
binary encoding length~\(B\). Our goal is to prove that
\[
 z\ne0\quad\Longrightarrow\quad \abs z\ge2^{-2^{O(t)}B}.
\]
This lower bound will let us determine the sign of~\(z\), including
whether it is zero, by approximating its terms to sufficient precision.
Let~\(D\) be a positive common integer
multiple of the denominators of all these rational coefficients,
for example their product. Then~\(D\) has~\(O(B)\) bits and
\(D^2d_j\in\Z[\sqrt3]\). The monic polynomial
\[
 F(x)=\prod_{\lambda\in\{-1,1\}^t}
       \left(x-\sum_{j=1}^t\lambda_jD\sqrt{d_j}\right)
\]
has degree \(2^t\) and vanishes at \(Dz\). To see why its coefficients
belong to \(\Z[\sqrt3]\), fix~\(j\) and all signs except~\(\lambda_j\), and put \(A=\sum_{\ell\ne j}\lambda_\ell D\sqrt{d_\ell}\).
The two choices \(\lambda_j=+1\) and \(\lambda_j=-1\) give the paired
factors
\[
 (x-A-D\sqrt{d_j})(x-A+D\sqrt{d_j})
   =(x-A)^2-D^2d_j.
\]
Since this sign symmetry holds for every~\(j\), the full product,
viewed as a polynomial in the formal variables \(D\sqrt{d_j}\), is
even in each of them. Its coefficients therefore involve only the
squares \(D^2d_j\in\Z[\sqrt3]\), and hence belong to
\(\Z[\sqrt3]\). Expanding the product also bounds the bit lengths
of the integer coefficients in these representations by
\(2^{O(t)}B\).

Remove the largest power of~\(x\) dividing~\(F\), and write
the remaining polynomial as \(G(x)=\sum_{j=0}^{\deg G} c_jx^j\), with
\(c_0\ne0\). For integers \(a,b\), write \(c_0=a+b\sqrt3\).
After omitting zero terms, this is the signed sum
\[
 c_0=\operatorname{sgn}(a)\sqrt{a^2}
       +\operatorname{sgn}(b)\sqrt{3b^2}.
\]
Apply Theorem~\ref{thm:square-root-separation} in
Subsection~\ref{sec:length-comparisons} to these at most two integer
square roots. It gives \(\abs{c_0}\ge2^{-2^{O(t)}B}\).
If \(z\ne0\), then \(G(Dz)=0\). When \(\abs{Dz}<1\),
\[
 \abs{c_0}
   =\left|\sum_{j=1}^{\deg G} c_j(Dz)^j\right|
   \le\abs{Dz}\sum_{j=1}^{\deg G}\abs{c_j}.
\]
The coefficient-size bound and the bit length of~\(D\) imply
\(\abs z\ge2^{-2^{O(t)}B}\). The same lower bound holds when
\(\abs{Dz}\ge1\).

We now determine the sign of~\(z\) by approximating its terms,
using Corollary~\ref{cor:length-comparison-bits} and the separation
bound above. As in that corollary, we make the total approximation
error less than one quarter of the lower bound for a nonzero
\(\abs z\). This lets us distinguish zero from a nonzero value and
determine its sign. It requires \(2^{O(t)}B\) bits of precision for
each \(\sqrt{d_j}\).

Let \(p=2^{O(t)}B\) be the number of precision bits required
above. To approximate \(\sqrt{d_j}\) with absolute error at most
\(2^{-p}\), write \(d_j=a_j+b_j\sqrt3\), with rational
\(a_j,b_j\), and compute a rational approximation to~\(d_j\) with
absolute error at most \(2^{-2p-2}\). We obtain it by approximating
\(\sqrt3\) to sufficiently many binary places and evaluating this
expression. Replace a negative approximation by zero, which cannot
increase its error because \(d_j\ge0\), and denote the resulting
nonnegative approximation by~\(\widehat d_j\). Then
\[
 \abs{\sqrt{d_j}-\sqrt{\widehat d_j}}
   \le\sqrt{\abs{d_j-\widehat d_j}}
 \le2^{-p-1}.
\]
Finally, compute \(\sqrt{\widehat d_j}\) with absolute error at most
\(2^{-p-1}\); the total error relative to \(\sqrt{d_j}\) is then
at most \(2^{-p}\). Approximating \(\sqrt3\) to \(2p+O(B)\)
binary places suffices; the~\(O(B)\) additional places account for
both the sizes of the rational coefficients and rounding. All these
calculations use rational arithmetic and
square-root approximations, as in the proof of
Corollary~\ref{cor:length-comparison-bits}. Their operands have
\(2^{O(t)}B\) bits, so they take \(2^{O(t)}B^{O(1)}\) bit operations.

We implement the recurrence \eqref{eq:dptransition} from
Section~\ref{sec:algorithm}, computing representative families using
the construction in the proof of
Theorem~\ref{thm:phi-tree-separation} in
Section~\ref{sec:phi-tree-separation}.
Lemma~\ref{lem:degree} gives \(b=O(k)\), and the templates have
\(r=O(k)\) terminal roles. The same argument as in the proof of
Corollary~\ref{cor:euclidean-bit-complexity} reduces every required
length comparison to determining the sign of a signed sum of
\(t=O(k)\) square roots. Here the squared distances lie in
\(\Q(\sqrt3)\), with total coefficient encoding length
\(O(k\log(k+L))\). The comparison procedure above implements
it exactly in \(2^{O(k)}(\log L)^{O(1)}\) bit operations,
after absorbing polynomial factors in~\(k\) into the exponential
factor.

The algorithm makes
\(2^{O(k\log k)}(n+L)^{O(1)}\) operations. The input coordinates
have total binary encoding length \(O(n\log L)\), which is
polynomial in \(n+L\). Combining the comparison overhead with the
candidate construction therefore gives
\(2^{O(k\log k)}(n+L)^{O(1)}\) bit operations. All other
arithmetic, table manipulations, and reconstruction operate on finite
binary encodings; their polynomial simulation overhead on a Turing
machine is absorbed into the same bound.
\end{proof}

\AddToHook{env/claim/before}[lower-bound-I]{\Needspace{7\baselineskip}}

\section{Hardness of continuous planar Euclidean \texorpdfstring{$k$}{k}-Steiner Tree}
\label{lowerI:sec:overview}

We prove the continuous planar hardness result for the problem defined
in Section~\ref{sec:introduction}. Recall that, given a finite terminal set $P\subseteq\Q^2$, a nonnegative
integer~$k$, and a nonnegative rational length bound~$\ell$, the decision
version of continuous planar Euclidean $k$-Steiner Tree asks whether
there exists a set $S\subseteq\R^2\setminus P$ with $|S|\le k$ such that
$w(\MST(P\cup S))\le\ell$. The Steiner points in~$S$ may be placed
anywhere in the plane.
We write $n=|P|$ and $\opt(P,k)$ for the minimum total length with at
most~$k$ Steiner points; thus the decision question is whether
$\opt(P,k)\le\ell$.

\continuoushardnesstheorem*

\paragraph{The $r$-Sum problem.}
We use the following multiple-set formulation of the $r$-Sum problem, which is W[1]-hard parameterized by~$r$~\cite[Lemma~1]{Dementiev2022}; see also
\cite{Abboud2014}.\footnote{In the notation of \cite{Dementiev2022}, an arbitrary target can be made zero by subtracting it from every entry of one input set. Instances with fewer than three sets can be decided in polynomial time.}

\begin{problemstatement}{$r$-Sum}
\begin{description}[leftmargin=5.5em,labelwidth=5em,labelsep=0.5em,nosep]
\item[Input:] Nonempty finite sets $A_1,\ldots,A_r$ of integers,
where $r\ge3$.
\item[Parameter:] The number~$r$ of sets.
\item[Task:] Decide whether there are $a_i\in A_i$ for $1\le i\le r$
such that $\sum_{i=1}^r a_i=0$.
\end{description}
\end{problemstatement}

We reduce from $r$-Sum, setting $k=r-2$. We first construct a fixed
reference tree with~$k$ Steiner vertices and $k+2$ terminal leaves.
Near each leaf, we place a small collinear set of terminals encoding
one input set. We show that an optimum consists of the fixed chains
through these terminals and a tree joining one attachment from each
chain. Choosing an attachment is therefore choosing an input~integer.

A \emph{Steiner minimal tree} is a shortest tree spanning its terminals
with no bound on the number of Steiner points. We use \emph{pure}
for the degree structure of a Steiner minimal tree: all terminals are leaves and all Steiner
vertices have degree three. A pure tree with~$k$ Steiner vertices has $k+2$ terminals. In a planar Steiner minimal tree, the three
edges at each Steiner vertex meet at $2\pi/3$~\cite{Gilbert1968}.

In order to proceed, we will need the following result
from Edelsbrunner and Strelkova~\cite{Edelsbrunner2019}.

\begin{lemma}[Edelsbrunner and Strelkova~{\cite[Lemma~3]{Edelsbrunner2019}}]
\label{lowerI:lem:admissible-extension}
Let $B\subseteq\R^2$ be a finite terminal set, let~$T$ be its unique
Steiner minimal tree, and let $b\in B$ be a leaf of~$T$. Choose unit
vectors $u,v$ so that the rays from~$b$ in directions~$u$, $v$, and
toward its neighbor in~$T$ make pairwise angles of $2\pi/3$.
There exists $\lambda_0>0$ such that, for every $0<\lambda\le\lambda_0$,
the tree
\[
 T_\lambda=T\cup[b,b+\lambda u]\cup[b,b+\lambda v]
\]
is the unique Steiner minimal tree of
\[
 B_\lambda=(B\setminus\{b\})\cup\{b+\lambda u,b+\lambda v\}.
\]
\end{lemma}

The next lemma supplies the reference tree. Its global minimality
and uniqueness will force the structure of optimal solutions when
we replace its leaves by small terminal clusters. Here uniqueness
means uniqueness of the geometric tree, viewed as the union of its
segments.

\begin{lemma}\label{lowerI:lem:reference}
For every $k\ge1$, there is a set~$B$ of $k+2$ terminals whose unique
Steiner minimal tree~$T$ is pure and has~$k$ Steiner vertices and
positive edge lengths.
\end{lemma}

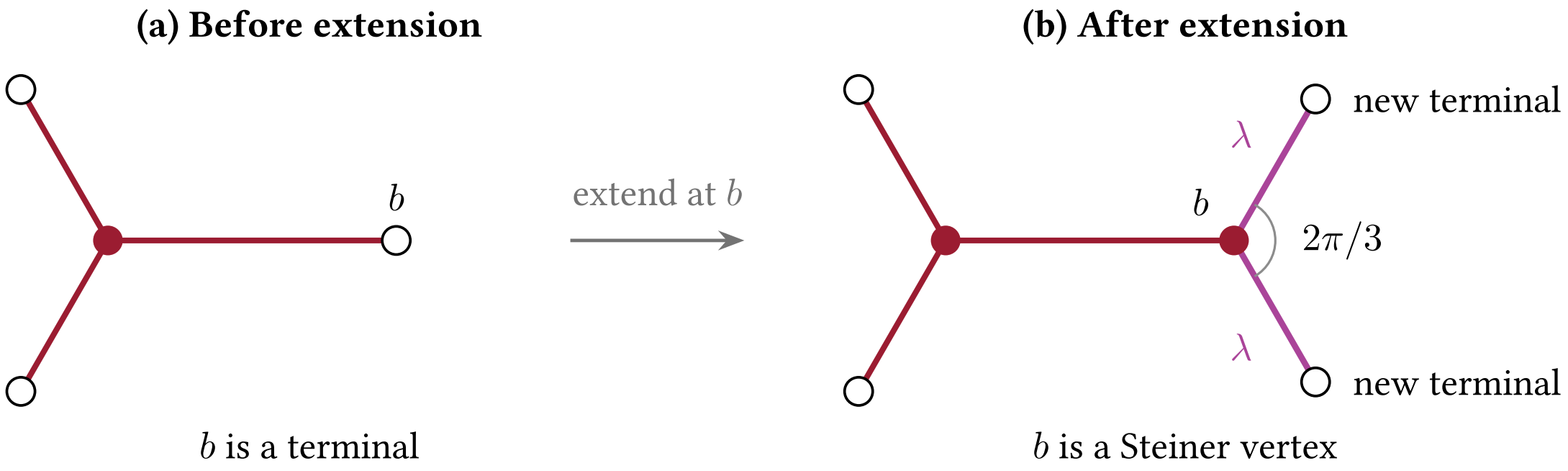
\begin{figure}[H]
\centering
\begin{tikzpicture}[x=1cm,y=1cm,font=\small]
 \path[use as bounding box] (0,-2.12) rectangle (15.2,2.12);
 \node[font=\small\bfseries] at (3.15,1.96) {(a) Before extension};
 \node[font=\small\bfseries] at (11.2,1.96) {(b) After extension};
 \foreach \x in {1.3,9.0} {
  \begin{scope}[shift={(\x,0)}]
   \coordinate (s) at (0,0);
   \coordinate (b) at (2.65,0);
   \draw[core,line width=1.5pt]
    (-.8,1.38564)--(s)--(-.8,-1.38564) (s)--(b);
   \node[steiner,inner sep=2.6pt] at (s) {};
   \node[continuous-terminal,inner sep=2.6pt,line width=.7pt]
    at (-.8,1.38564) {};
   \node[continuous-terminal,inner sep=2.6pt,line width=.7pt]
    at (-.8,-1.38564) {};
  \end{scope}
 }
 \node[continuous-terminal,inner sep=2.6pt,line width=.7pt,
       label=above:\(b\)] at (3.95,0) {};
 \draw[-{Stealth[length=2.4mm]},black!55,line width=.9pt]
  (5.55,0)--(7.15,0)
  node[midway,above=5pt,align=center] {extend at~\(b\)};
 \begin{scope}[shift={(9.0,0)}]
  \coordinate (b) at (2.65,0);
  \draw[shiftpurple,line width=1.6pt]
   (b)--(3.4,1.29904) node[midway,above left=2pt] {\(\lambda\)};
  \draw[shiftpurple,line width=1.6pt]
   (b)--(3.4,-1.29904) node[midway,below left=2pt] {\(\lambda\)};
  \draw[black!45,line width=.6pt]
   (3.03,0) arc[start angle=0,end angle=60,radius=.38]
   (3.03,0) arc[start angle=0,end angle=-60,radius=.38];
  \node[font=\small,anchor=west] at (3.14,0) {\(2\pi/3\)};
  \node[steiner,inner sep=2.6pt,label=above left:\(b\)] at (b) {};
  \node[continuous-terminal,inner sep=2.6pt,line width=.7pt]
   at (3.4,1.29904) {};
  \node[continuous-terminal,inner sep=2.6pt,line width=.7pt]
   at (3.4,-1.29904) {};
  \node[anchor=west] at (3.61,1.29904) {new terminal};
  \node[anchor=west] at (3.61,-1.29904) {new terminal};
 \end{scope}
 \node[align=center] at (3.15,-1.88)
  {\(b\) is a terminal};
 \node[align=center] at (11.2,-1.88)
  {\(b\) is a Steiner vertex};
\end{tikzpicture}
\caption{Extending the unique Steiner minimal tree at a leaf~$b$.
(a) The original tree, with~$b$ as a terminal.
(b) Two new terminal edges of length~$\lambda$ (purple) make~$b$
a Steiner vertex; the three incident angles are $2\pi/3$.
All original edges (red) are retained. A sufficiently small~$\lambda$ preserves uniqueness and adds one Steiner vertex and
one terminal. The new edges are enlarged for visibility.}
\label{lowerI:fig:extension}
\end{figure}

\begin{proof}
We start with the horizontal unit segment joining $(0,0)$ and $(1,0)$,
which is the unique Steiner minimal tree of its endpoints.
At each step, we apply Lemma~\ref{lowerI:lem:admissible-extension}
to the current tree and any terminal leaf~$b$. We choose $u,v$ as in
its statement and take
$0<\lambda\le\lambda_0$ small enough that the two added segments
meet the current tree only at~$b$. Such a choice is possible because
the tree has finitely many edges, and the new directions differ
from the direction of its edge at~$b$. The lemma then
preserves global minimality and uniqueness for the new terminal set.
The bound~$\lambda_0$ is chosen anew for the current tree at each step.
Figure~\ref{lowerI:fig:extension} illustrates how this operation
turns the chosen terminal into a Steiner vertex.

Observe that the old leaf~$b$ now has degree three, the two new
terminals have degree one, and all other degrees are unchanged. Thus each step
preserves the fact that the tree is pure and adds one Steiner vertex and one terminal in total.
All old edges are retained, and the two new edges have length
$\lambda>0$. After~$k$ steps, the tree therefore has~$k$ Steiner
vertices and $k+2$ terminals, as required.
\end{proof}

\paragraph{Construction.}
Let $(A_1,\ldots,A_r)$ be an $r$-Sum instance, and set $k=r-2$.
We fix the tree~$T$ of Lemma~\ref{lowerI:lem:reference}, write
$B=\{b_1,\ldots,b_{k+2}\}$ for its terminal set, and let~$S^*$
be its Steiner vertex set. We call the terminals~$b_i$ \emph{anchors}
and write $\ell=w(T)$. For each~$i$, let~$u_i$ be the unit vector
along the edge incident to~$b_i$, directed towards~$b_i$.
For $v=(v_1,v_2)$, we write $v^\perp=(-v_2,v_1)$.

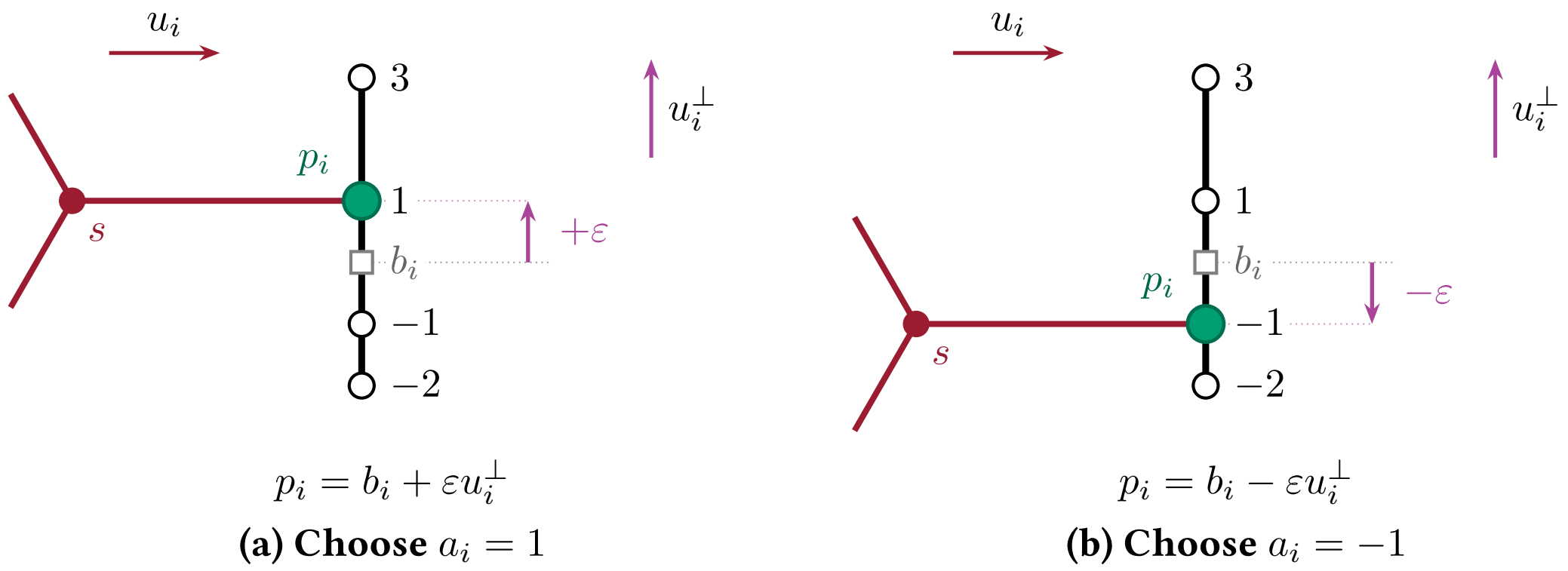
\begin{figure}[tb]
\centering
\begin{tikzpicture}[x=1.08cm,y=1.08cm,font=\small]
 \path[use as bounding box] (0,-2.60) rectangle (13.4,2.05);
 \node[font=\small\bfseries] at (3.25,-2.30) {(a) Choose \(a_i=1\)};
 \node[font=\small\bfseries] at (10.1,-2.30) {(b) Choose \(a_i=-1\)};
 \foreach \x/\a/\sign in {.9/1/{+\varepsilon},7.75/-1/{-\varepsilon}} {
  \begin{scope}[shift={(\x,0)}]
   \draw[chain,line width=1.7pt] (2.10,-1)--(2.10,1.50);
   \draw[black!35,densely dotted] (2.10,0)--(3.65,0);
   \draw[shiftpurple!55,densely dotted]
    (2.10,{.5*\a})--(3.45,{.5*\a});
   \draw[core] (-.25,{.5*\a})--(2.10,{.5*\a});
   \draw[core] (-.75,{.5*\a+.866})--(-.25,{.5*\a})
      --(-.75,{.5*\a-.866});
   \node[steiner,inner sep=2.2pt] at (-.25,{.5*\a}) {};
   \node[treeblue,below right] at (-.25,{.5*\a-.06}) {\(s\)};
   \foreach \v in {-2,-1,1,3} {
    \node[continuous-terminal,inner sep=2.2pt] at (2.10,{.5*\v}) {};
    \node[anchor=west,fill=white,inner sep=1pt] at (2.29,{.5*\v}) {\(\v\)};
   }
   \node[anchorpoint,inner sep=2.7pt,line width=.8pt] at (2.10,0) {};
   \node[black!60,anchor=west,fill=white,inner sep=1pt] at (2.29,0) {\(b_i\)};
   \node[selected,inner sep=3.2pt,line width=.9pt] at (2.10,{.5*\a}) {};
   \node[choicegreen!65!black,above left] at (1.98,{.5*\a+.08}) {\(p_i\)};
   \draw[displacement,line width=1pt] (3.45,0)--(3.45,{.5*\a});
   \node[shiftpurple,anchor=west] at (3.58,{.25*\a}) {\(\sign\)};
   \draw[dir] (.05,1.70)--(.95,1.70)
    node[midway,above] {\(u_i\)};
   \draw[displacement] (4.45,.85)--(4.45,1.65)
    node[midway,right] {\(u_i^\perp\)};
  \end{scope}
 }
 \node[align=center] at (3.25,-1.78)
  {\(p_i=b_i+\varepsilon u_i^\perp\)};
 \node[align=center] at (10.1,-1.78)
  {\(p_i=b_i-\varepsilon u_i^\perp\)};
\end{tikzpicture}
\caption{Encoding a element of an input set by an attachment point, for
$A_i=\{-2,-1,1,3\}$. The black chain is identical in both panels;
the green attachment selects $a_i=1$ in (a) and $a_i=-1$ in (b).
Its displacement from the gray anchor~$b_i$ is
$\varepsilon a_i u_i^\perp$, shown by the purple arrow.
Changing the choice leaves the chain length unchanged.
The red edges illustrate the local attachment; their simultaneous
realization across all clusters requires the zero-sum condition.}
\label{lowerI:fig:choice}
\end{figure}

We choose a positive rational~$\rho$, depending only on~$k$, small
enough for the structural and geometric lemmas below. We also require
$\rho\le1$ and $\rho<\|b_i-b_j\|/4$ for distinct anchors.
Lemma~\ref{lowerI:lem:encoding} explains how to compute such a choice.
We set
\[
 m=\max\{|a|:a\in A_i,\ 1\le i\le k+2\},\qquad
 \varepsilon=\frac{\rho}{1+m},\qquad
 P_i=\{b_i+\varepsilon a u_i^\perp:a\in A_i\},
\]
and $P=\bigcup_{i=1}^{k+2}P_i$. Thus~$P_i$ is a collinear
\emph{cluster} near~$b_i$, with one terminal for each element of~$A_i$. Its points lie within distance $\varepsilon m<\rho$ of~$b_i$, perpendicular to direction of $u_i$. The clusters are disjoint,
and distinct integers give distinct terminals, so
$n=|P|=\sum_i|A_i|$. The anchors need not themselves belong to~$P$. The \emph{chain} of a finite collinear set joins consecutive points
along its line. A singleton has an empty chain. Our cluster chains
have total length
\[
 c:=\varepsilon\sum_{i=1}^{k+2}(\max A_i-\min A_i).
\]
We encode the choice $a_i\in A_i$ by the terminal
$p_i=b_i+\varepsilon a_i u_i^\perp$ where the tree outside~$P_i$
attaches to its chain. Figure~\ref{lowerI:fig:choice} compares two
choices: the chain and its length stay fixed, while the attachment
changes. The algebraic-coordinate instance has terminal set~$P$,
Steiner budget~$k$, and length bound~$\ell+c$.

Figure~\ref{lowerI:fig:overview} gives a schematic overview with six
clusters and $k=4$. The selected integers sum to zero. The next two
subsections show why an optimum has the illustrated attachment
structure and why its length reaches $\ell+c$ exactly for a zero-sum
choice.

\paragraph{The structure of an optimal tree.}
We must rule out a
shorter tree that uses its Steiner points in an unintended way.
The next lemma applies to arbitrary collinear clusters near the
anchors, independently of the integers they encode.

A tree $T'$ in the plane whose leaves are exactly
$p_1,\ldots,p_{k+2}$ is a \emph{labeled realization} of $T$ if there
is a one-to-one correspondence between the vertices of $T$ and $T'$
with the following properties. Two vertices of $T$ are joined by an
edge if and only if their corresponding vertices in $T'$ are joined
by an edge. For every $i$, the  leaf $b_i$ of $T$ corresponds
to the leaf $p_i$ of $T'$. At corresponding vertices, corresponding
incident edges occur in the same counterclockwise cyclic order.
Vertex positions, edge lengths, and angles may change.

\Needspace{6\baselineskip}
\begin{lemma}[Structure of an optimum]\label{lowerI:lem:clusters}
There exists $\rho>0$, depending only on~$T$, such that the following
holds. There is an optimal tree for~$P$ with at most~$k$ Steiner points that consists of the chains of the~$P_i$ and a
labeled realization of~$T$ meeting each chain in exactly one terminal.
\end{lemma}

\begin{proof}
We locate the Steiner points, force the cluster chains, and then
identify the edges remaining after the chains are contracted.
An optimum exists by continuity of the MST length on tuples of at
most~$k$ additional points in the compact convex hull of~$P$.

Note that every MST on $B\cup S^*$ has length at most~$\ell$, and cannot be
shorter because~$T$ is a Steiner minimal tree spanning~$B$.
Geometric uniqueness therefore forces its union of segments to be~$T$. The vertices of~$T$ are its leaves and degree-three branch
points, with no degree-two subdivisions, so this also fixes the edge
set. Thus~$T$ is the unique MST on $B\cup S^*$.
By the MST cycle property, every nonedge $vw$ is longer than every
edge on the~$v$--$w$ path in~$T$.
By finiteness, we choose a positive
dyadic~$\delta$ with $8\delta<\|v-w\|$ for distinct vertices $v,w$
of~$T$, and $4\delta<\|v-w\|-|e|$ for every nonedge $vw$ and every
edge~$e$ on its path in~$T$. These strict comparisons remain valid
when each complete-graph edge weight changes by at
most $2\delta$.

\begin{claim}[Localization]\label{lowerI:cl:localization}
For all sufficiently small positive~$\rho$, every optimum uses
exactly~$k$ Steiner points, with one within distance~$\delta$ of
each point of~$S^*$.
\end{claim}

\begin{proof}
\renewcommand{\qedsymbol}{\(\triangle\)}
We first show that a tree spanning the original terminals~$B$ can
have length close to~$\ell$ only if its Steiner points lie close to~$S^*$. We then apply this fact to a tree obtained from an optimum
for~$P$.

For each point of~$S^*$, we consider the open disk of radius~$\delta$
centered at that point. These~$k$ disks are pairwise disjoint,
since distinct vertices of~$T$ are more than $8\delta$ apart.
We choose a fixed closed square~$D$ containing~$T$ and the closed disk
centered at~$b_1$ of radius $\ell+3(k+2)+1$. This square will contain
all Steiner points of every optimum once $\rho\le1$, as we verify
below. We claim that there is a $\gamma>0$ such that, for every
$S\subseteq D$ with $|S|\le k$, the inequality
$w(\MST(B\cup S))<\ell+\gamma$ implies that each of the~$k$ open
disks around~$S^*$ contains exactly one point of~$S$.
In particular, this implies $|S|=k$.
See Figure~\ref{lowerI:fig:localization}.

To prove this assertion, we represent a set of at most~$k$ points in~$D$ by a tuple $(s_1,\ldots,s_k)\in D^k$. Repeated entries allow us
to represent nonempty sets of fewer than~$k$ points. For the empty
set, we use the tuple whose entries are all~$b_1$.
The length $w(\MST(B\cup\{s_1,\ldots,s_k\}))$ is continuous in
the tuple: it is the minimum of the lengths of finitely many
spanning trees on the labelled vertices, each of which is a
continuous function of their positions. Coincident entries cause
no difficulty, since they can be joined by edges of length zero.

This length is at least~$\ell$, because every such MST spans~$B$.
Equality forces its geometric realization to be~$T$. All~$k$
degree-three branch points of~$T$ must occur among the~$k$ tuple
entries, so equality holds only when the tuple is an ordering of~$S^*$. For each ordering of~$S^*$, we take the open subset of~$D^k$ in which
each entry lies in the radius-$\delta$ disk around the corresponding
point. A tuple belongs to one of these subsets exactly when it
places one point in each of the~$k$ disjoint disks. We remove their
union from~$D^k$. The remaining set is compact and contains no tuple
of MST length~$\ell$. It is nonempty, since the tuple with all
entries equal to~$b_1$ belongs to it. The continuous MST length
therefore attains a minimum strictly greater than~$\ell$ on this
set. Let $\gamma>0$ be the difference between this minimum and~$\ell$. Any tuple of length less than $\ell+\gamma$ lies in one
of the removed open subsets, proving the assertion.

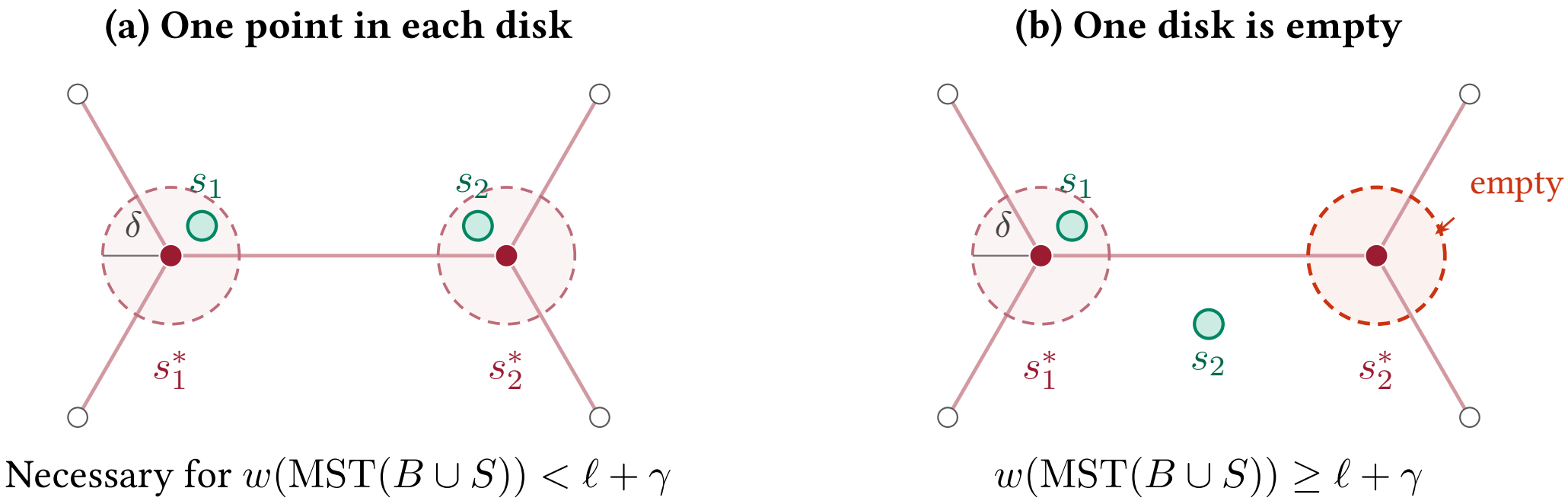
\begin{figure}[tb]
\centering
\begin{tikzpicture}[x=1.08cm,y=1.08cm,font=\small,
 original/.style={circle,fill=treeblue,draw=white,line width=.4pt,inner sep=2pt},
 proposed/.style={circle,fill=choicegreen!20,draw=choicegreen!85!black,
                  line width=.8pt,inner sep=2.5pt}]
 \path[use as bounding box] (0,-2.05) rectangle (13.4,2.05);
 \foreach \x in {3.2,10.2} {
  \begin{scope}[shift={(\x,0)}]
   \fill[treeblue!5] (-1.35,0) circle[radius=.55];
   \fill[treeblue!5] (1.35,0) circle[radius=.55];
   \draw[treeblue!45,line width=.9pt]
    (-2.10,1.30)--(-1.35,0)--(-2.10,-1.30)
    (-1.35,0)--(1.35,0)
    (2.10,1.30)--(1.35,0)--(2.10,-1.30);
   \foreach \a/\b in {-2.10/1.30,-2.10/-1.30,2.10/1.30,2.10/-1.30}
    \node[circle,draw=black!65,fill=white,inner sep=1.7pt] at (\a,\b) {};
   \draw[treeblue!65,densely dashed,line width=.7pt]
    (-1.35,0) circle[radius=.55] (1.35,0) circle[radius=.55];
   \draw[black!55,line width=.45pt] (-1.35,0)--(-1.90,0);
   \node[black!75,above,font=\footnotesize] at (-1.65,.03) {\(\delta\)};
   \node[original] at (-1.35,0) {};
   \node[original] at (1.35,0) {};
   \node[treeblue,below] at (-1.35,-.64) {\(s_1^*\)};
   \node[treeblue,below] at (1.35,-.64) {\(s_2^*\)};
  \end{scope}
 }
 \node[font=\small\bfseries] at (3.2,1.83)
  {(a) One point in each disk};
 \begin{scope}[shift={(3.2,0)}]
  \node[proposed] at (-1.10,.24) {};
  \node[choicegreen!65!black,above] at (-1.06,.34) {\(s_1\)};
  \node[proposed] at (1.12,.24) {};
  \node[choicegreen!65!black,above] at (1.08,.34) {\(s_2\)};
 \end{scope}
 \node[align=center] at (3.2,-1.78)
  {Necessary for \(w(\MST(B\cup S))<\ell+\gamma\)};

 \node[font=\small\bfseries] at (10.2,1.83)
  {(b) One disk is empty};
 \begin{scope}[shift={(10.2,0)}]
  \fill[badred!7] (1.35,0) circle[radius=.55];
  \draw[treeblue!45,line width=.9pt]
   (.80,0)--(1.35,0)--(1.625,.477)
   (1.35,0)--(1.625,-.477);
  \draw[badred,densely dashed,line width=.9pt]
   (1.35,0) circle[radius=.55];
  \node[original] at (1.35,0) {};
  \node[proposed] at (-1.10,.24) {};
  \node[choicegreen!65!black,above] at (-1.06,.34) {\(s_1\)};
  \node[proposed] at (0,-.55) {};
  \node[choicegreen!65!black,below] at (0,-.65) {\(s_2\)};
  \node[badred,font=\footnotesize] (empty) at (2.48,.55) {empty};
  \draw[badred,-{Stealth[length=1.3mm]},line width=.55pt]
   (empty.south west)--(1.82,.17);
 \end{scope}
 \node[align=center] at (10.2,-1.78)
  {\(w(\MST(B\cup S))\ge\ell+\gamma\)};

\end{tikzpicture}
\caption{The localization gap for $k=2$.
The red tree is the fixed reference tree~$T$; green circles are
possible Steiner points in~$S$. Any set $S\subseteq D$ with
$|S|\le2$ and $w(\MST(B\cup S))<\ell+\gamma$ must place one
point in each radius-$\delta$ disk, as in (a).
Leaving a disk empty, as in (b), forces length at least
$\ell+\gamma$. The disks and displacements are enlarged for clarity.}
\label{lowerI:fig:localization}
\end{figure}

We now choose $0<\rho\le\min\{1,\delta\}$ so that
$7(k+2)\rho<\gamma$, and consider the clusters~$P_i$.
To bound the optimum length, we keep the Steiner points~$S^*$ and move
each leaf~$b_i$ of~$T$ to any terminal in~$P_i$. Each leaf moves by
at most~$\rho$, so the total length increases by at most
$(k+2)\rho$. Adding all cluster chains connects every terminal and
costs at most another $2(k+2)\rho$. An MST on these vertices is
feasible and no longer than this connected graph, so
\[
 \opt(P,k)\le\ell+3(k+2)\rho.
\]
We now take an optimum and let~$S$ be its set of Steiner vertices.
Every vertex of this tree is at distance at most its total length
from any fixed terminal in~$P_1$. That terminal is within~$\rho$
of~$b_1$, so every vertex is at distance at most
$\ell+3(k+2)\rho+\rho\le\ell+3(k+2)+1$ from~$b_1$.
Thus $S\subseteq D$, as required by the assertion above.

To apply that assertion, we next obtain a short tree spanning
$B\cup S$. In the optimum, we identify all terminals of each cluster
into a single vertex, keeping the Steiner vertices distinct.
This is an operation on the abstract graph; no point is moved yet,
and we do not assume that cluster chains belong to the optimum.
The resulting multigraph is connected. We discard its loops and retain
a spanning tree. There are at most $(k+2)+k=2k+2$ vertices, so this
tree has at most $2k+1$ edges. Each retained edge corresponds to an
edge of the optimum, and their total original length is at most
$\ell+3(k+2)\rho$.

We now place each cluster vertex at its anchor~$b_i$, leaving~$S$
fixed. For each retained edge, an endpoint that was a terminal in~$P_i$ moves by at most~$\rho$, while a Steiner endpoint does not
move. Thus the length of each edge increases by at most $2\rho$.
The resulting tree spans $B\cup S$, so
\[
 w(\MST(B\cup S))
 \le \ell+3(k+2)\rho+2(2k+1)\rho
 <\ell+\gamma.
\]
Here the last inequality follows from $7(k+2)\rho<\gamma$.
Retaining a spanning tree before moving endpoints makes this bound
independent of the number of terminals in the clusters.
The defining property of~$\gamma$ now shows that each open disk of
radius~$\delta$ around a point of~$S^*$ contains exactly one point
of~$S$. This proves the claim.
\end{proof}

We fix $0<\rho\le\min\{1,\delta\}$ small enough for
Claim~\ref{lowerI:cl:localization}. In the remaining two claims, we fix
an optimum and let~$S$ be its set of Steiner vertices. It is an MST
on its vertices, and the preceding claim locates every point of~$S$.

\begin{claim}[Cluster chains]\label{lowerI:cl:chains}
The optimum contains the chain of every cluster~$P_i$.
\end{claim}

\begin{figure}[tb]
\centering
\begin{tikzpicture}[font=\small,x=1.04cm,y=1.04cm]
 \path[use as bounding box] (0,-3.40) rectangle (14.1,2.90);
 \node[font=\small\bfseries] at (3.0,2.62) {(a) Forced cluster chains};
 \node[font=\small\bfseries] at (10.8,2.62) {(b) Contracted tree};
 \begin{scope}[shift={(3.0,0)}]
  \draw[core,line width=1.1pt]
   (-1.8,1.386)--(-1,0)--(-1.8,-1.386)
   (-1,0)--(1,0) (1.8,1.386)--(1,0)--(1.8,-1.386);
  \foreach \x/\y/\dx/\dy in
   {-1.8/1.386/-.34/-.196,-1.8/-1.386/.34/-.196,
     1.8/1.386/-.34/.196,1.8/-1.386/.34/.196} {
    \draw[chain,line width=2pt]
     ({\x-\dx},{\y-\dy})--({\x+\dx},{\y+\dy});
    \node[continuous-terminal,inner sep=2.3pt] at ({\x-\dx},{\y-\dy}) {};
    \node[continuous-terminal,inner sep=2.3pt] at ({\x+\dx},{\y+\dy}) {};
    \node[selected,inner sep=2.8pt,line width=.7pt] at (\x,\y) {};
  }
  \node[steiner,inner sep=2.4pt] at (-1,0) {};
  \node[steiner,inner sep=2.4pt] at (1,0) {};
  \node[treeblue,below] at (-1,-.10) {\(s_1\)};
  \node[treeblue,below] at (1,-.10) {\(s_2\)};
  \node[above left] at (-1.95,1.65) {\(P_1\)};
  \node[below left] at (-1.95,-1.65) {\(P_2\)};
  \node[above right] at (1.95,1.65) {\(P_3\)};
  \node[below right] at (1.95,-1.65) {\(P_4\)};
 \end{scope}
 \draw[-{Stealth[length=2.3mm]},black!65,line width=.8pt]
  (5.65,0)--(8.05,0);
 \node[align=center,black!75] at (6.85,.56) {Contract each\\black chain};
 \begin{scope}[shift={(10.8,0)}]
  \fill[treeblue!7] (-1.8,1.386)--(-1,0)--(1,0)--(1.8,1.386)--cycle;
  \draw[treeblue!55,line width=1pt]
   (-1,0)--(-1.8,-1.386) (1,0)--(1.8,-1.386);
  \draw[treeblue,line width=2.1pt]
   (-1.8,1.386)--(-1,0)--(1,0)--(1.8,1.386);
  \draw[badred,dashed,line width=1.2pt]
   (-1.8,1.386)--(1.8,1.386);
  \node[badred,above] at (0,1.60) {Excluded edge \(P_1P_3\)};
  \node[continuous-terminal,inner sep=2.5pt] at (-1.8,1.386) {};
  \node[continuous-terminal,inner sep=2.5pt] at (-1.8,-1.386) {};
  \node[continuous-terminal,inner sep=2.5pt] at (1.8,1.386) {};
  \node[continuous-terminal,inner sep=2.5pt] at (1.8,-1.386) {};
  \node[above left] at (-1.86,1.44) {\(P_1\)};
  \node[below left] at (-1.86,-1.44) {\(P_2\)};
  \node[above right] at (1.86,1.44) {\(P_3\)};
  \node[below right] at (1.86,-1.44) {\(P_4\)};
  \node[steiner,inner sep=2.4pt] at (-1,0) {};
  \node[steiner,inner sep=2.4pt] at (1,0) {};
  \node[treeblue,below] at (-1,-.10) {\(s_1\)};
  \node[treeblue,below] at (1,-.10) {\(s_2\)};
 \end{scope}
 \node[align=center] at (3.0,-2.67)
  {\textbf{Cut property}\\Every chain edge is forced.};
 \node[align=center] at (10.8,-2.67)
  {\textbf{Cycle property}\\The dashed edge is excluded.};
\end{tikzpicture}
\caption{The two MST arguments determining the attachment structure, for $k=2$.
(a) The cut property forces every black chain edge; green points
mark the eventual attachments.
(b) After contraction, the dashed edge $P_1P_3$ is strictly
heavier than every edge on the solid path between its endpoints,
so the cycle property excludes it. The same comparison excludes
all nonedges of~$T$, fixing the contracted tree and leaving
exactly one attachment per cluster. Edge comparisons use the
quotient weights of Claim~\ref{lowerI:cl:contracted-tree}.}
\label{lowerI:fig:clusters}
\end{figure}
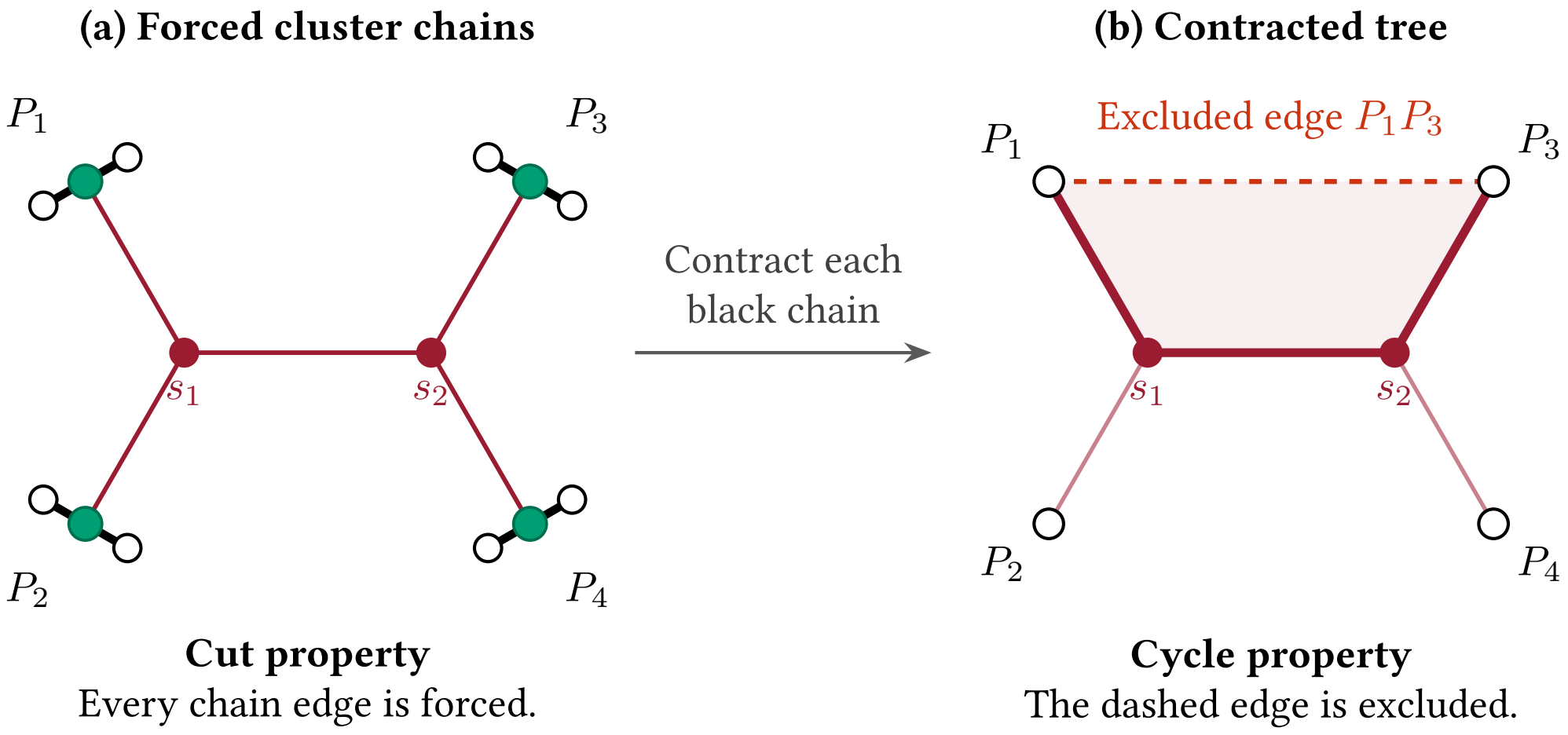

\begin{proof}
\renewcommand{\qedsymbol}{\(\triangle\)}
Distances within a cluster are at most $2\rho\le2\delta$.
Every point of $P_i$ is at distance greater than $6\delta$
from every point of $(P\cup S)\setminus P_i$.
We order one cluster as $p_1,\ldots,p_t$ along its line. For each $j<t$,
we consider the cut whose one side is exactly $\{p_1,\ldots,p_j\}$.
Among cluster edges crossing this cut, $p_jp_{j+1}$ is uniquely
shortest: every other such interval strictly contains it.
Edges from this side to vertices outside the cluster are longer
than $6\delta$. Hence $p_jp_{j+1}$ is the unique shortest edge of
the entire cut. The MST cut property forces it into every optimum.
Singleton clusters require no chain edges.
Figure~\ref{lowerI:fig:clusters}(a) shows the forced chains and
their attachment terminals.
\end{proof}

\begin{claim}[Contracted tree]\label{lowerI:cl:contracted-tree}
We contract the cluster chains in the optimum and pair the vertex
representing~$P_i$ with~$b_i$ and each Steiner point with the center
of its localization disk. Under this correspondence, the edges of
the contracted tree are exactly the edges of~$T$.
\end{claim}

\begin{proof}
\renewcommand{\qedsymbol}{\(\triangle\)}
We contract the forced chains. We give two cluster vertices the minimum
distance between their terminals, a cluster--Steiner pair the minimum
distance from that Steiner point to the cluster, and a
Steiner--Steiner pair its actual distance. Each resulting edge weight
is within $2\delta$ of the corresponding weight on $B\cup S^*$.
The strict cycle inequalities therefore make~$T$ the unique MST
for these weights: every nonedge is the unique heaviest edge on
the cycle it forms with its path in~$T$, as illustrated in
Figure~\ref{lowerI:fig:clusters}(b).

The contracted optimum must realize an MST for these weights.
Otherwise, lifting the cheaper quotient edges to their minimizing
endpoints and restoring the fixed chains would improve the optimum.
Consequently, under this correspondence the contracted tree has
exactly the edges of~$T$.
\end{proof}

We now combine the claims. By Claim~\ref{lowerI:cl:chains}, every
cluster is internally connected by its chain. By
Claim~\ref{lowerI:cl:contracted-tree}, the contracted cluster is a leaf,
because its corresponding terminal in~$T$ is a leaf. Hence exactly
one edge leaves the cluster, and its endpoint in the cluster is
the unique attachment. Each Steiner vertex has degree three.
The edges outside the chains therefore form a pure tree. Pairing
each attachment with its anchor, and each Steiner point with its
corresponding vertex in reference tree, makes this tree a labeled realization of~$T$.
An attachment is a leaf of this tree even if it has degree three
in the full optimum because it lies inside a chain. This proves
the stated result.
\end{proof}

\paragraph{The length bound and the zero-sum condition.}
The chains contribute the fixed length~$c$. We now study the tree
joining their attachments. For each edge $e=vw$ of the fixed tree~$T$, choose and fix an orientation from~$v$ to~$w$. Its \emph{reference direction} is
$u_e=(w-v)/\|w-v\|$. We use the same orientation for the
corresponding edge in every labeled realization~$T'$; the vector
$u_e$ is always determined by~$T$. Projecting each edge onto its own reference
direction cancels the unknown internal vertex positions. A second,
perpendicular projection records the sum of the attachment positions.
Together these projections give both the length lower bound and the
gap that we later need for rational rounding.

\begin{lemma}[Length and the zero-sum condition]\label{lowerI:lem:sum-gadget}
There exists $\rho>0$, depending only on~$T$, with the following
property. Let $p_i=b_i+t_i u_i^\perp$, where $|t_i|<\rho$.
Every labeled realization~$T'$ of~$T$ with leaves $p_1,\ldots,p_{k+2}$
satisfies
\[
 w(T')\ge\sqrt{\ell^2+\left(\sum_i t_i\right)^2}.
\]
There is such a realization of length~$\ell$ if and only if
$\sum_i t_i=0$.
\end{lemma}

\begin{proof}
We first prove the lower bound. We then construct a tree attaining~$\ell$ when the sum is zero.

\begin{claim}[Projection bound]\label{lowerI:cl:lower-bound}
For every labeled realization~$T'$ of~$T$ with the prescribed leaves,
\[
 w(T')\ge\sqrt{\ell^2+\left(\sum_i t_i\right)^2}.
\]
In particular, $w(T')=\ell$ implies $\sum_i t_i=0$.
\end{claim}

\begin{proof}
\renewcommand{\qedsymbol}{\(\triangle\)}
We orient each edge $e=vw$ of~$T$ arbitrarily and write~$u_e$ for
its unit direction from~$v$ to~$w$. Let~$x_v$ be the position in~$T'$ corresponding to~$v$, so $x_{b_i}=p_i$.
At a Steiner vertex, the coefficient of its position in the sum of
edge projections is the negative sum of the three outward reference
unit vectors. Their $2\pi/3$ angles make this sum zero.
Summing contributions for the vertices therefore gives
\begin{align}
 \sum_{e=vw}u_e\cdot(x_w-x_v)&=\sum_i u_i\cdot p_i,
 \label{lowerI:eq:projection}\\
 \sum_{e=vw}u_e^\perp\cdot(x_w-x_v)&=\sum_i u_i^\perp\cdot p_i.
 \label{lowerI:eq:perp-projection}
\end{align}
The second identity uses the same cancellation after a $\pi/2$
rotation. For the reference directions of the tree $T$, these sums are~$\ell$ and
zero. Substituting $p_i=b_i+t_i u_i^\perp$ yields
\begin{equation}\label{lowerI:eq:selected-sums}
 \sum_{e=vw}u_e\cdot(x_w-x_v)=\ell,
 \qquad
 \sum_{e=vw}u_e^\perp\cdot(x_w-x_v)=\sum_i t_i.
\end{equation}
For each edge, expressing $x_w-x_v$ in the orthonormal basis
$(u_e,u_e^\perp)$ preserves its Euclidean norm. Applying the triangle
inequality to the resulting pairs gives
\[
 w(T')
 =\sum_{e=vw}\left\|
 \bigl(u_e\cdot(x_w-x_v),u_e^\perp\cdot(x_w-x_v)\bigr)\right\|
 \ge\left\|\left(\ell,\sum_i t_i\right)\right\|
 =\sqrt{\ell^2+\left(\sum_i t_i\right)^2}.
\]
The projection identities and this inequality also hold for coincident
vertices or crossing segments; they use only the endpoint correspondence.
\end{proof}

\begin{claim}[Realizing a zero-sum choice]\label{lowerI:cl:reconstruction}
For all sufficiently small displacements with $\sum_i t_i=0$, there
is a labeled realization~$T'$ of~$T$ with the prescribed leaves,
positive edge lengths, and $w(T')=\ell$.
\end{claim}

\begin{proof}
\renewcommand{\qedsymbol}{\(\triangle\)}
We determine the internal vertices by intersecting lines in the
reference directions. For now, we require each edge to be parallel
to its original line, without imposing its forward direction.

A \emph{cherry} is a pair of leaves with the same neighbor. A pure
tree with at least one internal vertex has two more leaves than
internal vertices, and every leaf has an internal neighbor. Thus
some internal vertex has at least two leaf neighbors.
We choose such leaves, currently at $p_i,p_j$, with common neighbor~$s$. Their two outward reference directions meet at $2\pi/3$,
so their supporting lines have the unique intersection
\[
 p_s=(p_i+\R u_i)\cap(p_j+\R u_j).
\]
We delete the two leaves and treat~$s$ as a new leaf. Its outward
reference direction is the unit vector $u_i+u_j$. Since the removed
edges lie on their prescribed lines,
\begin{equation}\label{lowerI:eq:cherry}
 u_i^\perp\cdot p_i+u_j^\perp\cdot p_j
 =(u_i+u_j)^\perp\cdot p_s.
\end{equation}
Thus each elimination preserves the sum of perpendicular leaf
projections. Here the notation refers to the current leaves, including
new leaves created by earlier eliminations.

After~$k$ eliminations, one edge remains. If its endpoints are $p,q$
and their outward reference directions are $u,-u$, the preserved
sum gives $u^\perp\cdot(p-q)=0$. This is exactly the condition
that the final edge has the required direction. Restoring the
eliminated edges assigns positions to every vertex.

For a fixed elimination order, each line intersection is an affine
function of the input leaf positions. At zero displacement we recover~$T$. Since~$T$ has positive edge lengths and disjoint nonincident
edges, sufficiently small leaf displacements preserve positive forward
edge lengths and keep nonincident edges disjoint. Incident edges
retain their fixed distinct directions. These are finitely many
strict conditions, so one radius $\rho>0$, depending only on~$T$,
suffices. The reconstructed segments then form a labeled realization.

Every reconstructed edge is a positive multiple of its reference
unit vector. Its length equals its projection onto that vector, and
\eqref{lowerI:eq:selected-sums} therefore gives
\[
 w(T')=\sum_{e=vw}u_e\cdot(x_w-x_v)=\ell.
\]
\end{proof}

We choose~$\rho$ small enough for the reconstruction claim.
The projection bound proves necessity of the zero-sum condition,
and the reconstruction proves sufficiency.
\end{proof}

\paragraph{Algorithmic construction of the instance.}

The preceding arguments choose several sufficiently small constants.
Their existence is enough for the geometry, but a reduction must
compute them. All these choices concern only the fixed tree $T$,
whose size depends on $k$.
Once they have been computed, we process the input integers and
round the resulting terminals using polynomial-size rational arithmetic.

\begin{lemma}[computing the threshold $\rho$]\label{lowerI:lem:encoding}
From~$k$, one can compute~$T$ with coordinates and unit edge directions
in $\Q(\sqrt3)$, rational length~$\ell$, and a suitable positive
rational~$\rho$. If the input integers have at most~$b$ bits, each
coordinate of~$P$ is represented by two rational coefficients with
at most $h(k)+O(b)$ bits, for a computable function~$h$.
Rational approximations of these coordinates can be computed to
any prescribed precision.
\end{lemma}

\begin{proof}
We restrict the branch lengths in Lemma~\ref{lowerI:lem:reference}
to positive dyadic rationals, meaning integers divided by powers of
two. Starting from the horizontal unit segment, all edge directions
differ by multiples of $\pi/3$. Thus every coordinate and unit
direction lies in $\Q(\sqrt3)$, and~$\ell$ is rational.
We store a number in this field by its two rational coefficients.

We use decidability of the first-order theory of the reals to check
the parameter-dependent choices~\cite[Theorem~1.1]{Renegar1992}.
The required tests use polynomial equalities and inequalities:
we represent $\sqrt3$ by a positive variable with square $3$, and
each edge length by a nonnegative variable whose square is the
squared endpoint distance. Rational denominators can be cleared.

For a fixed terminal set, a Steiner minimal tree can be chosen with
at most two fewer Steiner vertices than terminals~\cite[Section~3.4]{Gilbert1968}.
We can therefore enumerate finitely many labeled tree types with
up to that many Steiner vertices and quantify over their positions.
This tests whether a proposed tree is globally minimal and unique.
For our pure reference trees, equality forces all branch points to
be present; there are no spare vertices for subdivisions. Thus
uniqueness of the geometric tree is equivalent to uniqueness of the
vertex positions and edges, up to relabeling Steiner vertices.

We build~$T$ by the extensions of Lemma~\ref{lowerI:lem:reference},
trying successively smaller dyadic branch lengths and testing global
minimality and uniqueness at each step. The extension lemma guarantees
termination. We then choose a positive dyadic~$\delta$ satisfying
the strict distance and MST inequalities in the structural proof,
and an integer-cornered square~$D$ as in the localization
claim. We search for a positive dyadic~$\gamma$ such that every tuple
of at most~$k$ points in this square missing a localization disk
has MST length at least $\ell+\gamma$. This is again a quantified
polynomial condition, and the compactness argument guarantees that
the search terminates.

Finally, we search for a positive dyadic~$\rho$ satisfying
$\rho\le\min\{1,\delta\}$, $7(k+2)\rho<\gamma$, the anchor
separation condition, and the reconstruction conditions for all
$|t_i|\le\rho$ with $\sum_i t_i=0$. The line-intersection formulas
are explicit affine functions over $\Q(\sqrt3)$, so positive forward
edge lengths and separation of nonincident edges are expressible by
quantified polynomial conditions. The reconstruction proof guarantees
termination after shrinking~$\rho$ if necessary.

All these computations depend only on~$k$. The formulas for
$m,\varepsilon,c$ and the terminals then use rational operations on input integers. Their coefficients have at
most $h(k)+O(b)$ bits, absorbing factors depending only on~$k$ into~$h$. To approximate $\sqrt3$, we bisect $[1,2]$ and compare the square
of each rational midpoint with $3$. The stored coefficients show
that coordinate error $2^{-q}$ requires precision
$h(k)+O(b+q)$. This proves the encoding and approximation claims.
\end{proof}

\paragraph{Rounding the terminals.}
The exact construction uses algebraic coordinates and detects a zero
sum by attaining the length bound. We first obtain a positive gap
for NO instances, and then round each terminal to a rational point.
The gap is larger than the resulting change in optimum length.
We do not need the rounded clusters to retain their collinearity.

\begin{lemma}[Rational coordinates]\label{lowerI:lem:rational}
One can construct a set $P'\subseteq\Q^2$ of~$n$ terminals and a
nonnegative rational bound~$\ell'$ such that
$\opt(P',k)\le\ell'$ if and only if the $r$-Sum instance is YES.
If the input integers have at most~$b$ bits, each output coordinate
and~$\ell'$ has at most $h(k)+O(b+\log n)$ bits, for a computable
function~$h$.
\end{lemma}

\begin{proof}
We first work with the unrounded set~$P$. The structural lemma supplies
an optimum consisting of chains of length~$c$ and a labeled realization~$T'$ of~$T$. The geometric lemma gives $w(T')\ge\ell$.
For a YES instance, the zero-sum attachments admit a realization of
length~$\ell$. Adding the chains and taking an MST on these vertices
gives a feasible tree, so $\opt(P,k)=\ell+c$.

For a NO instance, the attachments in the structured optimum have
positions $p_i=b_i+\varepsilon a_i u_i^\perp$ with
$|\sum_i a_i|\ge1$. Thus, we have
\[
 w(T')^2\ge\ell^2+\varepsilon^2.
\]
The upper bound in the proof of Claim~\ref{lowerI:cl:localization} gives
$w(T')\le\opt(P,k)\le\ell+3(k+2)\rho$. Consequently,
\[
 w(T')-\ell
 \ge\frac{\varepsilon^2}{w(T')+\ell}
 \ge\frac{\varepsilon^2}{2(\ell+3(k+2)\rho)}.
\]
We denote the last positive rational quantity by~$g$.
Thus every NO instance satisfies $\opt(P,k)\ge\ell+c+g$.

If corresponding terminals move by at most~$\eta$, we keep the
Steiner vertices and the edges of an optimal tree. Each of its at
most $n+k-1$ edges changes length by at most $2\eta$.
We identify coincident vertices and take an MST; the length does
not increase and the Steiner budget does not grow. Applying this
argument in both directions gives
\begin{equation}\label{lowerI:eq:terminal-perturbation}
 |\opt(P',k)-\opt(P,k)|\le2(n+k)\eta.
\end{equation}

We choose
\[
 \eta=\min\left\{\frac{\varepsilon}{4},\frac{g}{16(n+k)}\right\},
 \qquad \ell'=\ell+c+\frac g2,
\]
and round each terminal of~$P$ to a rational point within distance
less than~$\eta$, obtaining~$P'$. Distinct points of one cluster
are at least~$\varepsilon$ apart, since their input integers are
distinct. Points of different clusters are more than $2\rho\ge2\varepsilon$
apart by the anchor separation condition. Moving each point by less
than $\varepsilon/4$ therefore preserves distinctness, so $|P'|=n$.

By \eqref{lowerI:eq:terminal-perturbation}, the optimum changes by
at most $g/8$. A YES instance has optimum at most
$\ell+c+g/8<\ell'$, whereas a NO instance has optimum at least
$\ell+c+7g/8>\ell'$. This proves the equivalence.

The Lemma~\ref{lowerI:lem:encoding} uses $h(k)+O(b)$ bits per entry.
The formulas for $g,\eta,\ell'$ use $h(k)+O(b+\log n)$ bits, so
that precision suffices for the rounding. We approximate each coordinate
within $\eta/2$, ensuring Euclidean error less than~$\eta$.
The bisection procedure in that lemma produces the required rational
coordinates within the asserted encoding bound.
\end{proof}

\Needspace{7\baselineskip}
\begin{proof}[Proof of Theorem~\ref{lowerI:thm:main}]
Given an $r$-Sum instance with $r\ge3$, we set $k=r-2$, construct
the clusters, and apply Lemma~\ref{lowerI:lem:rational}.
It gives rational terminals~$P'$ and a rational length bound~$\ell'$
with $\opt(P',k)\le\ell'$ exactly when the $r$-Sum instance is YES.
The reference tree are computable from~$k$ alone. After this
preprocessing, the construction uses polynomially many operations on
numbers with encoding length bounded by a function of~$k$ plus a
polynomial in the input encoding length. Hence it is a fixed-parameter
many-one reduction with target parameter $k=r-2$, proving the theorem.
\end{proof}

\RemoveFromHook{env/claim/before}[lower-bound-I]

\section{Hardness of discrete Euclidean \texorpdfstring{$k$}{k}-Steiner Tree}\label{sec:hardness}

Recall that, given disjoint finite point sets $P,Q\subseteq\R^d$, a nonnegative
integer~$k$, and a nonnegative length bound~$\ell$, the decision version
of Discrete Euclidean $k$-Steiner Tree asks whether there exists
$S\subseteq Q$ with $\abs S\le k$ such that
$w(\MST(P\cup S))\le\ell$. Here~$P$ is the terminal set, $Q$ is
the candidate set, and~$w$ denotes total Euclidean edge length.
We write $n=\abs P+\abs Q$. In this section we prove the following theorem.

\discretehardnesstheorem*
\begin{proof}
We reduce from Independent Set on regular simple graphs, which is
W[1]-hard parameterized by the size~$k$ of the independent
set~\cite{MathiesonSzeider2008}.
We restrict to graphs of degree at least six.\footnote{For maximum
degree at most five, a greedy algorithm finds an independent set of
size at least $\abs{V(G)}/6$. If $\abs{V(G)}\ge6k$, the instance is YES;
otherwise, exhaustive search on fewer than $6k$ vertices is
fixed-parameter tractable. Thus excluding these instances preserves
W[1]-hardness.}
We create one candidate for each vertex, one terminal for each edge, and one
additional terminal~$r$. Selecting a candidate incurs a fixed cost
and shortens the edges used to attach the terminals for its incident
graph edges. Selecting both endpoints of a graph edge gives only
one saving. We choose the length bound so that it can be attained
with at most~$k$ candidates exactly when the selected vertices form
an independent set of size~$k$.

Before giving the construction, we establish the vectors needed to
keep the dimension logarithmic.

\begin{claim}\label{lem:code}
For every integer $n\ge2$, we can deterministically construct~$n$
unit vectors in $O(\log n)$ dimensions in polynomial time, with
$\abs{\angles{x}{y}}\le1/25$ for every two distinct vectors $x,y$.
Their coordinates are rational multiples of a square root.
\end{claim}
\begin{proof}
For a sufficiently large integer $d=O(\log n)$, we consider all vectors
in $\{-1/\sqrt d,1/\sqrt d\}^d$. For a fixed vector~$x$ and a uniformly
chosen vector~$y$ from this set, $d\angles{x}{y}$ is a sum of~$d$
independent uniform signs. Hoeffding's inequality~\cite{Hoeffding1963}
gives
\[
 \Pr\bigl(\abs{\angles{x}{y}}>1/25\bigr)
 \le 2\exp(-d/1250)<1/n,
\]
where we choose~$d$ large enough for the last inequality.
Each previously chosen vector excludes less than a $1/n$ fraction of
the available vectors. Thus fewer than~$n$ previous choices cannot
exclude all of them, and we can choose~$n$ vectors successively.
Enumerating the $2^d=n^{O(1)}$ possibilities at each step gives a
deterministic polynomial-time construction; all inner-product tests
compare rational numbers.

\end{proof}

\paragraph{Construction.}
Let $(G,k)$ be an Independent Set instance on a regular simple graph
of common degree $\deg(G)\ge6$. We assume $1\le k\le\abs{V(G)}$,
since the other cases are immediately decidable.
We set $n=1+\abs{V(G)}+\abs{E(G)}$ and apply Claim~\ref{lem:code}
to obtain vectors in~$\R^d$, where $d=O(\log n)$.
We assign distinct vectors from this collection to the vertices and
edges, writing~$x_v$ for the vector assigned to $v\in V(G)$ and~$y_e$
for the vector assigned to $e\in E(G)$.
We work in~$\R^{2d}$.
For $x,y\in\R^d$, we write $(x,y)$ for the single vector $(x,y)=(x_1,\ldots,x_d,y_1,\ldots,y_d)\in\R^{2d}$,
formed by placing the coordinates of~$y$ after those of~$x$.
Here $0$ denotes the zero vector in~$\R^d$.
We place $r=(0,0)$ and, for every vertex~$v$, create the candidate
$q_v=(x_v/3,0)$.
For every edge $e=uv$, we want a terminal~$p_e$ at distance $1$
from~$r$ and at distance $2\sqrt2/3$ from both~$q_u$ and~$q_v$.
Since each candidate has norm $1/3$, the squared-distance formula
shows that a unit vector~$p_e$ satisfies $\norm{p_e-q_u}=2\sqrt2/3$ precisely when
$\angles{p_e}{q_u}=1/9$, and similarly for~$q_v$. We use a normalized multiple of $x_u+x_v$ in the first~$d$
coordinates so that both endpoint candidates have the prescribed
distance to~$p_e$, regardless of the edge~$e$. The last~$d$
coordinates make~$p_e$ a unit vector and keep terminals corresponding
to distinct edges sufficiently far apart. Thus we define
\begin{equation}\label{eq:edge-point}
 p_e=\left(
 \frac{x_u+x_v}{3(1+\angles{x_u}{x_v})},\,
 \sqrt{1-\frac{2}{9(1+\angles{x_u}{x_v})}}\,y_e
 \right).
\end{equation}
We set
\[
 P=\{r\}\cup\{p_e:e\in E(G)\},\qquad
 Q=\{q_v:v\in V(G)\}.
\]
Since every candidate has zero in its last~$d$ coordinates, these
coordinates of~$p_e$ contribute zero to its inner product with any
candidate. They therefore complete the unit norm without changing
the prescribed inner products. Using different vectors~$y_e$ also keeps terminals corresponding to
distinct edges apart, as verified below.
We use candidate budget~$k$.
We set the decision threshold to
\begin{equation}\label{eq:independent-threshold}
 \ell=\abs{E(G)}-k\left(\left(1-\frac{2\sqrt2}{3}\right)\deg(G)-\frac13\right).
\end{equation}
This value is positive as $k\le\abs{V(G)}$ and
$\abs{V(G)}\deg(G)=2\abs{E(G)}$.

\paragraph{Properties of the construction.}
We verify the three distance properties that determine the MST.
They ensure that selected candidates first join~$r$, and that
terminal corresponding to an edge then attaches either to a selected endpoint candidate
or to~$r$.
\begin{enumerate}
\item For every $v\in V(G)$,
$\norm{q_v-r}=\frac13$. For distinct vertices $u,v$,
\[
 \norm{q_u-q_v}^2
 =\frac29(1-\angles{x_u}{x_v})
 \ge\frac29\left(1-\frac1{25}\right)
 =\frac{16}{75}>1/9.
\]

\item For every $e\in E(G)$, $\norm{p_e-r}=1$. Moreover,
$\norm{p_e-q_v}=\frac{2\sqrt2}{3}$ if~$v$ is an endpoint of~$e$, $\norm{p_e-q_v}>1$ otherwise.
Indeed, for $e=uv$, the sum of squares of the first~$d$ coordinates
of~$p_e$ in \eqref{eq:edge-point} is
\[
 \frac{2}{9(1+\angles{x_u}{x_v})}\le\frac{25}{108}<\frac14.
\]
The square root is therefore well-defined, and the squares of all
$2d$ coordinates sum to one, giving $\norm{p_e}=1$. For an endpoint candidate, we have
\[
 \angles{p_e}{q_u}
 =\left\langle
 \frac{x_u+x_v}{3(1+\angles{x_u}{x_v})},\frac{x_u}{3}
 \right\rangle=\frac19,
\]
and similarly for~$q_v$. Hence the squared distance is
$1+1/9-2/9=8/9$.
For a vertex~$w$ that is not an endpoint of~$e$,
\[
 \angles{p_e}{q_w}
 =\frac{\angles{x_u}{x_w}+\angles{x_v}{x_w}}
 {9(1+\angles{x_u}{x_v})}
 \le\frac{2/25}{9(1-1/25)}=\frac1{108}.
\]
Thus $\norm{p_e-q_w}^2\ge1+1/9-2/108=1+5/54>1$.

\item For distinct $e,f\in E(G)$, $\norm{p_e-p_f}>1$.
For each terminal, the sum of squares of its first~$d$ coordinates
is less than $1/4$. By Cauchy--Schwarz, these coordinates contribute
at most $1/4$ to $\angles{p_e}{p_f}$.
The coefficients of $y_e,y_f$ lie between zero and one, and
$\abs{\angles{y_e}{y_f}}\le1/25$, so the last~$d$ coordinates
contribute at most $1/25$. Consequently,
\[
 \norm{p_e-p_f}^2
 \ge2-2\left(\frac14+\frac1{25}\right)
 =\frac{71}{50}>1.
\]
\end{enumerate}
In particular, all constructed points are distinct and $P\cap Q=\varnothing$.

\paragraph{MST structure and its length.}
For $S\subseteq Q$, we write $E(S)=\{uv\in E(G):q_u\in S\text{ and }q_v\in S\}$
for the graph edges whose two endpoint candidates are selected.
We say that~$S$ \emph{covers} a graph edge if at least one of its
endpoint candidates belongs to~$S$.
The distance properties imply
\begin{equation}\label{eq:independent-cost}
 \begin{split}
 w(\MST(P\cup S))={}&\abs{E(G)}\\
 &-\abs S\left(\left(1-\frac{2\sqrt2}{3}\right)\deg(G)-\frac13\right)
 +\left(1-\frac{2\sqrt2}{3}\right)\abs{E(S)}.
 \end{split}
\end{equation}
To see this, we run Kruskal's algorithm on $P\cup S$.
The Steiner edges of length $\frac13$ are precisely $rq$ for $q\in S$;
all are accepted and connect $\{r\}\cup S$.
Each terminal corresponding to a covered edge then joins a selected endpoint candidate
by one Steiner edge of length $\frac{2\sqrt2}{3}$. Each terminal corresponding to an uncovered edge joins~$r$ by a backbone edge of length $1$. All vertices are now connected,
so no longer edge is used. This argument also applies when
$S=\varnothing$.

There are $\abs S\deg(G)-\abs{E(S)}$ covered graph edges, since the
degree sum counts each edge of~$E(S)$ twice. The MST therefore has
weight $\abs{E(G)}+\frac13\abs S$ minus $1-\frac{2\sqrt2}{3}$ for each covered
edge, proving \eqref{eq:independent-cost}.
Figure~\ref{fig:coverage} illustrates these attachments: a graph edge
with two selected endpoints still contributes only one saving.

\paragraph{Correctness.}
We show that~$G$ has an independent set of size~$k$ if and only if
there is a selection $S\subseteq Q$ with $\abs S\le k$ and
$w(\MST(P\cup S))\le\ell$.
The coefficient of $-\abs S$ in \eqref{eq:independent-cost} is
positive, because $\deg(G)\ge6$ and
\[
 \frac{1}{3-2\sqrt2}=3+2\sqrt2<6.
\]
If~$G$ has an independent set of size~$k$, we select its corresponding
candidates. Then $\abs S=k$ and $E(S)=\varnothing$, so
\eqref{eq:independent-cost} gives an MST of weight~$\ell$.

Conversely, suppose $\abs S\le k$ and the MST weight is at most~$\ell$. Subtracting \eqref{eq:independent-threshold} from
\eqref{eq:independent-cost}, we obtain
\[
 w(\MST(P\cup S))-\ell
 =(k-\abs S)\left(\left(1-\frac{2\sqrt2}{3}\right)\deg(G)-\frac13\right)
 +\left(1-\frac{2\sqrt2}{3}\right)\abs{E(S)}.
\]
Both terms on the right are nonnegative, so both must vanish.
Hence $\abs S=k$ and $E(S)=\varnothing$, and the corresponding
vertices form an independent set of size~$k$ in~$G$.

Finally, the construction has one candidate per vertex and one terminal
per edge, besides~$r$, and uses $2d=O(\log n)$ coordinates. Its coordinates
and length bound have polynomial-size exact expressions using rational
arithmetic and square roots. The construction is polynomial and preserves~$k$, completing the parameterized reduction.
\end{proof}

\section*{AI methodology}
\phantomsection
\addcontentsline{toc}{section}{AI methodology}
\label{sec:ai-methodology}

All results in this paper were developed through an iterative collaboration
between the authors and ChatGPT 6 Astra. The main ideas underlying all results
originated with ChatGPT 6 Astra. The authors guided the exploration and
contributed additional ideas that substantially improved the running times,
techniques, simplicity of the arguments, and scope of the results.

The authors wrote the introduction and the overview of the techniques manually.
They revised or rewrote the remaining sections to improve clarity and
accessibility for human readers. Every statement and proof was
independently checked and revised by the authors. All references were
independently verified by the authors. The authors take full
responsibility for the correctness, originality, and integrity of the paper.

\bibliographystyle{manuscript}
\bibliography{bib}
\end{document}